\documentclass{aa}

\usepackage{graphicx}
\usepackage{lineno}
\usepackage{txfonts}
\usepackage{float}
\usepackage{url}
\usepackage{tablefootnote}
\usepackage{orcidlink}

\begin{document}

   \title{The curious case of microlensing event \object{Gaia21ccu}}

   \subtitle{A binary-lens event in the Galactic plane with complex post-peak features}

   \author{Y. Tsapras
          \inst{1}
          \orcidlink{0000-0001-8411-351X}
          \and
          E. Bachelet
          \inst{\ref{unipasteur}, 2}
          \orcidlink{0000-0002-6578-5078}
          \and
          R. Street
          \inst{3}
          \orcidlink{0000-0001-6279-0552}
          \and
          M. Hundertmark
          \inst{1}
          \orcidlink{0000-0003-0961-5231}
          \and
          V. Bozza
          \inst{4, 5}
          \orcidlink{0000-0003-4590-0136}
          \and
          M. Dominik
          \inst{6}
          \orcidlink{0000-0002-3202-0343}
          \and
          A. Cassan
          \inst{7}
          \and
          J. Wambsganss
          \inst{1}
          \and
          K. A. Rybicki
          \inst{{8,\ref{uowarsaw}}}
          \and
          P. Zielinski
          \inst{9}
          \orcidlink{0000-0001-6434-9429}
          \and
          R. Figuera Jaimes
          \inst{\ref{catolica}}
          \and
          P. Rota
          \inst{4,}\inst{5}
          \and    {\L}.~Wyrzykowski\inst{\ref{ncbj},\ref{uowarsaw},\ref{easst}}\orcidlink{0000-0002-9658-6151}
          \and P.~J.~Miko{\l}ajczyk\inst{\ref{wroclaw},\ref{ncbj}}
          \and K.~Kotysz\inst{\ref{wroclaw},\ref{uowarsaw}}
          \and
          F-J. Hambsch
          \inst{\ref{uowarsaw}, \ref{aavso}}
          \and
          U. Bastian\inst{1}
          \orcidlink{0000-0002-8667-1715}
          \and
          A. Udalski\inst{\ref{uowarsaw}}
          \orcidlink{0000-0001-5207-5619}
          \and
          P. Mr{\'o}z\inst{\ref{uowarsaw}}
          \orcidlink{0000-0001-7016-1692}
          }

   \institute{Zentrum f{\"u}r Astronomie der Universit{\"a}t Heidelberg, Astronomisches Rechen-Institut, M{\"o}nchhofstr. 12-14, 69120 Heidelberg, Germany \email{ytsapras@ari.uni-heidelberg.de}
            \and
            IPAC, Mail Code 100-22, Caltech, 1200 E. California Blvd., Pasadena, CA 91125, USA
            \and
            Las Cumbres Observatory Global Telescope Network, 6740 Cortona Drive, suite 102, Goleta, CA 93117, USA
            \and
            Dipartimento di Fisica "E.R. Caianiello", Universit{\`a} di Salerno, Via Giovanni Paolo II 132, I- 84084 Fisciano, Italy
            \and
            Istituto Nazionale di Fisica Nucleare, Sezione di Napoli, Via Cintia, I-80126 Napoli, Italy
            \and
            University of St Andrews, Centre for Exoplanet Science, SUPA School of Physics \& Astronomy, North Haugh, St Andrews KY16 9SS, United Kingdom
            \and
            Institut d'Astrophysique de Paris, Sorbonne Universit\'e, CNRS, UMR 7095, 98 bis bd Arago, F-75014 Paris, France
            \and
            Department of Particle Physics and Astrophysics, Weizmann Institute of Science, Rehovot 76100, Israel
            \and
            Institute of Astronomy, Faculty of Physics, Astronomy and Informatics, Nicolaus Copernicus University in Toru{\'n}, ul. Grudzi\k{a}dzka 5, 87-100 Toru{\'n}, Poland
            \and
            Instituto de Astrof\'isica, Facultad de F\'isica, Pontificia Universidad Cat\'olica de Chile, Av. Vicu\~na Mackenna 4860, 7820436 Macul, Santiago, Chile \label{catolica}
            \and
            Astrophysics Division, National Centre for Nuclear Research, Pasteura 7, 02-093 Warsaw, Poland \label{ncbj}
            \and Astronomical Observatory, University of Warsaw, Al.~Ujazdowskie~4, 00-478 Warsaw, Poland \label{uowarsaw}
            \and European Astronomical Society of Small Telescopes (EASST.eu) \label{easst}
            \and Astronomical Institute, University of Wrocław, ul.~Mikołaja~Kopernika~11, 51-622 Wrocław, Poland \label{wroclaw}
            \and
            Association of Variable Star Observers (AAVSO), 185 Alewife Brook Pkwy, Suite 410, Cambridge, MA 02138, USA \label{aavso}
            \and
            Universit\'e Marie et Louis Pasteur, CNRS, Institut UTINAM UMR 6213, Besançon, France \label{unipasteur}
            }

   \date{Received June 2026; accepted 5 December 2026}

  \abstract
   {Galactic microlensing events caused by binary lenses often exhibit strong caustic-crossing features, producing highly magnified light curves with sharp, non-smooth variations. Such complex light curves can be described by specifying the geometry and motion of the observer-lens-source system, then solving the lens equation to calculate the magnification as a function of time. The resulting best-fit solution is used to infer the physical properties of the lensing system.}
   {To investigate the physical nature of \object{Gaia21ccu}, a microlensing event first discovered by the Gaia spacecraft, we analyse all available observations and construct and compare different models of the light curve of the event.}
   {Observational data for this event were collected using a network of follow-up telescopes that responded promptly to the original Gaia alert, providing dense photometric coverage in multiple observing bands. Spectra of the source were also obtained in order to determine its spectral type and distance. Individual data sets were reduced and light curves were extracted using observatory-specific data reduction pipelines. The combined \object{Gaia21ccu} light curve was modelled using the pyLIMA microlensing modelling software. Binary lens models with second-order effects such as microlensing parallax and lens orbital motion effects were explored and evaluated. Additional effects, such as a double source, were also investigated.}
   {Gaia21ccu is an unusually long-duration binary-lens event. The Einstein timescale is approximately 1500~d, and the event remained measurably above baseline for about 2.5~yr. The inferred total lens mass is \(M_{\rm L}=1.237^{+0.165}_{-0.140}\,M_\odot\) at a distance \(D_{\rm L}=1.636^{+0.104}_{-0.098}\)~kpc. We demonstrate that a static binary lens cannot reproduce the prolonged and complicated post-peak behaviour captured by the observations, which necessitates the consideration of second-order effects. In particular, the long-duration light curve exhibits a significant annual-parallax signal,  while lens orbital motion effects are also strongly detected.}
   {}


   \maketitle
   \nolinenumbers

\section{Introduction}
Gravitational microlensing occurs when a compact foreground “lens” object (such as a planet, star, or stellar remnant) intervenes between the observer and a more distant “source” star, gravitationally deflecting its light and producing a characteristic bell-shaped magnification profile (a “Paczynski” curve) that can last from a few days to several years \citep{2012RAA....12..947M,2012ARA&A..50..411G,2018Geosc...8..365T}.
The phenomenon depends only on the mass of the lens, not its luminosity, which makes microlensing a remarkably versatile probe. Over the past few decades, microlensing surveys have (i) ruled out Massive Compact Halo Objects (MACHOs) as the dominant dark-matter component of the Milky Way \citep{2005A&A...443..911C,2007A&A...469..387T}; (ii) identified a growing candidate sample of isolated stellar remnants, such as neutron stars and black holes \citep{2016MNRAS.458.3012W,2024A&A...692A..28K,2024ApJ...975..216R}; (iii) uncovered exoplanets from Earth- to Jupiter-mass in wide orbits, including cold super-Earths and multi-planet systems \citep{2006Natur.439..437B,2010ApJ...713..837B,2022A&A...658A..93H}; and (iv) revealed a population of apparently free-floating planets with no detectable host star \citep{2011Natur.473..349S,2017Natur.548..183M}.

These breakthroughs have been driven primarily by large-scale monitoring campaigns such as the Optical Gravitational Lensing Experiment (OGLE) \citep{2015AcA....65....1U},  Microlensing Observations in Astrophysics (MOA) \citep{2001MNRAS.327..868B} and the Korea Microlensing Telescope Network (KMTNet) \citep{2016JKAS...49...37K}, which have collectively released tens of thousands of microlensing alerts, almost all in the direction of the Galactic bulge, where the high stellar density and microlensing optical depth maximise the discovery rate. Full characterisation of many of these events has been enabled by dense, round-the-clock photometry from global follow-up networks such as PLANET \citep{1998ApJ...509..687A}, RoboNet-II \citep{2007P&SS...55..582B,2009AN....330....4T},  $\mu$FUN \citep{2008mmc..confE..38G}, and MiNDSTEp \citep{2008AN....329..248D,2010AN....331..671D}.

A genuinely all-sky census has begun only in the past few years with the advent of newer surveys both from the ground and from space. For example, Gaia DR3 \citep{2023A&A...674A...1G} published a catalogue of 363 microlensing candidates distributed across the entire sky \citep{2023A&A...674A..23W}, many at intermediate and high Galactic latitudes. Independently, the Zwicky Transient Facility (ZTF) uncovered 60 microlensing events in its first three years of operation \citep{2023ApJ...947...24M}, including a significant fraction far from the bulge. Simulations also indicate that Rubin Observatory/LSST will detect thousands of events across the disc and halo \citep{2025ApJS..276...10A}.

Microlensing events discovered outside the crowded bulge fields are of particular interest because they explore a qualitatively different parameter space. In disc fields, the detected sources are often closer than bulge sources, and the corresponding foreground lenses are therefore typically drawn from the nearer Galactic disc. In addition, the disc-disc geometry usually implies smaller lens-source relative proper motions, so these events tend to last longer than typical bulge events \citep{2019ApJ...871..205S, 2020ApJS..249...16M}. This means that terrestrial parallax and astrometric signals are comparatively larger, which helps us place stronger constraints on the lens masses, even for dark objects such as isolated black holes, neutron stars and white dwarfs \citep{2022ApJ...933...83S, 2023ApJ...955..116L}. Second, the far lower stellar density and extinction at intermediate latitudes means blended light is less of a problem, making it far easier to secure spectroscopy of the most bright or high-magnification events. Finally, disc and halo events probe regions with different metallicities, star-formation histories and kinematics from the bulge, allowing us to map the Galaxy’s mass function and companion demographics in environments previously inaccessible to microlensing \citep{2015ApJ...808..132H, 2019MNRAS.489.1742F}.

In short, all-sky microlensing is not merely about extending the survey footprint. Its most important aspect is that it opens a complementary window on Galactic structure and evolutionary pathways that bulge-only samples cannot provide, while probing planetary and stellar-remnant populations that are not detectable in any other way (Fig.~\ref{fig:location}).

In more recent years, a growing body of work has exploited the all-sky microlensing alerts issued by Gaia to characterise events outside the classical bulge fields. Although the current census of disc- and halo-lens events is still modest, it is growing quickly and already exhibits remarkable diversity, underscoring the distinctive parameter space that these off-bulge lines-of-sight probe. The bright five-peak binary event {Gaia16aye} provided the first fully Keplerian orbital solution for a disc microlens and highlighted the diagnostic power of prolonged space-based monitoring \citep{2020A&A...633A..98W}.  The lenses associated with the very long time-scale events {Gaia18cbf} and {Gaia18ajz} were both identified as dark remnants of stellar evolution, rather than main sequence stars \citep{2022A&A...662A..59K, 2025A&A...694A..94H}.  In the high-magnification event {Gaia19bld}, the combination of Gaia and ground-based data yielded a reliable single-lens mass measurement, even though there was no blended light, implying a dark lens \citep{2022A&A...657A..18R}.
Event {Gaia19dke} in the Galactic disc featured a very strong microlensing parallax effect, which manifested as multiple light curve peaks, and provided a good example of how feature-rich single-lens events can be used to constrain the mass of the lens \citep{2024AcA....74...77M}. The binary event {Gaia20bof} revealed mutually degenerate close- and wide-binary solutions, and noted that forthcoming Gaia astrometry is expected to break this degeneracy and pin down the lens masses \citep{2024AJ....168....9B}. Event {Gaia21blx} combined finite-source modelling with a flux-weighted Gaia parallax to derive component masses and kinematics for a G+K binary system in the thin disc \citep{2024A&A...686A.173R}.

The present study continues this systematic effort, using Gaia alerts in concert with dedicated follow-up to probe the microlensing population of the Galactic disc and halo.

In this paper we analyse the microlensing event Gaia21ccu, a bright and unusually long-duration binary event discovered in the Galactic plane, far from the classical bulge microlensing fields. Section~\ref{discovery} outlines the discovery and observational campaign. In Section~\ref{modeling} we model the light curve and quantify the impact of second-order effects, in particular annual parallax and lens orbital motion. Section~\ref{sec:alter} examines possible alternative interpretations, while Section~\ref{physical} combines the microlensing constraints with spectroscopic source characterisation to infer the physical properties of the system. Finally, Section~\ref{conclusion} summarises our results.

\section{Discovery and observations of Gaia21ccu}
\label{discovery}
Gaia21ccu was discovered on the 28th of April 2021 (JD=2459333.27) during routine examination of the photometric data collected by the European Space Agency's (ESA) Gaia space mission, which commenced operations in 2014 \citep{2016A&A...595A...1G}. The main goal of the Gaia mission was to determine the position, proper motion and parallax of over one billion stars, which accounts for about 1\% of the galaxy's total population. As the Gaia satellite scanned the sky, new photometric observations were assessed within 24 hours and potentially interesting transients were identified by the Gaia Science Alerts system \citep{2012IAUS..285..425W} and announced publicly. This channel enabled the astronomical community to provide supporting follow-up observations using ground-based facilities and help classify the nature of these transient phenomena. Specifically in the case of microlensing events, follow-up observations were necessary in order to fill in the gaps between the Gaia observations, and to provide the high-cadence sampling required to characterise any short-term anomalous features in their light curves.

\begin{figure}[!htbp]
  \centering
  \resizebox{\hsize}{!}{\includegraphics{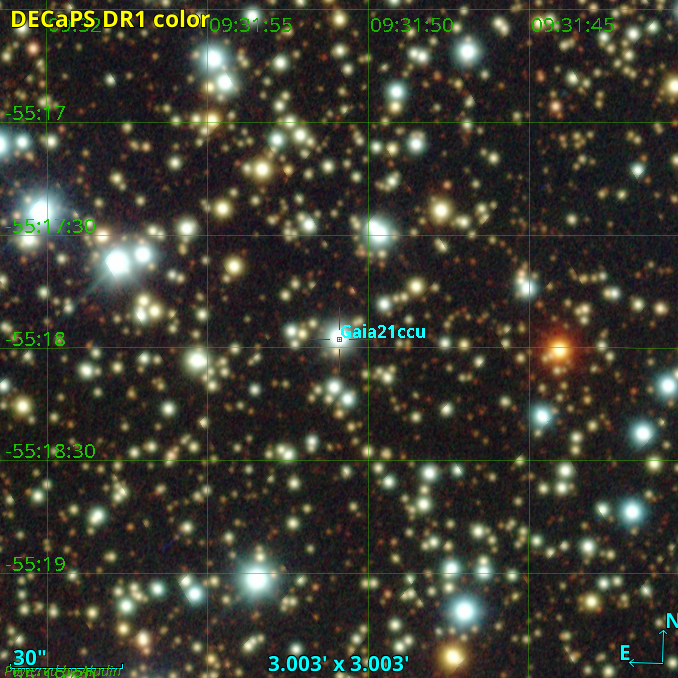}}
  \caption{A $3\arcmin\times3\arcmin$ star field centred on \object{Gaia21ccu}. The image was generated using the Aladin astronomical sky atlas and DECaPS DR1 colour imagery (\url{https://aladin.cds.unistra.fr/}).}
  \label{fig:starfield}
\end{figure}

A public community alert for Gaia21ccu\footnote{IAU Designation AT 2021kpk} was released on the 29th of April 2021 at equatorial coordinates $(\alpha, \delta)_\mathrm{J2000} = (09\textsuperscript{h}31\textsuperscript{m}50.90\textsuperscript{s},  -55^{\circ}17\arcmin57.23\arcsec$) (see Fig.~\ref{fig:location} and Fig.~\ref{fig:starfield}). The corresponding Galactic coordinates are $(l,b) = (277.08558^{\circ}, -2.78053^{\circ})$. The star at these coordinates is relatively bright, with a measured brightness in the Gaia G-band of $G\approx14$ mag, and had exhibited no significant brightness variations in its light curve prior to the date of the alert. When the transient alert was published, it was immediately flagged as a candidate microlensing event because the star had gradually brightened by about 0.4 magnitudes compared to previous observations of its baseline magnitude. After the release of the alert, event Gaia21ccu was also identified in ASAS-SN Sky Patrol data \citep{2017PASP..129j4502K}, as a slow brightening that started around the 16th of March 2021. Follow-up observations commenced almost immediately.

An early classification report based on GEMINI/GMOS-S long-slit spectroscopic observations of Gaia21ccu, obtained on the 28th of April 2021, was issued on the 5th of May 2021 \citep{2021TNSCR1572....1I}. The spectra were obtained with R400 gratings, which provided a resolution power of $R\sim2000$, covering the wavelength range from 400 to 900 nm. No visible emission lines were detected, and the shape of the continuum suggested an A/B type source star.

On 4 June 2021, Kris Stanek from ASAS-SN identified a "big outburst" at the location of Gaia21ccu. This was a clear indication that the source star had just crossed a caustic curve, and that the event should now be considered a binary lens candidate.

Wide-band spectroscopy was obtained with ESO VLT / X-Shooter \citep{2011A&A...536A.105V} on 10 December 2021, providing simultaneous coverage in the UVB, VIS, and NIR arms. The X-Shooter spectra span approximately $0.36$--$2.48\,\mu\mathrm{m}$, enabling analysis of the Balmer series in the optical and the Paschen/Brackett hydrogen lines in the near-infrared.
The slit widths were $1.0''\times 11''$ (UVB), $0.7''\times 11''$ (VIS), and $0.6''\times 11''$ (NIR).
In the NIR arm, the rectified product has a dispersion of $0.06\,\mathrm{nm}$ per pixel and covers $994.02$--$2478.96\,\mathrm{nm}$.
The observing conditions during the sequence were stable and delivered seeing of order $1''$.
The spectra were reduced using the standard ESO pipeline products for nodded slit observations, and the VIS and NIR one-dimensional spectra were corrected for telluric absorption. The ESO pipeline also provided barycentric and heliocentric velocity corrections. The resulting one-dimensional spectra were flux-calibrated to first order and were used for the detailed spectroscopic characterisation presented in Section~\ref{sec:spectra}.

Lower-resolution spectra of Gaia21ccu were also obtained with FLOYDS\footnote{https://lco.global/observatory/instruments/floyds/} and Gemini/GMOS\footnote{https://www.gemini.edu/instrumentation/gmos}. These data provide independent confirmation of the line profiles observed in the X-Shooter spectra and demonstrate that the overall spectral morphology is stable over time. Furthermore, the Gaia DR3 low-resolution BP/RP spectra were used as a consistency check on the continuum shape and hydrogen-line morphology, despite their limited resolving power.

\section{Light-curve modelling}
\label{modeling}
\subsection{Data preparation}

We used photometric measurements from Gaia’s wide $G$ band \citep{2010A&A...523A..48J}, sampled with the relative regularity set by the spacecraft’s scanning law \citep{2016A&A...595A...1G}. The measurements were retrieved from the Gaia Science Alerts (GSA) portal \citep{2021A&A...652A..76H}. Because the photometry is distributed without per-point uncertainties, we estimated photometric errors following the prescriptions of \citet{2022A&A...662A..59K}.

We downloaded aperture-photometry light curves from the ASAS-SN Sky Patrol database \citep{2014ApJ...788...48S,2019MNRAS.485..961J}. We explicitly chose the ASAS-SN aperture photometry over difference imaging for this target because it is bright and isolated; in such cases, the aperture products provide higher S/N and fewer subtraction artefacts.

Follow-up observations from the Las Cumbres Observatory (LCO) \citep{2013PASP..125.1031B} were obtained under the OMEGA Key Project \citep{2024AJ....168....9B}. Raw frames were processed with the standard LCO pipeline (bias/flat correction) and measurements were obtained using aperture photometry, for the same reasons as before, and calibrated to the Gaia DR3 photometric system \citep{2023A&A...674A...1G, 2024PASP..136f4501S}.

Additional follow-up photometry was obtained through the Black Hole Target Observation Manager (BHTOM\footnote{https://bhtom.space}), a web-based platform for coordinating time-domain observations with a heterogeneous network of telescopes. BHTOM is based on the open-source Target and Observation Manager Toolkit\footnote{https://github.com/TOMToolkit} developed by Las Cumbres Observatory, and provides infrastructure for collecting, processing, calibrating, and sharing photometric time-series data. The BHTOM data included observations from REM ROS2 \citep{2004SPIE.5492.1613C} and ROAD \citep{2012JAVSO..40.1003H} telescopes.
The BHTOM reductions used here were processed through its standard photometric workflow, which uses the CCDPhot \citep{2025RMxAC..59..167M} and Cambridge Photometric Calibration Server \citep{2019CoSka..49..125Z}. The resulting photometry was standardised to Gaia synthetic photometric passbands \citep{2023A&A...674A...3M}, with zero-point determined per each frame together with the colour-term correction. The photometric error measurements included both instrumental and zero-point determinations.

We also included I-band observations obtained by the OGLE project, which provided extensive coverage of the baseline, going back to 2013. There were two independent OGLE data sets because the star was in two of the OGLE fields.

We removed measurements with missing flux/magnitude or bad quality flags, and rejected obvious outliers (single-epoch $|{\Delta m}|>5\sigma$ relative to a running median) in all data sets.

In order to speed up computation for our initial modelling runs, we used a restricted data set, which included Gaia, LCO, ASAS-SN and AAVSO, i-band data. Each of these data sets was then binned using 1-day inverse-variance-weighted bins. To preserve sharp features near caustic approaches/crossings, areas where the magnification gradient is large, we reverted to unbinned cadence within windows identified by preliminary models and by rapid monotonic changes in adjacent points. This adaptive binning technique is employed in binary-lens analyses to avoid smearing caustic structure \citep{2019MNRAS.487.4603T}.

Once we identified the families of models that best matched the data, we repeated full fits around those previously identified solutions with the complete data set. The total number of data points fitted was $N_{i}=1079$ for the restricted data set and $N_{f}=4480$ for the full data set.

\subsection{Modelling}
To characterise the event we employed the {\tt{pyLIMA}} microlensing-fitting package \citep{2017AJ....154..203B}, which provides a flexible interface to the {\tt{VBBinaryLensing}} \citep{2018MNRAS.479.5157B} magnification kernel and an {\tt{emcee}} Markov-chain engine for Bayesian inference \citep{2013PASP..125..306F}. Because the light curve exhibits a pronounced caustic-crossing signature and spans more than one observing season, we adopted as our fiducial description a uniform-source, binary-lens model which includes annual parallax. This choice ensures that the dominant second-order effects, with finite-source smoothing at the caustics and the apparent acceleration of the line of sight due to Earth’s orbit, are incorporated self-consistently from the outset.

In the first stage we employed {\tt pyLIMA}'s differential–evolution (DE) algorithm to map the nine–dimensional parameter space, \{$t_{0},u_{0},t_{\mathrm E},q,s,\alpha,\rho,\pi_{EN},\pi_{EE},\{F_{S,i},F_{B,i}\}_i$\}, where
\begin{itemize}
  \item \(t_{0}\) is the epoch of closest approach between the source and
        the binary‐lens centre of mass.
  \item \(u_{0}\) is the (signed) impact parameter at \(t_{0}\),
        measured in units of the angular Einstein radius \(\theta_{\mathrm E}\).
  \item \(t_{\mathrm E}\) (the Einstein timescale) is the time required
        for the source to cross one \(\theta_{\mathrm E}\), i.e.
        \(t_{\mathrm E}=\theta_{\mathrm E}/\mu_{\mathrm rel}\),
        where \(\mu_{\mathrm rel}\) is the lens–source relative proper motion.
  \item \(q = M_{2}/M_{1}\) denotes the mass ratio of the
        secondary to the primary lens component, with the smaller body placed on the right of the system.
  \item \(s\) is the instantaneous projected separation between the two
        components, again in units of \(\theta_{\mathrm E}\); the
        close, intermediate, and wide topologies correspond
        to \(s\lesssim1\), \(s\approx1\), and \(s\gtrsim1\), respectively.
  \item \(\alpha\) is the angle (anticlockwise)
        between the lens trajectory and the binary axis, measured in radians.
  \item \(\rho=\theta_{*}/\theta_{\mathrm E}\) is the normalised angular
        source radius, where \(\theta_{*}\) is the stellar angular radius of the source star.
  \item \(\boldsymbol{\pi}_{\mathrm E} =
        (\pi_{\mathrm E,N},\,\pi_{\mathrm E,E})\) is the microlens parallax
        vector; its magnitude
        \(\pi_{\mathrm E}=\mathrm{AU}/\tilde{r}_{\mathrm E}\)
        relates the projected Einstein radius
        \(\tilde{r}_{\mathrm E}\) to the physical scale of the event, while
        its orientation follows the lens–source relative proper motion on
        the sky (\(N\) and \(E\) are equatorial‐coordinate components) \citep{2000ApJ...542..785G}.
   \item  $\{F_{S,i},F_{B,i}\}$ are the source and blend fluxes in that bandpass/dataset. The model        flux is computed as $F_i(t)=F_{S,i} A\bigl(t\bigr)+F_{B,i}$, where
        $A\bigl(t\bigr)$ is the magnification of the source at time $t$.
\end{itemize}

For each trial set of nonlinear parameters, the source and blend fluxes were determined by linear least squares separately for each dataset, rather than being included as additional DE search dimensions.

DE populations were initialised several times with broad, uniform priors in \(\log q\) and \(\log s\).

The initial searches explored both close ($s<1$)
and wide ($s>1$) configurations, followed by
dedicated topology-specific searches and local
refinements\footnote{The ranges used for global
optimisation are distinguished from the parameter
bounds and priors subsequently adopted for
posterior sampling.}.

In parallel we ran the {\tt RTModel} platform \citep{2024A&A...688A..83B}, which selects starting points from a comprehensive template library that spans every caustic topology and refines each with a fast Levenberg–Marquardt descent, modified by a “bumper’’ mechanism to assist it in not getting trapped in local minima. The best close and wide {\tt RTModel} solutions were subsequently compared with the results of the {\tt pyLIMA} DE population run, to ensure that the solutions identified were compatible and corresponded to plausible regions of parameter space.

The search ranges and the complementary topology
checks are described in
Appendix~\ref{app:sampling-bounds}.
\begin{figure*}[!htbp]
  \centering
  \includegraphics[width=17cm]{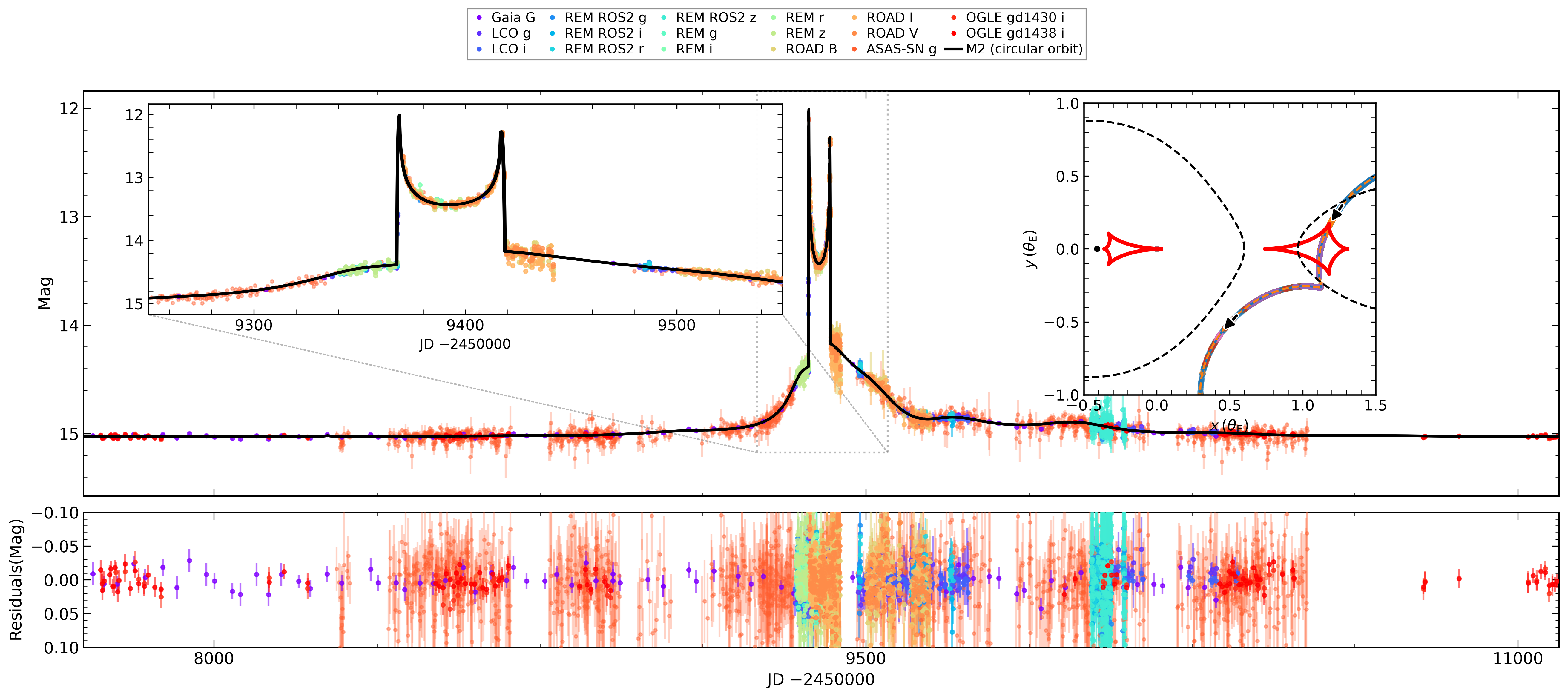}
  \caption{
  Light curve of the microlensing event \object{Gaia21ccu}
  with the best-fitting circular-orbit binary-lens model (M2), including annual parallax.
  The black curve is the model, and coloured points indicate
  the individual data sets, observatories, and passbands after
  transformation to a common flux scale, using the ASAS-SN
  $g$-band data as the display reference.
  The left inset zooms in on the caustic-crossing and peak region.
  The right inset shows the binary-lens caustic
  structures and projected source trajectories in the lens plane,
  in units of $\theta_{\rm E}$.
  The arrows indicate the direction of source
  motion with increasing time.
  The lower panel shows residuals relative to
  M2.
  Times are expressed as JD$-2450000$.
  }
  \label{fig:lightcurve}
\end{figure*}

We found that solutions with $s>1$ were strongly preferred in all runs, so we subsequently concentrated on exploring the wide topology.
In fact, the best close-topology static solution we identified had a \(\chi^2=10577.408\), compared with \(\chi^2=4696.747\) for the best wide static solution. After establishing a satisfactory binary-lens model with annual parallax (model M1), we explored whether allowing orbital motion between the lens components improved the fit. Modelling orbital motion requires introducing three additional parameters $\{v_{\parallel},v_{\perp},v_{\mathrm r}\}$, where
$v_{\parallel}\equiv(1/s)\,{\rm d}s/{\rm d}t$ is the fractional rate of change of the projected separation,
$v_{\perp}\equiv{\rm d}\alpha/{\rm d}t$ is the sky-plane rotation rate of the binary axis, and
$v_{\mathrm r}\equiv(1/s)\,{\rm d}s_z/{\rm d}t$ captures line-of-sight evolution of the separation,
evaluated about the reference separation $s_0$ at the orbital reference epoch $t_{0,{\rm om}}= 2459486.28$. This parameterisation follows \citet{2011ApJ...738...87S} and \citet{2021MNRAS.505..126B} \footnote{For the standard {\tt pyLIMA} conventions see \url{https://pylima.readthedocs.io/en/latest/source/Conventions.html}}.
We found that when we included orbital motion, the fit improved significantly (model M2).

Finally, we examined whether a full Keplerian description further improved the fit (model M3). This requires introducing two additional parameters,
$\{r_s,a_s\}$, where $r_s\equiv s_z/s$ encodes the instantaneous 3D tilt of the binary axis (ratio of radial to projected separation) and $a_s$ scales the true semimajor axis relative to the instantaneous three-dimensional separation in the adopted pyLIMA mapping (\(\hat a=a_s\sqrt{s^2+s_z^2}\), in Einstein-radius units).

Our results are summarised in
Table~\ref{tab:pyLIMA_best_fit}, and the
circular-orbit model (M2) is shown in
Fig.~\ref{fig:lightcurve}.

It is worth noting that the event evolved over an
exceptionally long timescale.
The geocentric Einstein timescale is about 1500~d
for the explored orbital models, while the observed
light curve remained measurably above baseline for
approximately $2.5$~yr, from the onset of the main rise,
when the event was first alerted, to its eventual
return to baseline.

\subsubsection{Photometric error-bar rescaling}
\label{sec:error-rescaling}

The photometric measurements were obtained with different
telescopes, detectors, filters, and reduction pipelines.
Their reported uncertainties therefore do not necessarily
represent the full scatter about the microlensing model.
Following the prescription of \citet{2012ApJ...755..102Y},
we renormalised the photometric uncertainties separately
for each dataset according to
\begin{equation}
\sigma'_{i,j}
= k_i\sqrt{\sigma_{i,j}^{2}+e_{\min,i}^{2}},
\label{eq:error-rescaling}
\end{equation}
where $\sigma_{i,j}$ is the original magnitude uncertainty
of observation $j$ in dataset $i$.
The coefficient $k_i$ rescales the reported uncertainties,
while $e_{\min,i}$ introduces an additional error floor,
particularly relevant at high magnification.

We determined the coefficients iteratively using our
full-Keplerian model (M3) as a reference, because it had the lowest $\chi^2$ over all the models we explored. Following
\citet{2012ApJ...755..102Y}, we examined the cumulative
$\chi^2$ distributions ordered by magnification.
A non-zero $e_{\min,i}$ was introduced when the
highest-magnification observations showed a significant
excess in their $\chi^2$ contribution, selecting the
smallest floor that sufficiently reduced this excess.
The factor $k_i$ was then determined by requiring
$\chi_i^2/(N_i-2)\simeq1$, accounting for the two
linear flux parameters fitted per dataset.

After three iterations, the final post-fit coefficients
were adopted and held fixed for all subsequent M1,
M2, and M3 fits. We note that only the LCO $i$-band data required
a non-zero error floor ($e_{\min}=0.02035$ mag), and that
some high-magnification residual structure remained
in individual datasets. The final cleaned light curve
contains $N=4480$ observations from 17 datasets.
The adopted coefficients and individual $\chi^2$
contributions are given in
Appendix~\ref{app:photometric-errors}.

\subsubsection{Model comparison}
We compare the three wide-binary models using the Bayesian Information Criterion $\mathrm{BIC}=\chi^2_{\min}+k\ln N$, where $N=4480$ is the total number of fitted data points and $k$ is the number of free parameters in the model. M1 (with parallax) contains the nine standard microlensing parameters. M2 (with parallax + circular orbital motion) adds three orbital components \((v_{\parallel},v_{\perp},v_{\mathrm r})\), so \(k_2-k_1=3\). M3 (with parallax + full Keplerian motion) further introduces two orbital parameters \((r_{\mathrm s},a_{\mathrm s})\) relative to M2, hence \(k_3-k_2=2\) and \(k_3-k_1=5\). We note that each model also fits two linear flux coefficients per dataset, giving 34 additional nuisance parameters common to all three models.

From Table~\ref{tab:pyLIMA_best_fit}, the optimised minima are \(\chi^2_{\rm M1}=4696.747\), \(\chi^2_{\rm M2}=4465.174\), and \(\chi^2_{\rm M3}=4448.437\). Relative to the model with circular orbital motion (M2), \(\Delta\mathrm{BIC}_{\rm M1-M2}=+206.351\) and \(\Delta\mathrm{BIC}_{\rm M3-M2}=+0.078\). We therefore conclude that orbital motion is strongly favoured over the static model with parallax only, but the models with circular (M2) and full Keplerian (M3) orbital motion are effectively indistinguishable.

The correlations between the parallax and orbital-motion
parameters of M2 are illustrated in
Fig.~\ref{fig:M2_parallax_orbit_corner}.

\begin{table}[t]
\small
\caption{Wide binary-lens models with full annual parallax.}
\label{tab:pyLIMA_best_fit}
\centering
\setlength{\tabcolsep}{2pt}
\begin{tabular}{lccc}
\hline
Parameter & M1 & M2 & M3 \\
\hline
$t_0-2450000$ (d) &  {$9526.4^{+27.2}_{-27.0}$} &  {$9472.9^{+23.5}_{-27.7}$} &  {$9338.0^{+24.8}_{-23.9}$} \\
$u_0$ &  {$1.1457^{+0.0048}_{-0.0050}$} &  {$1.1545^{+0.0067}_{-0.0052}$} &  {$1.1468^{+0.0062}_{-0.0064}$} \\
$t_{\mathrm{E,geo}}$ (d) &  {$1157.1^{+16.6}_{-14.9}$} &  {$1538.4^{+82.2}_{-58.6}$} &  {$1490.5^{+55.0}_{-47.3}$} \\
$\rho$ ($10^{-3}$) &  {$2.882^{+0.021}_{-0.020}$} &  {$2.980^{+0.022}_{-0.027}$} &  {$3.000^{+0.024}_{-0.029}$} \\
$s$ &  {$1.9504^{+0.0024}_{-0.0025}$} &  {$1.9770^{+0.0036}_{-0.0033}$} &  {$1.9676^{+0.0028}_{-0.0030}$} \\
$q$ &  {$0.2660^{+0.0048}_{-0.0044}$} &  {$0.2628^{+0.0051}_{-0.0060}$} &  {$0.2610^{+0.0052}_{-0.0058}$} \\
$\alpha$ (rad) &  {$1.2976^{+0.0202}_{-0.0202}$} &  {$1.3561^{+0.0151}_{-0.0120}$} &  {$1.4278^{+0.0146}_{-0.0142}$} \\
$\pi_{\mathrm{E},N}$ &  {$0.15446^{+0.00087}_{-0.00089}$} &  {$0.16142^{+0.00173}_{-0.00177}$} &  {$0.15926^{+0.00167}_{-0.00150}$} \\
$\pi_{\mathrm{E},E}$ &  {$0.00388^{+0.00378}_{-0.00370}$} &  {$-0.00741^{+0.00277}_{-0.00261}$} &  {$0.00350^{+0.00371}_{-0.00267}$} \\
$v_\parallel$ (yr$^{-1}$) & $\cdots$ &  {$0.0663^{+0.0052}_{-0.0056}$} &  {$0.0600^{+0.0046}_{-0.0049}$} \\
$v_\perp$ (rad\,yr$^{-1}$) & $\cdots$ &  {$-0.0227^{+0.0058}_{-0.0055}$} &  {$0.0021^{+0.0098}_{-0.0100}$} \\
$v_{\mathrm r}$ (yr$^{-1}$) & $\cdots$ &  {$-0.420^{+0.032}_{-0.026}$} &  {$-0.873^{+0.122}_{-0.157}$} \\
$r_{\mathrm s}$ & $\cdots$ & $\cdots$ &  {$-1.050^{+0.265}_{-0.237}$} \\
$a_{\mathrm s}$ & $\cdots$ & $\cdots$ &  {$4.969^{+1.199}_{-1.400}$} \\
\hline
$\chi^2_{\min}$ &  {$4696.747$} &  {$4465.174$} &  {$4448.437$} \\
$\chi^2_{\min}/N$ &  {$1.04838$} &  {$0.99669$} &  {$0.99295$} \\
$\Delta\mathrm{BIC}$ &  {$+206.351$} &  {$+0.000$} & {$+0.078$} \\
\hline
\end{tabular}
\tablefoot{Model 1 is a uniform finite-source, static binary-lens model. Model 2 adds circular orbital motion. Model 3 adds full Keplerian orbital motion (high-eccentricity region). Entries are posterior MCMC medians and 16th--84th percentile intervals. $N=4480$ data points were fitted. The geocentric timescale uses \(t_{0,\rm par}=2459486.280\), and orbital parameters refer to the same time. The quoted minimum $\chi^2$ values come from local optimisations. $\Delta\mathrm{BIC}$ is relative to M2.}
\end{table}

\subsection{Post-modelling considerations}
\label{sec:alter}
Although the binary-lens models that include both parallax and orbital motion effects provide the best statistical description of the Gaia21ccu data, we note that long-duration “baseline” structure and slow post-peak trends can, in principle, arise from effects unrelated to lens orbital motion. In particular, low-level intrinsic variability of the source, unresolved multiplicity of the source (or additional unresolved light in the photometric aperture), or subtle systematics in heterogeneous datasets can imprint broad features that mimic, or partially absorb into, higher-order microlensing terms. We therefore carry out a set of sanity checks to assess whether any of these effects could plausibly account for the long-term behaviour, and to what extent they might bias the interpretation of the second-order microlensing signal.

\subsubsection{Is the source a variable star?}
Long-timescale baseline structure can, in principle, be produced by intrinsic variability of the source, by variable blended light, or by low-level systematics in heterogeneous photometric data. We therefore searched for coherent periodic signals in the available baseline photometry before interpreting the slow post-peak structure as a microlensing effect.

We first examined the Gaia $G$-band photometry available through the Gaia Science Alerts website. We stress that this is not the full Gaia epoch photometry, which had not yet been released at the time of writing. For the pre-peak baseline we restricted the analysis to epochs $t \le 2458700.0$ (HJD) and computed a Lomb--Scargle periodogram. We identified local maxima in the power spectrum and extracted the ten strongest candidate periods. None of these candidate periods yields a convincing repeatable modulation: when folding the baseline light curve on each of the highest-power periods and overlaying the best-fit sinusoid implied by the Lomb--Scargle model, the phased data do not show a coherent sinusoidal-like pattern. We repeated the same procedure on the post-peak baseline and likewise found no stable, significant period that recurs in both time segments.

The OGLE data provide a more sensitive test. Gaia21ccu falls in two independent OGLE fields, giving two independently reduced calibrated $I$-band light curves. Using only the OGLE baseline data, defined here as epochs $t \le 2458913.5$, we find a coherent low-amplitude periodic signal in both OGLE reductions. The strongest peak in the joint Lomb--Scargle periodogram occurs at
$P = 1.641795~{\rm d}$,
with the expected daily-alias structure also present. The two OGLE fields independently recover the same period within the resolution of the search. Folding the OGLE baseline data on this period reveals a coherent, low-amplitude modulation. A two-harmonic Fourier template provides a substantially better description than a pure sinusoid, so we describe the signal as periodic rather than strictly sinusoidal. The resulting peak-to-peak amplitude is quite low, approximately $\Delta I_{\rm p2p} \simeq 0.034~{\rm mag}$.

We then asked whether this periodic signal is still present during the magnified part of the OGLE light curve. To avoid using the event itself to define the variability, the period and Fourier template were fixed from the OGLE baseline alone. We subtracted the fiducial Model 3 microlensing light curve, which includes annual parallax and full Keplerian orbital motion, from the full OGLE data and searched the residuals for the same phase-locked template. We focused in particular on the OGLE-covered interval $2459956.5 \le t \le 2460345.8$,
which samples a modestly magnified part of the light curve. This window contains 15 points in one OGLE field and 17 points in the other, with good phase coverage at the adopted period. The fixed-period signal is recovered in the Model-3-subtracted residuals with an amplitude comparable to that measured in the baseline data. In the two fields, the recovered peak-to-peak amplitudes are of order $0.032$--$0.035$ mag, depending on whether the variability is parameterised as source-associated or blend-associated flux \citep{2006AcA....56..145W}.

This confirms that the short-period signal is identifiable not only in the pre-event OGLE baseline, but also in the OGLE residuals after subtracting microlensing Model 3. However, the OGLE magnification leverage is limited: the available OGLE data reach only $A \simeq 1.165$. At such modest magnification, the variable-source and variable-blend prescriptions are nearly degenerate. If the variable component is the microlensed source, the variability term should be magnified with the source flux; if it is an unresolved blend, the variability should instead be diluted as the source brightens. The present OGLE data are sufficient to recover the fixed-period signal, but not sufficient to distinguish these two cases robustly.

The corresponding periodogram, phase-folded baseline light curve, magnified-window residuals, and amplitude-recovery diagnostic are shown in Fig.~\ref{fig:ogle_variability}.

As an additional check, we folded the ASAS-SN $g$-band data on the OGLE period, using both the baseline subset and the full ASAS-SN light curve. No coherent modulation is recovered. Given that the OGLE signal has a peak-to-peak amplitude of only $\simeq0.034$ mag, this is expected: the ASAS-SN data, although dense, are not sufficiently precise to isolate such a low-amplitude periodic term.

At present, the two OGLE light curves provide the clearest ground-based evidence for this short-period variability; the full Gaia epoch photometry to be released in Gaia DR4 should provide an important independent test.

The $P\simeq1.64$~d modulation raises the possibility of $\gamma$~Doradus-type variability, although its light-curve morphology is not characteristic of this class. Moreover, the spectroscopic temperature, $T_{\rm eff}\simeq9800$~K (Section~\ref{sec:spectra}), places the source well to the hot side of the $\gamma$~Doradus instability strip, and the \texttt{astroARIADNE} fit constrained by the Balmer-line classification likewise favours the hotter solution (Appendix~\ref{app:ariadne}).

We also note that the source is unlikely to be a cataclysmic variable, since the spectra do not show the strong emission-line signatures typically associated with CVs.

We conclude that Gaia21ccu shows a real, low-amplitude, short-period signal in the OGLE data. Its origin, whether in the microlensed source or unresolved blended light, cannot be determined securely from the available OGLE magnification range. In either case, the signal is too small and its period too short to explain the long-duration post-peak structure that motivates the parallax and orbital-motion modelling.

\subsubsection{Is there evidence of a double source?}
\label{sec:blend}
The Gaia DR3 counterpart of Gaia21ccu is sourceID 5307392453213224448, with mean $G\simeq14.28$. The nearest distinct Gaia DR3 neighbour (sourceID 5307392453196876288) lies $3.67\arcsec$ away and is much fainter ($G\simeq19.36$), so it is unlikely to contribute appreciably to the Gaia photometry of the event or to generate detectable anomalies in the microlensing light curve. This does not, however, exclude an unresolved close companion to the source. We therefore performed several checks to assess whether the data show signatures that would motivate a double-source interpretation.

First, we examined the Gaia DR3 IPD GoF\footnote{Image Parameter Determination Goodness-of-Fit} harmonic amplitude at the source position. This quantity measures how strongly the goodness-of-fit of Gaia's image-parameter determination varies with scan direction, and it tends to be elevated for sources with non-pointlike structure or partially resolved multiplicity. For Gaia21ccu the reported harmonic amplitude is small, providing no indication that Gaia resolves any non-isotropic structure at the source location.

Second, because microlensing magnification is intrinsically achromatic, a double source with components of different colour can manifest as time-dependent chromaticity as the relative contribution of each component changes with magnification. To search for such effects, we performed the same colour-consistency test using two independent datasets: AAVSO $V/I$ photometry and LCO $g/i$ photometry. In each case we converted magnitudes to fluxes, matched quasi-simultaneous measurements within a fixed time window, and examined the flux--flux relation in successive time bins to search for changes in the best-fitting linear relation (equivalently, changes in the effective colour). In both the AAVSO and LCO analyses, the bin-to-bin relations are consistent within the scatter and do not show a coherent evolution with event phase. We therefore find no compelling chromatic signature that would motivate a double-source interpretation.

Finally, we tested whether the Gaia $G$ photometry shows any dependence on Gaia's scan direction. Using scan-angle information from a Gaia Observing Schedule Tool (GOST) query, we converted the scan timestamps to Julian dates and matched them to Gaia $G$ epochs within a 5-minute window (restricting to JD$\le2459140.5$ and excluding entries flagged as untrusted). We then examined $G$ magnitude as a function of scan angle and found no significant correlation. This scan-angle photometry test is related to, but not the same as, the IPD GoF harmonic-amplitude diagnostic. The IPD statistic tracks scan-angle-dependent PSF-fit residual behaviour in Gaia's astrometric/photometric image modelling, whereas the $G$--scan-angle plot directly tests whether the reported fluxes depend on spacecraft orientation. Both checks are consistent with a single unresolved source with no detectable scan-angle-dependent systematics.

Taken together, these diagnostics do not provide compelling observational evidence in favour of a double-source interpretation. Nevertheless, given the angular-resolution limits of Gaia and the finite precision and cadence of the available multi-band photometry, a faint unresolved companion cannot be definitively excluded. We therefore regard the source as effectively single for the modelling, but we also explore binary-lens, double-source microlensing models to assess whether such scenarios can improve the fit or provide a viable alternative explanation of the long-term features.

\subsubsection{Considering binary-lens, double-source models}
Motivated by the possibility of an unresolved companion to the source, we also explored binary-lens, double-source models, in which two independent sources are lensed by the same binary lens. In this parameterisation, the primary source follows a standard binary-lens trajectory described by $(t_0,u_0,t_{\rm E},\rho,\alpha)$, together with the binary-lens geometry $(s,q)$, annual parallax $(\pi_{\rm E,N},\pi_{\rm E,E})$, and a linearised lens orbital-motion prescription. The second source is introduced through offsets in the trajectory parameters $(\Delta t_0,\Delta u_0)$ and its own normalised source size $\rho_2$, while its flux contribution is allowed to differ between passbands through independent flux ratios $q_{\rm flux}$.

Across the binary-lens, double-source models that we explored, we did not find any solution that provides a competitive alternative to the single-source orbital models we explored. Although the additional source can absorb some broad, smooth structure in the light curve, the resulting fits remain substantially poorer than our lowest-chi-square single-source models. This is the opposite of what would be expected if the long-term post-peak structure were primarily caused by a second microlensed source. Moreover, because the double-source models introduce several additional degrees of freedom, including the second-source trajectory offsets, source size, and multi-band flux ratios, they would be penalised even more strongly by information criteria.

The behaviour of the fits also argues against a physically meaningful double-source interpretation. In practice, the optimisation tends to use the second source as a flexible nuisance component rather than as a distinct source producing well-defined microlensing features. The additional source is driven towards parameter regimes that are difficult to interpret physically, and its contribution becomes largely degenerate with smooth long-term trends, blended light, or residual systematics. Such solutions do not remove the need for the parallax and orbital-motion terms included in M2 and M3.

This conclusion is consistent with the independent diagnostics discussed in the previous subsection. A second source with a substantial flux contribution, especially if it had a different colour from the primary source, would naturally motivate detectable chromatic evolution, scan-angle-dependent Gaia photometry, or other signs of unresolved multiplicity. We find no compelling evidence for such effects.

\section{Physical interpretation}
\label{physical}
\subsection{Source star characterisation}
\begin{figure}[!htbp]
  \centering
  \resizebox{\hsize}{!}{\includegraphics{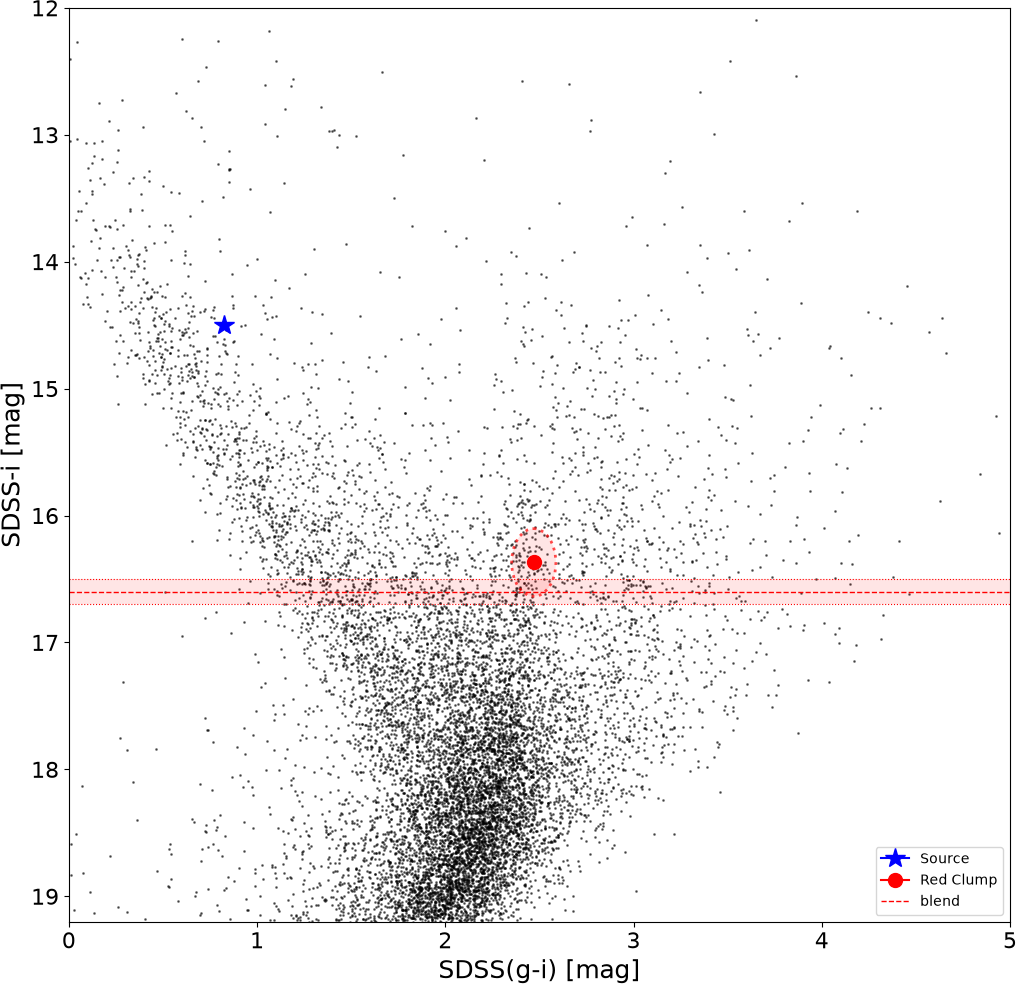}}
  \caption{Field colour–magnitude diagram for Gaia21ccu, constructed from SDSS-$g$ and SDSS-$i$ LCO reference photometry. The source position is shown in blue. The red oval marks the approximate location of the red clump, although it is sparsely populated in this field. The horizontal line denotes the $i$-band blend magnitude inferred from the microlensing fit. The CMD is truncated at $i=19.2$ mag to exclude
the faint region affected by incomplete $g$-band photometry and large colour uncertainties.}
  \label{fig:cmd}
\end{figure}

The colour--magnitude diagram (CMD) in Fig.~\ref{fig:cmd} was constructed
from the calibrated LCO SDSS-$g$ and SDSS-$i$ photometry in the immediate
field of Gaia21ccu. The measurements were extracted from a pair of
reference images obtained with the same telescope and camera on the same
night.

The field is relatively sparse in red giants and exhibits only a weakly defined red-clump (RC), whose approximate centroid we estimate at $(g-i,i)_{\mathrm{RC}}\simeq
(2.47,16.37)$, marked by the red oval in the figure, with empirical
dispersions $\sigma_{g-i}\!\sim\!0.24$ and $\sigma_i\!\sim\!0.53$.
The microlensed source, marked by the blue star symbol, lies well to the blue of this locus, with an observed colour $(g-i)=0.83$, and magnitude $i=14.50$.

Because the RC is poorly populated and the event lies outside the Galactic bulge, we do not use the CMD to infer extinction, distance, or source angular size. The CMD serves only as a visual diagnostic confirming that the source is significantly bluer than typical red-giant stars in the field. The blend magnitude inferred from the light-curve model ($i\approx16.6$ mag) is indicated by the horizontal dashed line; its colour is poorly constrained due to the negligible blend flux in the $g$ band.

The event lies within the footprint of the DECam Plane Survey (DECaPS)~DR1 \citep{2025ApJ...992...39Z}. Independent DECaPS-based stellar parameters supplied by M.~Rabus (priv.\ comm.) were combined with the Gaia parallax measurement of $0.32 \pm 0.01$~mas as priors for an initial \texttt{astroARIADNE} SED analysis. This first fit converged on a relatively cool solution consistent with the DECaPS estimate.
The Balmer-line analysis in Sect.~\ref{sec:spectra}, however, placed the source at a substantially higher effective temperature, showing that the broadband fit had selected the cooler branch of the temperature--extinction degeneracy. We therefore performed a second SED fit using the spectroscopic constraints. The DECaPS values and both SED solutions are compared in Table~\ref{tab:source_params} of Appendix~\ref{app:ariadne}.

\subsection{Spectroscopic characterisation}
\label{sec:spectra}
We characterise the Gaia21ccu source star using all available spectroscopic observations, with primary emphasis on the X-Shooter data, which provide the highest signal-to-noise ratio and the broadest wavelength coverage. Since absolute flux calibration and slit losses can bias the spectral energy distribution, our classification is based primarily on continuum-normalised line-profile diagnostics rather than on the overall continuum shape.

For the line-based modelling we use synthetic spectra from the PHOENIX library \citep{2013A&A...553A...6H}, convolved to the instrumental resolving power and compared to the observed spectrum in selected diagnostic windows. The fitting focuses on the shapes of the absorption lines (especially Balmer wings), and uses local continuum normalisation to reduce sensitivity to arm-to-arm response and absolute flux calibration.

\paragraph{Wide-band continuum and consistency checks:}
To provide a global view of the spectral energy distribution, we construct a stitched continuum spectrum by combining the X-Shooter UVB, VIS, and NIR arms. Prior to stitching, the individual arms are scaled to a common flux level using their wavelength-overlap regions, and noisy edge regions at the ends of each arm are trimmed. The resulting spectrum spans approximately $0.36$--$2.48\,\mu\mathrm{m}$ and is shown in Fig.~\ref{fig:xshooter_continuum}.

The stitched spectrum is median-binned for clarity and is intended primarily as a qualitative diagnostic of the overall spectral morphology rather than a source of precise photometric constraints. Absolute flux calibration uncertainties, residual slit losses, and telluric-correction systematics at the arm boundaries limit the reliability of the broadband continuum at the $\sim$10--30\% level. Nevertheless, the spectrum is broadly consistent with a hot stellar photosphere with modest reddening.

\paragraph{Balmer-line diagnostics (UVB and VIS):}
The primary constraints on the stellar parameters are obtained from the Balmer series in the optical, which are highly sensitive to effective temperature and surface gravity in early-type stars. In the UVB arm we detect strong Balmer absorption features (H$\delta$, H$\gamma$, H$\beta$). We fit these lines using continuum-normalised windows around each transition: the local continuum is estimated from sidebands adjacent to each line, and the line cores are masked so that the fit is driven by the pressure-broadened wings. Each PHOENIX template was Doppler-shifted over a coarse radial-velocity grid ($v_r=-300$ to $+300~\mathrm{km\,s^{-1}}$ in steps of $10~\mathrm{km\,s^{-1}}$) and convolved to the nominal X-Shooter resolving power using a Gaussian kernel in $\ln\lambda$ (constant-velocity broadening), before being resampled onto the observed wavelength grid. We adopted $R_{\rm UVB}=5100$, $R_{\rm VIS}=11000$, and $R_{\rm NIR}=8100$, corresponding to the slit settings used in our observations (UVB: $1.0^{\prime\prime}$, VIS: $0.7^{\prime\prime}$, NIR: $0.6^{\prime\prime}$).

\begin{figure*}[!htbp]
  \centering
  \includegraphics[width=17cm]{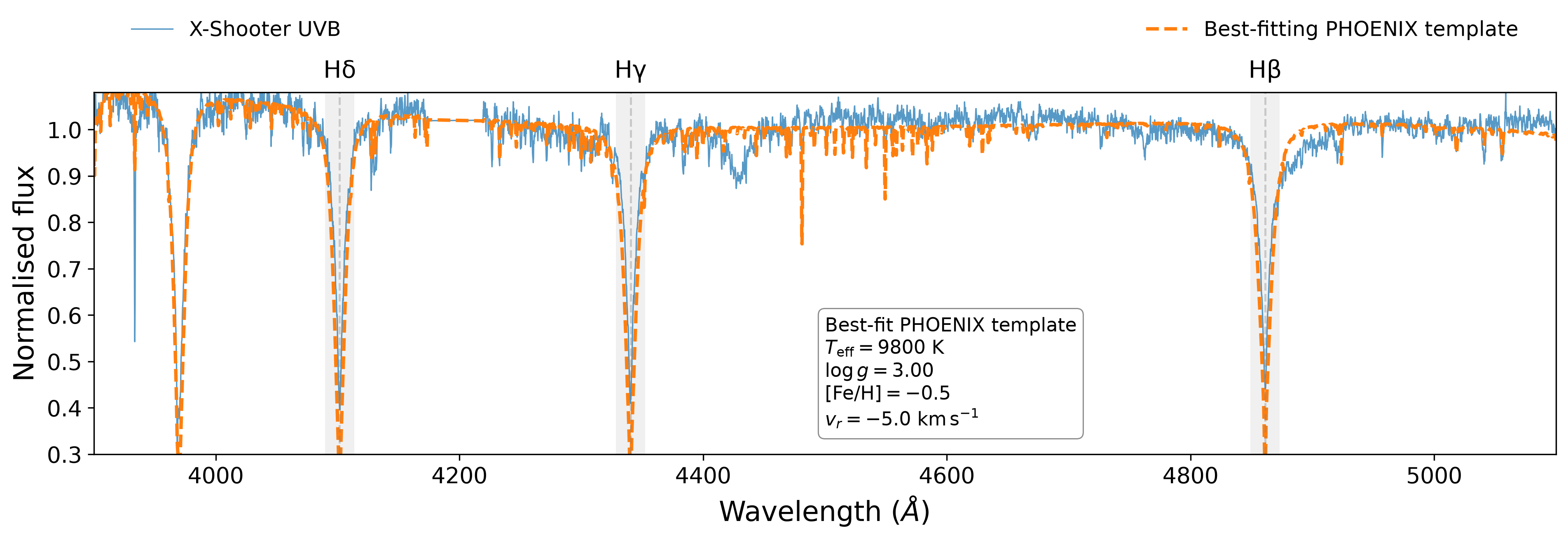}
    \caption{Continuum-normalised X-Shooter UVB spectrum of Gaia21ccu (blue) in the H$\delta$, H$\gamma$, and H$\beta$ regions compared to the best-fitting PHOENIX template (orange dashed). The fit uses local sideband normalisation and masks the line cores, so it is driven primarily by the pressure-broadened wings. The best-fit parameters for the UVB Balmer wings are $T_{\rm eff}=9800\,\mathrm{K}$, $\log g=3.00$, $[\mathrm{Fe/H}]=-0.5$, with a small radial-velocity shift ($\mathrm{RV}\simeq-5\,\mathrm{km\,s^{-1}}$). For visualisation, the spectra are normalised using a polynomial continuum across the displayed wavelength range. Minor residuals in the broader continuum-normalised regions likely reflect continuum placement and grid limitations rather than a physical inconsistency.}
  \label{fig:balmer_uvb}
\end{figure*}

The best-fitting PHOENIX template to the UVB Balmer wings corresponds to $T_{\rm eff}=9800\,\mathrm{K}$ and $\log g = 3.00$ (Fig.~\ref{fig:balmer_uvb}; Table~\ref{tab:spectro_fit}), placing the source in the late-B to early-A temperature regime and favouring relatively low surface gravity compared to a high-gravity dwarf. We note that broad residual structure in the continuum-normalised data-to-model ratio can remain across the Balmer region, reflecting continuum placement, residual instrumental response, and imperfections of the synthetic grid; this does not affect the qualitative classification because the fit is driven by the Balmer-wing morphology.

As an independent consistency check, we apply the same continuum-normalisation approach to the H$\alpha$ line in the VIS arm (Figure~\ref{fig:ha_appendix}). Using the UVB best-fit template, the overall absorption profile and wing morphology are reproduced at the qualitative level. Small residual discrepancies are expected when comparing Balmer lines across different arms and normalisation schemes, and can reflect a combination of continuum-placement differences, residual telluric structure, imperfect instrumental line-spread modelling, and limitations of the model atmospheres for H$\alpha$. We therefore use H$\alpha$ as an independent consistency check, while basing the adopted best-fit parameters on the spectral regions with the strongest diagnostic power.

\paragraph{Multi-instrument line-profile comparison:}
Figure~\ref{fig:balmer_overlay} shows the H$\beta$ line profiles from X-Shooter overlaid with lower-resolution spectra obtained with Gemini/GMOS, FLOYDS, and the Gaia BP/RP spectrophotometer. The agreement in the presence and overall morphology of the Balmer absorption across instruments supports the interpretation that these features are intrinsic to the source star and not dominated by reduction artefacts or blended light.

\paragraph{Near-infrared diagnostics:}
Additional consistency checks are provided by the near-infrared spectrum. We detect Br$\gamma$ absorption near $2.166\,\mu$m, consistent with a hot stellar photosphere (Figure~\ref{fig:nir_brgamma}). In contrast, we do not observe prominent CO bandhead absorption near $2.29\,\mu$m (Figure~\ref{fig:nir_co}), which is commonly associated with late-type giants and supergiants. The absence of strong CO absorption, together with the Balmer and Br$\gamma$ diagnostics, supports the conclusion that the slit flux is dominated by a hot photosphere, consistent with the microlensing-based inference that any blended light contribution is small.
\begin{table}
\centering
\caption{Best-fitting PHOENIX template parameters.}
\label{tab:spectro_fit}
\begin{tabular}{lc}
\hline
Parameter & Value \\
\hline
$T_{\rm eff}$ [K] & $9800$ \\
$\log g$ [cgs] & $3.00$ \\
Metallicity [dex] & $-0.5$ \\
Radial velocity [km\,s$^{-1}$] & $-5$ \\
$n_{\rm pts}$ (fit) & $3499$ \\
\hline
\end{tabular}
\tablefoot{Parameters obtained by fitting the continuum-normalised UVB Balmer wings (H$\delta$, H$\gamma$, H$\beta$), with the line cores masked.}
\end{table}

\paragraph{Extinction, metallicity, and adopted classification:}
Because our spectroscopic inference is based on continuum-normalised line profiles, it does not provide a robust independent measurement of extinction. The metallicity in the PHOENIX comparison is drawn from a discrete grid and is only weakly constrained by Balmer-line fitting; we therefore treat $[\mathrm{Fe/H}]$ as indicative within the explored templates rather than as a precise abundance determination.

Taken together, the optical and near-infrared spectroscopic diagnostics robustly place the Gaia21ccu source star in the late-B to early-A temperature regime and favour relatively low surface gravity compared to a typical high-gravity dwarf. These constraints inform the priors used in the microlensing physical inference with \textsc{pyLIMASS}. A supplementary broadband SED analysis is presented in Appendix~\ref{app:ariadne}; it is used only as a consistency check because the unconstrained SED fit favours a substantially cooler solution than the Balmer- and Br$\gamma$-based classification.

\subsection{Physical parameter estimation}
\label{sec:pylimass}

We use \textsc{pyLIMASS} \citep{2024AJ....168...24B} to estimate the physical parameters of the Gaia21ccu system by combining microlensing observables with stellar-evolution constraints from isochrones.
\textsc{pyLIMASS} propagates the fitted microlensing parameters (including parallax) together with source constraints (photometry, distance information, and optional stellar-parameter priors) through a self-consistent population model to obtain posterior probability distributions for the source and lens properties, including the lens mass and distance.

For our \textsc{pyLIMASS} analysis, we use the correlated microlensing posterior from the circular-orbit solution (Model~2). Specifically, we use the fitted Einstein timescale \(t_{\rm E}\), the finite-source parameter \(\rho\), and the microlensing parallax vector components \((\pi_{{\rm E},N}, \pi_{{\rm E},E})\). We further include the calibrated LCO SDSS \(g\) and \(i\) source magnitudes from our CMD analysis, and we incorporate the Gaia DR3 parallax of the source as an external distance constraint.

To ensure consistency with the spectroscopic classification, we impose Gaussian priors on the source atmospheric parameters based on our Balmer-line spectral typing (Section~\ref{sec:spectra}). In the \textsc{pyLIMASS} observable set this is implemented as priors on \(\log_{10}(T_{\rm eff,s})\), \(\log g_{\rm s}\), and \([\mathrm{Fe/H}]_{\rm s}\), centred on the PHOENIX/UVB Balmer-wings best-fit solution with conservative uncertainties:
\(T_{\rm eff,s} = 9800 \pm 700~\mathrm{K}\),
\(\log g_{\rm s} = 3.0 \pm 0.5\),
\([\mathrm{Fe/H}]_{\rm s} = -0.5 \pm 0.5\).

Extinction is treated as a nuisance parameter internal to the \textsc{pyLIMASS} population model; in practice we only enforce a broad physically allowed range (bounded above by the line-of-sight total extinction from dust maps), and we do not interpret the resulting \(A_V\) posterior as an independent, high-precision reddening measurement.

Because the light-curve modelling indicates negligible blended flux in the \(g\) band and no compelling evidence for a double-source interpretation (Section~\ref{sec:blend}), we treat the observed spectrum and the adopted source photometry as being dominated by a single source star. We also treat the baseline photometry conservatively and do not impose a lens-flux constraint.
The \textsc{pyLIMASS} inference is therefore driven by the microlensing parameter posteriors of Model~2 and the spectroscopic source constraints. In this configuration, the physically relevant lens outputs are the lens mass and distance, rather than the atmospheric parameters generated by the internal parameterisation.

We first locate a maximum-likelihood region using the built-in differential-evolution optimiser, and then sample the posterior using an ensemble MCMC.

The \textsc{pyLIMASS} posterior strongly constrains the source distance through the Gaia parallax, yielding \(D_{\rm S}=2.871^{+0.165}_{-0.160}\)~kpc. The total lens mass is \(M_{\rm L}=1.237^{+0.165}_{-0.140}\,M_\odot\), and the lens distance is \(D_{\rm L}=1.636^{+0.104}_{-0.098}\)~kpc. The inferred angular Einstein radius is \(\theta_{\rm E}=1.623^{+0.214}_{-0.185}\)~mas.

\begin{figure}[!htbp]
  \centering
\IfFileExists{Images/Gaia21ccu_pyLIMASS_M2_DL_ML.png}
    {\resizebox{\hsize}{!}{\includegraphics{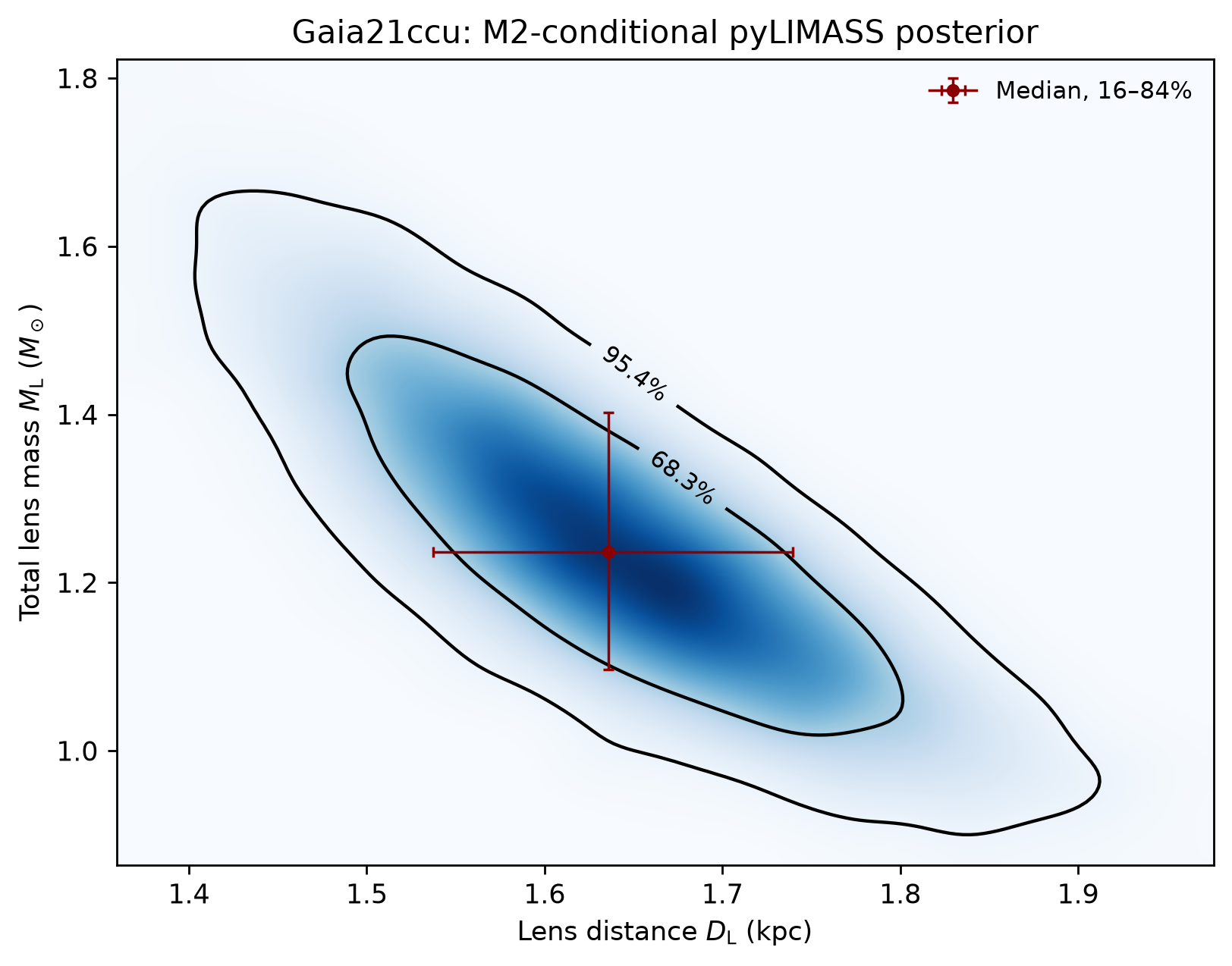}}}{}
  \caption{Joint M2-conditional posterior density for lens distance \(D_{\rm L}\) and lens mass \(M_{\rm L}\) from \textsc{pyLIMASS}. Contours indicate the highest posterior-density regions (levels as labelled). The red marker shows the posterior median and 16th--84th percentile ranges. The inference combines microlensing observables with Gaia source parallax, LCO \(g/i\) source photometry, and spectroscopic priors on the source parameters.
  }
  \label{fig:pylimass_ML_DL}
\end{figure}

Figure~\ref{fig:pylimass_ML_DL} shows the joint posterior density in \((D_{\rm L}, M_{\rm L})\), illustrating the primary mass--distance degeneracy and the location of the highest posterior-density region.

The \textsc{pyLIMASS} results provide the physical parameter estimates adopted in our final interpretation of Gaia21ccu, bringing together the microlensing constraints from our light-curve modelling and the spectroscopically inferred properties of the source star. The resulting physical parameters for the source and lens system are summarised in Table~\ref{tab:physical_params_pylimass}.

A complementary broadband SED analysis with \texttt{astroARIADNE}, including a comparison with the DECaPS estimates, is given in Appendix~\ref{app:ariadne}. The spectroscopy-informed SED fit supports the adopted source characterisation, but the \textsc{pyLIMASS} posterior remains the basis of the physical lens parameters quoted here.

\begin{table}[t]
\centering
\caption{Physical parameter constraints from the M2-conditional pyLIMASS posterior.}
\label{tab:physical_params_pylimass}
\begin{tabular}{lc}
\hline
Parameter & Value \\
\hline
\multicolumn{2}{c}{Lens system}\\
Total lens mass $M_{\rm L}$ [$M_\odot$] & $1.237^{+0.165}_{-0.140}$ \\
Lens distance $D_{\rm L}$ [kpc] & $1.636^{+0.104}_{-0.098}$ \\
Einstein radius $\theta_{\rm E}$ [mas] & $1.623^{+0.214}_{-0.185}$ \\
Relative parallax $\pi_{\rm rel}$ [mas] & $0.261^{+0.034}_{-0.030}$ \\
$\mu_{\rm rel,geo}$ [mas\,yr$^{-1}$] & $0.387^{+0.054}_{-0.047}$ \\
\hline
\multicolumn{2}{c}{Source}\\
Source mass $M_{\rm S}$ [$M_\odot$] & $2.639^{+0.233}_{-0.215}$ \\
Source distance $D_{\rm S}$ [kpc] & $2.871^{+0.165}_{-0.160}$ \\
Source temperature $T_{\rm eff,S}$ [K] & $10071^{+615}_{-585}$ \\
\hline
\end{tabular}
\tablefoot{Quoted intervals are 16th--84th percentiles. Component masses are not tabulated until the correlation with the updated microlensing mass-ratio posterior has been propagated.}
\end{table}

\subsection{Constraints on the lens orbital motion}
\label{sec:kepler_consistency}

Allowing orbital motion substantially improves the fit
relative to the static binary-lens model (M1). However,
although the full Keplerian model (M3) achieves a slightly
lower $\chi^2$ than the circular-orbit model (M2),
their BIC values are practically indistinguishable
($\Delta{\rm BIC}_{\rm M3-M2}=0.078$).
We therefore adopt M2 as our reference description,
without implying that the physical orbit must necessarily be circular.

The light curve primarily constrains the evolving
projected binary-lens geometry and its coupling with
annual parallax. Since the observations cover only
a limited fraction of the possible orbits, the
three-dimensional orbital parameters remain strongly
degenerate. Our extended M3 exploration identified
both lower- and higher-eccentricity solutions
(Table~\ref{tab:kepler_orbit_model3}).
Strong parameter correlations and distinct orbital
solution families hinder MCMC convergence, which
was not formally established in our sampling runs.
The quoted intervals are conditional and provisional.

We therefore cannot reliably determine the eccentricity,
orbital period, or physical semimajor axis of the binary.
The highly eccentric solution remains physically possible, but is not required by the observations.

\begin{table}[t]
\centering
\caption{Model 3 orbital parameters.}
\label{tab:kepler_orbit_model3}
\begin{tabular}{lcc}
\hline
Parameter & Low-$e$ region & High-$e$ region\\
\hline
Eccentricity $e$ & $0.222^{+0.154}_{-0.119}$ & $0.921^{+0.024}_{-0.036}$ \\
Period $P$ [yr] & $13.7^{+5.5}_{-3.0}$ & $152.9^{+59.9}_{-60.2}$ \\
Semimajor axis $\hat a$ [$R_{\rm E}$] & $2.03^{+0.47}_{-0.27}$ & $14.17^{+4.05}_{-3.99}$ \\
\hline
\end{tabular}
\tablefoot{Values are derived from the two separately sampled Keplerian regions (conditional 16th--84th percentiles). The semimajor axis is in Einstein-radius units.}
\end{table}

\section{Summary and conclusions}
\label{conclusion}

We have presented a detailed analysis of the Gaia microlensing event Gaia21ccu (AT~2021kpk), a bright ($G \simeq 14$), long-duration event discovered at low Galactic latitude and monitored by Gaia together with a coordinated network of ground-based facilities. The resulting multi-band light curve exhibits clear caustic-crossing behaviour and a prolonged, structured evolution over multiple observing seasons.

Our main findings can be summarised as follows.
\begin{itemize}
    \item The photometric data are well described by a wide binary-lens microlensing geometry. A static binary lens with annual parallax provides an adequate first-order description, but it cannot reproduce the long-term post-peak structure. Allowing for lens orbital motion yields a substantial improvement. The BIC strongly favours adding orbital motion, but the circular and full Keplerian descriptions are effectively indistinguishable (difference +0.078 for M3 relative to M2). We therefore do not claim a uniquely preferred high-eccentricity orbit.

    \item We performed post-modelling checks to assess whether non-microlensing effects could mimic the long-term light-curve trends. The Gaia baseline shows no stable periodicity, while the two OGLE reductions reveal a coherent low-amplitude signal at $P\approx1.642\,\mathrm{d}$, with $\Delta I_{\rm p2p}\simeq0.034\,\mathrm{mag}$. This signal is too small and too short-period to explain the long-duration post-peak structure. Colour-consistency tests, Gaia scan-angle diagnostics, and binary-lens double-source fits likewise provide no compelling alternative to lens orbital motion. These checks support the interpretation that the post-peak structure primarily reflects genuine orbital motion in the lens system.

    \item The source spectrum is dominated by broad hydrogen absorption features that robustly indicate an early-type photosphere, consistent with a late-B to early-A temperature regime and comparatively low surface gravity. These spectroscopic constraints provide an external anchor on the source properties and motivate the priors used in the physical inference.

    \item Combining the M2-conditional microlensing posterior with the Gaia source-parallax constraint and spectroscopic priors, we used \textsc{pyLIMASS} to infer the physical lens parameters. We find a source distance \(D_{\rm S}\simeq2.871\)~kpc, lens distance \(D_{\rm L}\simeq1.636\)~kpc, total lens mass \(M_{\rm L}\simeq1.237\,M_\odot\), and angular Einstein radius \(\theta_{\rm E}\simeq1.623\)~mas. The remaining uncertainty is dominated by the lens mass--distance degeneracy and the absence of a direct lens-flux constraint.
\end{itemize}

Gaia21ccu adds to the growing sample of long-duration, off-bulge microlensing events for which second-order effects are measurable and physical inferences are therefore attainable. This event illustrates both the diagnostic power of sustained, multi-facility follow-up of Gaia alerts and the importance of incorporating independent source characterisation (in particular spectroscopy) when translating microlensing observables into physical lens properties. Future Gaia astrometric products and high-angular-resolution imaging could provide independent constraints on the relative proper motion and any luminous lens contribution, helping to further test the inferred orbital solution and reduce the remaining mass--distance degeneracy.

\section*{Data availability}

The processed photometric light curves used as input to the microlensing analysis are publicly available at
\url{https://github.com/ytsapras/Gaia21ccu-data}.
The repository contains all 17 datasets.
The photometric uncertainty renormalisation and data-cleaning procedures applied in the final analysis
are described in Sect.~\ref{sec:error-rescaling}.

\begin{acknowledgements}
YT acknowledges the support of DFG priority programme SPP 1992 “Exploring the Diversity of Extrasolar Planets” (TS 356/3-1).
RAS and EB gratefully acknowledge support from the NASA XRP Program, through grant number 80NSSC19K0291.  This work was authored by employees of Caltech/IPAC under Contract No. 80GSFC21R0032 with the National Aeronautics and Space Administration.

BHTOM (https://bhtom.space) is based on the open-source TOM Toolkit by LCO and has been developed with funding from the OPTICON-RadioNet Pilot (ORP) of the European Union's Horizon 2020 research and innovation programme under grant agreement No 101004719 (2021-2025). This project has received funding from the European Union's Horizon Europe Research and Innovation programme ACME under grant agreement No 101131928 (2024-2028).
{\L}.W. acknowledges support from the Polish National Science Centre DAINA grant No. 2024/52/L/ST9/00210.
This work is supported by the Polish MNiSW grant DIR/WK/2018/12.

The OGLE project has received funding from the Polish National Science
Centre grant OPUS-28 2024/55/B/ST9/00447 awarded to AU.

AU acknowledges support from the “Copernicus 2024 Award” of the
Polish FNP and German DFG agencies.

We gratefully acknowledge the contributions of the AAVSO observer community, whose photometric data and metadata resources were used in this study and made available through the AAVSO’s scientific archives.

\end{acknowledgements}

\bibliographystyle{aa}
\bibliography{bibliography}

@INPROCEEDINGS{2012IAUS..285..425W,
       author = {{Wyrzykowski}, {\L}ukasz and {Hodgkin}, Simon},
        title = "{Around Gaia Alerts in 20 questions}",
    booktitle = {New Horizons in Time Domain Astronomy},
         year = 2012,
       editor = {{Griffin}, Elizabeth and {Hanisch}, Robert and {Seaman}, Rob},
       volume = {285},
        month = apr,
        pages = {425-428},
          doi = {10.1017/S1743921312001305},
archivePrefix = {arXiv},
       eprint = {1112.0187},
 primaryClass = {astro-ph.IM},
       adsurl = {https://ui.adsabs.harvard.edu/abs/2012IAUS..285..425W}
}

@ARTICLE{2021TNSCR1572....1I,
       author = {{Gezer}, I. and {Z}, P. and {W}, L. and {G}, M. and {K}, K. and {R.~K.}, A. and {I}, N. and {Z}, J. and {M}, M. and {P}, E. and {H}, S.},
        title = "{WTFU Transient Classification Report for 2021-05-10}",
      journal = {Transient Name Server Classification Report},
         year = 2021,
        month = may,
       volume = {2021-1572},
        pages = {1-1572},
       adsurl = {https://ui.adsabs.harvard.edu/abs/2021TNSCR1572....1I}
}

@ARTICLE{2015AcA....65....1U,
       author = {{Udalski}, A. and {Szyma{\'n}ski}, M.~K. and {Szyma{\'n}ski}, G.},
        title = "{OGLE-IV: Fourth Phase of the Optical Gravitational Lensing Experiment}",
      journal = {\actaa},
         year = 2015,
        month = mar,
       volume = {65},
       number = {1},
        pages = {1-38},
          doi = {10.48550/arXiv.1504.05966},
archivePrefix = {arXiv},
       eprint = {1504.05966},
 primaryClass = {astro-ph.SR},
       adsurl = {https://ui.adsabs.harvard.edu/abs/2015AcA....65....1U}
}

@ARTICLE{2001MNRAS.327..868B,
       author = {{Bond}, I.~A. and {Abe}, F. and {Dodd}, R.~J. and {Hearnshaw}, J.~B. and {Honda}, M. and {Jugaku}, J. and {Kilmartin}, P.~M. and {Marles}, A. and {Masuda}, K. and {Matsubara}, Y. and {Muraki}, Y. and {Nakamura}, T. and {Nankivell}, G. and {Noda}, S. and {Noguchi}, C. and {Ohnishi}, K. and {Rattenbury}, N.~J. and {Reid}, M. and {Saito}, To. and {Sato}, H. and {Sekiguchi}, M. and {Skuljan}, J. and {Sullivan}, D.~J. and {Sumi}, T. and {Takeuti}, M. and {Watase}, Y. and {Wilkinson}, S. and {Yamada}, R. and {Yanagisawa}, T. and {Yock}, P.~C.~M.},
        title = "{Real-time difference imaging analysis of MOA Galactic bulge observations during 2000}",
      journal = {\mnras},
         year = 2001,
        month = nov,
       volume = {327},
       number = {3},
        pages = {868-880},
          doi = {10.1046/j.1365-8711.2001.04776.x},
archivePrefix = {arXiv},
       eprint = {astro-ph/0102181},
 primaryClass = {astro-ph},
       adsurl = {https://ui.adsabs.harvard.edu/abs/2001MNRAS.327..868B}
}

@ARTICLE{2016JKAS...49...37K,
       author = {{Kim}, Seung-Lee and {Lee}, Chung-Uk and {Park}, Byeong-Gon and {Kim}, Dong-Jin and {Cha}, Sang-Mok and {Lee}, Yongseok and {Han}, Cheongho and {Chun}, Moo-Young and {Yuk}, Insoo},
        title = "{KMTNET: A Network of 1.6 m Wide-Field Optical Telescopes Installed at Three Southern Observatories}",
      journal = {Journal of Korean Astronomical Society},
         year = 2016,
        month = feb,
       volume = {49},
       number = {1},
        pages = {37-44},
          doi = {10.5303/JKAS.2016.49.1.37},
       adsurl = {https://ui.adsabs.harvard.edu/abs/2016JKAS...49...37K}
}

@ARTICLE{2023A&A...674A..23W,
       author = {{Wyrzykowski}, {\L}. and {Kruszy{\'n}ska}, K. and {Rybicki}, K.~A. and {Holl}, B. and {Lec{\oe}ur-Ta{\"\i}bi}, I. and {Mowlavi}, N. and {Nienartowicz}, K. and {Jevardat de Fombelle}, G. and {Rimoldini}, L. and {Audard}, M. and {Garcia-Lario}, P. and {Gavras}, P. and {Evans}, D.~W. and {Hodgkin}, S.~T. and {Eyer}, L.},
        title = "{Gaia Data Release 3. Microlensing events from all over the sky}",
      journal = {\aap},
         year = 2023,
        month = jun,
       volume = {674},
          eid = {A23},
        pages = {A23},
          doi = {10.1051/0004-6361/202243756},
archivePrefix = {arXiv},
       eprint = {2206.06121},
 primaryClass = {astro-ph.SR},
       adsurl = {https://ui.adsabs.harvard.edu/abs/2023A&A...674A..23W}
}

@ARTICLE{2023ApJ...947...24M,
       author = {{Medford}, Michael S. and {Abrams}, Natasha S. and {Lu}, Jessica R. and {Nugent}, Peter and {Lam}, Casey Y.},
        title = "{60 Microlensing Events from the Three Years of Zwicky Transient Facility Phase One}",
      journal = {\apj},
         year = 2023,
        month = apr,
       volume = {947},
       number = {1},
          eid = {24},
        pages = {24},
          doi = {10.3847/1538-4357/acba8f},
archivePrefix = {arXiv},
       eprint = {2201.08335},
 primaryClass = {astro-ph.GA},
       adsurl = {https://ui.adsabs.harvard.edu/abs/2023ApJ...947...24M}
}

@ARTICLE{2025ApJS..276...10A,
       author = {{Abrams}, Natasha S. and {Hundertmark}, Markus P.~G. and {Khakpash}, Somayeh and {Street}, Rachel A. and {Jones}, R. Lynne and {Lu}, Jessica R. and {Bachelet}, Etienne and {Tsapras}, Yiannis and {Moniez}, Marc and {Blaineau}, Tristan and {Di Stefano}, Rosanne and {Makler}, Martin and {Varela}, Anibal and {Rabus}, Markus},
        title = "{Microlensing Discovery and Characterization Efficiency in the Vera C. Rubin Legacy Survey of Space and Time}",
      journal = {\apjs},
         year = 2025,
        month = jan,
       volume = {276},
       number = {1},
          eid = {10},
        pages = {10},
          doi = {10.3847/1538-4365/ad91b0},
archivePrefix = {arXiv},
       eprint = {2309.15310},
 primaryClass = {astro-ph.IM},
       adsurl = {https://ui.adsabs.harvard.edu/abs/2025ApJS..276...10A}
}

@ARTICLE{2023A&A...674A...1G,
       author = {{Gaia Collaboration} and {Vallenari}, A. and {Brown}, A.~G.~A. and {Prusti}, T. and {de Bruijne}, J.~H.~J. and {Arenou}, F. and {Babusiaux}, C. and {Biermann}, M. and {Creevey}, O.~L. and {Ducourant}, C. and {Evans}, D.~W. and {Eyer}, L. and {Guerra}, R. and {Hutton}, A. and {Jordi}, C. and {Klioner}, S.~A. and {Lammers}, U.~L. and {Lindegren}, L. and {Luri}, X. and {Mignard}, F. and {Panem}, C. and {Pourbaix}, D. and {Randich}, S. and {Sartoretti}, P. and {Soubiran}, C. and {Tanga}, P. and {Walton}, N.~A. and {Bailer-Jones}, C.~A.~L. and {Bastian}, U. and {Drimmel}, R. and {Jansen}, F. and {Katz}, D. and {Lattanzi}, M.~G. and {van Leeuwen}, F. and {Bakker}, J. and {Cacciari}, C. and {Casta{\~n}eda}, J. and {De Angeli}, F. and {Fabricius}, C. and {Fouesneau}, M. and {Fr{\'e}mat}, Y. and {Galluccio}, L. and {Guerrier}, A. and {Heiter}, U. and {Masana}, E. and {Messineo}, R. and {Mowlavi}, N. and {Nicolas}, C. and {Nienartowicz}, K. and {Pailler}, F. and {Panuzzo}, P. and {Riclet}, F. and {Roux}, W. and {Seabroke}, G.~M. and {Sordo}, R. and {Th{\'e}venin}, F. and {Gracia-Abril}, G. and {Portell}, J. and {Teyssier}, D. and {Altmann}, M. and {Andrae}, R. and {Audard}, M. and {Bellas-Velidis}, I. and {Benson}, K. and {Berthier}, J. and {Blomme}, R. and {Burgess}, P.~W. and {Busonero}, D. and {Busso}, G. and {C{\'a}novas}, H. and {Carry}, B. and {Cellino}, A. and {Cheek}, N. and {Clementini}, G. and {Damerdji}, Y. and {Davidson}, M. and {de Teodoro}, P. and {Nu{\~n}ez Campos}, M. and {Delchambre}, L. and {Dell'Oro}, A. and {Esquej}, P. and {Fern{\'a}ndez-Hern{\'a}ndez}, J. and {Fraile}, E. and {Garabato}, D. and {Garc{\'\i}a-Lario}, P. and {Gosset}, E. and {Haigron}, R. and {Halbwachs}, J. -L. and {Hambly}, N.~C. and {Harrison}, D.~L. and {Hern{\'a}ndez}, J. and {Hestroffer}, D. and {Hodgkin}, S.~T. and {Holl}, B. and {Jan{\ss}en}, K. and {Jevardat de Fombelle}, G. and {Jordan}, S. and {Krone-Martins}, A. and {Lanzafame}, A.~C. and {L{\"o}ffler}, W. and {Marchal}, O. and {Marrese}, P.~M. and {Moitinho}, A. and {Muinonen}, K. and {Osborne}, P. and {Pancino}, E. and {Pauwels}, T. and {Recio-Blanco}, A. and {Reyl{\'e}}, C. and {Riello}, M. and {Rimoldini}, L. and {Roegiers}, T. and {Rybizki}, J. and {Sarro}, L.~M. and {Siopis}, C. and {Smith}, M. and {Sozzetti}, A. and {Utrilla}, E. and {van Leeuwen}, M. and {Abbas}, U. and {{\'A}brah{\'a}m}, P. and {Abreu Aramburu}, A. and {Aerts}, C. and {Aguado}, J.~J. and {Ajaj}, M. and {Aldea-Montero}, F. and {Altavilla}, G. and {{\'A}lvarez}, M.~A. and {Alves}, J. and {Anders}, F. and {Anderson}, R.~I. and {Anglada Varela}, E. and {Antoja}, T. and {Baines}, D. and {Baker}, S.~G. and {Balaguer-N{\'u}{\~n}ez}, L. and {Balbinot}, E. and {Balog}, Z. and {Barache}, C. and {Barbato}, D. and {Barros}, M. and {Barstow}, M.~A. and {Bartolom{\'e}}, S. and {Bassilana}, J. -L. and {Bauchet}, N. and {Becciani}, U. and {Bellazzini}, M. and {Berihuete}, A. and {Bernet}, M. and {Bertone}, S. and {Bianchi}, L. and {Binnenfeld}, A. and {Blanco-Cuaresma}, S. and {Blazere}, A. and {Boch}, T. and {Bombrun}, A. and {Bossini}, D. and {Bouquillon}, S. and {Bragaglia}, A. and {Bramante}, L. and {Breedt}, E. and {Bressan}, A. and {Brouillet}, N. and {Brugaletta}, E. and {Bucciarelli}, B. and {Burlacu}, A. and {Butkevich}, A.~G. and {Buzzi}, R. and {Caffau}, E. and {Cancelliere}, R. and {Cantat-Gaudin}, T. and {Carballo}, R. and {Carlucci}, T. and {Carnerero}, M.~I. and {Carrasco}, J.~M. and {Casamiquela}, L. and {Castellani}, M. and {Castro-Ginard}, A. and {Chaoul}, L. and {Charlot}, P. and {Chemin}, L. and {Chiaramida}, V. and {Chiavassa}, A. and {Chornay}, N. and {Comoretto}, G. and {Contursi}, G. and {Cooper}, W.~J. and {Cornez}, T. and {Cowell}, S. and {Crifo}, F. and {Cropper}, M. and {Crosta}, M. and {Crowley}, C. and {Dafonte}, C. and {Dapergolas}, A. and {David}, M. and {David}, P. and {de Laverny}, P. and {De Luise}, F. and {De March}, R.},
        title = "{Gaia Data Release 3. Summary of the content and survey properties}",
      journal = {\aap},
         year = 2023,
        month = jun,
       volume = {674},
          eid = {A1},
        pages = {A1},
          doi = {10.1051/0004-6361/202243940},
archivePrefix = {arXiv},
       eprint = {2208.00211},
 primaryClass = {astro-ph.GA},
       adsurl = {https://ui.adsabs.harvard.edu/abs/2023A&A...674A...1G}
}

@ARTICLE{2020ApJS..249...16M,
       author = {{Mr{\'o}z}, Przemek and {Udalski}, Andrzej and {Szyma{\'n}ski}, Micha{\l} K. and {Soszy{\'n}ski}, Igor and {Pietrukowicz}, Pawe{\l} and {Koz{\l}owski}, Szymon and {Skowron}, Jan and {Poleski}, Rados{\l}aw and {Ulaczyk}, Krzysztof and {Gromadzki}, Mariusz and {Rybicki}, Krzysztof and {Iwanek}, Patryk and {Wrona}, Marcin},
        title = "{Microlensing Optical Depth and Event Rate in the OGLE-IV Galactic Plane Fields}",
      journal = {\apjs},
         year = 2020,
        month = jul,
       volume = {249},
       number = {1},
          eid = {16},
        pages = {16},
          doi = {10.3847/1538-4365/ab9366},
archivePrefix = {arXiv},
       eprint = {2004.07289},
 primaryClass = {astro-ph.GA},
       adsurl = {https://ui.adsabs.harvard.edu/abs/2020ApJS..249...16M}
}

@ARTICLE{2019ApJ...871..205S,
       author = {{Sajadian}, Sedighe and {Poleski}, Rados{\l}aw},
        title = "{Predictions for the Detection and Characterization of Galactic Disk Microlensing Events by LSST}",
      journal = {\apj},
         year = 2019,
        month = feb,
       volume = {871},
       number = {2},
          eid = {205},
        pages = {205},
          doi = {10.3847/1538-4357/aafa1d},
archivePrefix = {arXiv},
       eprint = {1806.06372},
 primaryClass = {astro-ph.IM},
       adsurl = {https://ui.adsabs.harvard.edu/abs/2019ApJ...871..205S}
}

@ARTICLE{2022ApJ...933...83S,
       author = {{Sahu}, Kailash C. and {Anderson}, Jay and {Casertano}, Stefano and {Bond}, Howard E. and {Udalski}, Andrzej and {Dominik}, Martin and {Calamida}, Annalisa and {Bellini}, Andrea and {Brown}, Thomas M. and {Rejkuba}, Marina and {Bajaj}, Varun and {Kains}, No{\'e} and {Ferguson}, Henry C. and {Fryer}, Chris L. and {Yock}, Philip and {Mr{\'o}z}, Przemek and {Koz{\l}owski}, Szymon and {Pietrukowicz}, Pawe{\l} and {Poleski}, Radek and {Skowron}, Jan and {Soszy{\'n}ski}, Igor and {Szyma{\'n}ski}, Micha{\l} K. and {Ulaczyk}, Krzysztof and {Wyrzykowski}, {\L}ukasz and {Barry}, Richard K. and {Bennett}, David P. and {Bond}, Ian A. and {Hirao}, Yuki and {Silva}, Stela Ishitani and {Kondo}, Iona and {Koshimoto}, Naoki and {Ranc}, Cl{\'e}ment and {Rattenbury}, Nicholas J. and {Sumi}, Takahiro and {Suzuki}, Daisuke and {Tristram}, Paul J. and {Vandorou}, Aikaterini and {Beaulieu}, Jean-Philippe and {Marquette}, Jean-Baptiste and {Cole}, Andrew and {Fouqu{\'e}}, Pascal and {Hill}, Kym and {Dieters}, Stefan and {Coutures}, Christian and {Dominis-Prester}, Dijana and {Bennett}, Clara and {Bachelet}, Etienne and {Menzies}, John and {Albrow}, Michael and {Pollard}, Karen and {Gould}, Andrew and {Yee}, Jennifer C. and {Allen}, William and {Almeida}, Leonardo A. and {Christie}, Grant and {Drummond}, John and {Gal-Yam}, Avishay and {Gorbikov}, Evgeny and {Jablonski}, Francisco and {Lee}, Chung-Uk and {Maoz}, Dan and {Manulis}, Ilan and {McCormick}, Jennie and {Natusch}, Tim and {Pogge}, Richard W. and {Shvartzvald}, Yossi and {J{\o}rgensen}, Uffe G. and {Alsubai}, Khalid A. and {Andersen}, Michael I. and {Bozza}, Valerio and {Novati}, Sebastiano Calchi and {Burgdorf}, Martin and {Hinse}, Tobias C. and {Hundertmark}, Markus and {Husser}, Tim-Oliver and {Kerins}, Eamonn and {Longa-Pe{\~n}a}, Penelope and {Mancini}, Luigi and {Penny}, Matthew and {Rahvar}, Sohrab and {Ricci}, Davide and {Sajadian}, Sedighe and {Skottfelt}, Jesper and {Snodgrass}, Colin and {Southworth}, John and {Tregloan-Reed}, Jeremy and {Wambsganss}, Joachim and {Wertz}, Olivier and {Tsapras}, Yiannis and {Street}, Rachel A. and {Bramich}, D.~M. and {Horne}, Keith and {Steele}, Iain A. and {RoboNet Collaboration}},
        title = "{An Isolated Stellar-mass Black Hole Detected through Astrometric Microlensing}",
      journal = {\apj},
         year = 2022,
        month = jul,
       volume = {933},
       number = {1},
          eid = {83},
        pages = {83},
          doi = {10.3847/1538-4357/ac739e},
archivePrefix = {arXiv},
       eprint = {2201.13296},
 primaryClass = {astro-ph.SR},
       adsurl = {https://ui.adsabs.harvard.edu/abs/2022ApJ...933...83S}
}

@ARTICLE{2023ApJ...955..116L,
       author = {{Lam}, Casey Y. and {Lu}, Jessica R.},
        title = "{A Reanalysis of the Isolated Black Hole Candidate OGLE-2011-BLG-0462/MOA-2011-BLG-191}",
      journal = {\apj},
         year = 2023,
        month = oct,
       volume = {955},
       number = {2},
          eid = {116},
        pages = {116},
          doi = {10.3847/1538-4357/aced4a},
archivePrefix = {arXiv},
       eprint = {2308.03302},
 primaryClass = {astro-ph.SR},
       adsurl = {https://ui.adsabs.harvard.edu/abs/2023ApJ...955..116L}
}

@ARTICLE{2019MNRAS.489.1742F,
       author = {{Feuillet}, Diane K. and {Frankel}, Neige and {Lind}, Karin and {Frinchaboy}, Peter M. and {Garc{\'\i}a-Hern{\'a}ndez}, D.~A. and {Lane}, Richard R. and {Nitschelm}, Christian and {Roman-Lopes}, Alexandre},
        title = "{Spatial variations in the Milky Way disc metallicity-age relation}",
      journal = {\mnras},
         year = 2019,
        month = oct,
       volume = {489},
       number = {2},
        pages = {1742-1752},
          doi = {10.1093/mnras/stz2221},
archivePrefix = {arXiv},
       eprint = {1908.02772},
 primaryClass = {astro-ph.GA},
       adsurl = {https://ui.adsabs.harvard.edu/abs/2019MNRAS.489.1742F}
}

@ARTICLE{2015ApJ...808..132H,
       author = {{Hayden}, Michael R. and {Bovy}, Jo and {Holtzman}, Jon A. and {Nidever}, David L. and {Bird}, Jonathan C. and {Weinberg}, David H. and {Andrews}, Brett H. and {Majewski}, Steven R. and {Allende Prieto}, Carlos and {Anders}, Friedrich and {Beers}, Timothy C. and {Bizyaev}, Dmitry and {Chiappini}, Cristina and {Cunha}, Katia and {Frinchaboy}, Peter and {Garc{\'\i}a-Her{\'n}andez}, D.~A. and {Garc{\'\i}a P{\'e}rez}, Ana E. and {Girardi}, L{\'e}o and {Harding}, Paul and {Hearty}, Fred R. and {Johnson}, Jennifer A. and {M{\'e}sz{\'a}ros}, Szabolcs and {Minchev}, Ivan and {O'Connell}, Robert and {Pan}, Kaike and {Robin}, Annie C. and {Schiavon}, Ricardo P. and {Schneider}, Donald P. and {Schultheis}, Mathias and {Shetrone}, Matthew and {Skrutskie}, Michael and {Steinmetz}, Matthias and {Smith}, Verne and {Wilson}, John C. and {Zamora}, Olga and {Zasowski}, Gail},
        title = "{Chemical Cartography with APOGEE: Metallicity Distribution Functions and the Chemical Structure of the Milky Way Disk}",
      journal = {\apj},
         year = 2015,
        month = aug,
       volume = {808},
       number = {2},
          eid = {132},
        pages = {132},
          doi = {10.1088/0004-637X/808/2/132},
archivePrefix = {arXiv},
       eprint = {1503.02110},
 primaryClass = {astro-ph.GA},
       adsurl = {https://ui.adsabs.harvard.edu/abs/2015ApJ...808..132H}
}

@ARTICLE{2020A&A...633A..98W,
       author = {{Wyrzykowski}, {\L}. and {Mr{\'o}z}, P. and {Rybicki}, K.~A. and {Gromadzki}, M. and {Ko{\l}aczkowski}, Z. and {Zieli{\'n}ski}, M. and {Zieli{\'n}ski}, P. and {Britavskiy}, N. and {Gomboc}, A. and {Sokolovsky}, K. and {Hodgkin}, S.~T. and {Abe}, L. and {Aldi}, G.~F. and {AlMannaei}, A. and {Altavilla}, G. and {Al Qasim}, A. and {Anupama}, G.~C. and {Awiphan}, S. and {Bachelet}, E. and {Bak{\i}{\c{s}}}, V. and {Baker}, S. and {Bartlett}, S. and {Bendjoya}, P. and {Benson}, K. and {Bikmaev}, I.~F. and {Birenbaum}, G. and {Blagorodnova}, N. and {Blanco-Cuaresma}, S. and {Boeva}, S. and {Bonanos}, A.~Z. and {Bozza}, V. and {Bramich}, D.~M. and {Bruni}, I. and {Burenin}, R.~A. and {Burgaz}, U. and {Butterley}, T. and {Caines}, H.~E. and {Caton}, D.~B. and {Calchi Novati}, S. and {Carrasco}, J.~M. and {Cassan}, A. and {{\v{C}}epas}, V. and {Cropper}, M. and {Chru{\'s}li{\'n}ska}, M. and {Clementini}, G. and {Clerici}, A. and {Conti}, D. and {Conti}, M. and {Cross}, S. and {Cusano}, F. and {Damljanovic}, G. and {Dapergolas}, A. and {D'Ago}, G. and {de Bruijne}, J.~H.~J. and {Dennefeld}, M. and {Dhillon}, V.~S. and {Dominik}, M. and {Dziedzic}, J. and {Erece}, O. and {Eselevich}, M.~V. and {Esenoglu}, H. and {Eyer}, L. and {Figuera Jaimes}, R. and {Fossey}, S.~J. and {Galeev}, A.~I. and {Grebenev}, S.~A. and {Gupta}, A.~C. and {Gutaev}, A.~G. and {Hallakoun}, N. and {Hamanowicz}, A. and {Han}, C. and {Handzlik}, B. and {Haislip}, J.~B. and {Hanlon}, L. and {Hardy}, L.~K. and {Harrison}, D.~L. and {van Heerden}, H.~J. and {Hoette}, V.~L. and {Horne}, K. and {Hudec}, R. and {Hundertmark}, M. and {Ihanec}, N. and {Irtuganov}, E.~N. and {Itoh}, R. and {Iwanek}, P. and {Jovanovic}, M.~D. and {Janulis}, R. and {Jel{\'\i}nek}, M. and {Jensen}, E. and {Kaczmarek}, Z. and {Katz}, D. and {Khamitov}, I.~M. and {Kilic}, Y. and {Klencki}, J. and {Kolb}, U. and {Kopacki}, G. and {Kouprianov}, V.~V. and {Kruszy{\'n}ska}, K. and {Kurowski}, S. and {Latev}, G. and {Lee}, C. -H. and {Leonini}, S. and {Leto}, G. and {Lewis}, F. and {Li}, Z. and {Liakos}, A. and {Littlefair}, S.~P. and {Lu}, J. and {Manser}, C.~J. and {Mao}, S. and {Maoz}, D. and {Martin-Carrillo}, A. and {Marais}, J.~P. and {Maskoli{\={u}}nas}, M. and {Maund}, J.~R. and {Meintjes}, P.~J. and {Melnikov}, S.~S. and {Ment}, K. and {Miko{\l}ajczyk}, P. and {Morrell}, M. and {Mowlavi}, N. and {Mo{\'z}dzierski}, D. and {Murphy}, D. and {Nazarov}, S. and {Netzel}, H. and {Nesci}, R. and {Ngeow}, C. -C. and {Norton}, A.~J. and {Ofek}, E.~O. and {Pak{\v{s}}tien{\.{e}}}, E. and {Palaversa}, L. and {Pandey}, A. and {Paraskeva}, E. and {Pawlak}, M. and {Penny}, M.~T. and {Penprase}, B.~E. and {Piascik}, A. and {Prieto}, J.~L. and {Qvam}, J.~K.~T. and {Ranc}, C. and {Rebassa-Mansergas}, A. and {Reichart}, D.~E. and {Reig}, P. and {Rhodes}, L. and {Rivet}, J. -P. and {Rixon}, G. and {Roberts}, D. and {Rosi}, P. and {Russell}, D.~M. and {Zanmar Sanchez}, R. and {Scarpetta}, G. and {Seabroke}, G. and {Shappee}, B.~J. and {Schmidt}, R. and {Shvartzvald}, Y. and {Sitek}, M. and {Skowron}, J. and {{\'S}niegowska}, M. and {Snodgrass}, C. and {Soares}, P.~S. and {van Soelen}, B. and {Spetsieri}, Z.~T. and {Stankevi{\v{c}}i{\={u}}t{\.{e}}}, A. and {Steele}, I.~A. and {Street}, R.~A. and {Strobl}, J. and {Strubble}, E. and {Szegedi}, H. and {Tinjaca Ramirez}, L.~M. and {Tomasella}, L. and {Tsapras}, Y. and {Vernet}, D. and {Villanueva}, S. and {Vince}, O. and {Wambsganss}, J. and {van der Westhuizen}, I.~P. and {Wiersema}, K. and {Wium}, D. and {Wilson}, R.~W. and {Yoldas}, A. and {Zhuchkov}, R. Ya. and {Zhukov}, D.~G. and {Zdanavi{\v{c}}ius}, J. and {Zo{\l}a}, S. and {Zubareva}, A.},
        title = "{Full orbital solution for the binary system in the northern Galactic disc microlensing event Gaia16aye}",
      journal = {\aap},
         year = 2020,
        month = jan,
       volume = {633},
          eid = {A98},
        pages = {A98},
          doi = {10.1051/0004-6361/201935097},
archivePrefix = {arXiv},
       eprint = {1901.07281},
 primaryClass = {astro-ph.SR},
       adsurl = {https://ui.adsabs.harvard.edu/abs/2020A&A...633A..98W}
}

@ARTICLE{2025A&A...694A..94H,
       author = {{Howil}, K. and {Wyrzykowski}, {\L}. and {Kruszy{\'n}ska}, K. and {Zieli{\'n}ski}, P. and {Bachelet}, E. and {Gromadzki}, M. and {Miko{\l}ajczyk}, P.~J. and {Kotysz}, K. and {Jab{\l}o{\'n}ska}, M. and {Kaczmarek}, Z. and {Mr{\'o}z}, P. and {Ihanec}, N. and {Ratajczak}, M. and {Pylypenko}, U. and {Rybicki}, K. and {Sweeney}, D. and {Hodgkin}, S.~T. and {Larma}, M. and {Carrasco}, J.~M. and {Burgaz}, U. and {Godunova}, V. and {Simon}, A. and {Cusano}, F. and {Jelinek}, M. and {{\v{S}}trobl}, J. and {Hudec}, R. and {Merc}, J. and {Ku{\v{c}}{\'a}kov{\'a}}, H. and {Erece}, O. and {Kilic}, Y. and {Olivares}, F. and {Morrell}, M. and {Wicker}, M.},
        title = "{Uncovering the invisible: A study of Gaia18ajz, a candidate black hole revealed by microlensing}",
      journal = {\aap},
         year = 2025,
        month = feb,
       volume = {694},
          eid = {A94},
        pages = {A94},
          doi = {10.1051/0004-6361/202451046},
archivePrefix = {arXiv},
       eprint = {2403.09006},
 primaryClass = {astro-ph.GA},
       adsurl = {https://ui.adsabs.harvard.edu/abs/2025A&A...694A..94H}
}

@ARTICLE{2022A&A...657A..18R,
       author = {{Rybicki}, K.~A. and {Wyrzykowski}, {\L}. and {Bachelet}, E. and {Cassan}, A. and {Zieli{\'n}ski}, P. and {Gould}, A. and {Calchi Novati}, S. and {Yee}, J.~C. and {Ryu}, Y. -H. and {Gromadzki}, M. and {Miko{\l}ajczyk}, P. and {Ihanec}, N. and {Kruszy{\'n}ska}, K. and {Hambsch}, F. -J. and {Zo{\l}a}, S. and {Fossey}, S.~J. and {Awiphan}, S. and {Nakharutai}, N. and {Lewis}, F. and {Olivares E.}, F. and {Hodgkin}, S. and {Delgado}, A. and {Breedt}, E. and {Harrison}, D.~L. and {van Leeuwen}, M. and {Rixon}, G. and {Wevers}, T. and {Yoldas}, A. and {Udalski}, A. and {Szyma{\'n}ski}, M.~K. and {Soszy{\'n}ski}, I. and {Pietrukowicz}, P. and {Koz{\l}owski}, S. and {Skowron}, J. and {Poleski}, R. and {Ulaczyk}, K. and {Mr{\'o}z}, P. and {Iwanek}, P. and {Wrona}, M. and {Street}, R.~A. and {Tsapras}, Y. and {Hundertmark}, M. and {Dominik}, M. and {Beichman}, C. and {Bryden}, G. and {Carey}, S. and {Gaudi}, B.~S. and {Henderson}, C. and {Shvartzvald}, Y. and {Zang}, W. and {Zhu}, W. and {Christie}, G.~W. and {Green}, J. and {Hennerley}, S. and {McCormick}, J. and {Monard}, L.~A.~G. and {Natusch}, T. and {Pogge}, R.~W. and {Gezer}, I. and {Gurgul}, A. and {Kaczmarek}, Z. and {Konacki}, M. and {Lam}, M.~C. and {Maskoliunas}, M. and {Pakstiene}, E. and {Ratajczak}, M. and {Stankeviciute}, A. and {Zdanavicius}, J. and {Zi{\'o}{\l}kowska}, O.},
        title = "{Single-lens mass measurement in the high-magnification microlensing event Gaia19bld located in the Galactic disc}",
      journal = {\aap},
         year = 2022,
        month = jan,
       volume = {657},
          eid = {A18},
        pages = {A18},
          doi = {10.1051/0004-6361/202039542},
archivePrefix = {arXiv},
       eprint = {2112.01613},
 primaryClass = {astro-ph.GA},
       adsurl = {https://ui.adsabs.harvard.edu/abs/2022A&A...657A..18R}
}

@ARTICLE{2024AcA....74...77M,
       author = {{Maskoli{\={u}}nas}, M. and {Wyrzykowski}, {\L}. and {Howil}, K. and {Miko{\l}ajczyk}, P.~J. and {Zieli{\'n}ski}, P. and {Kaczmarek}, Z. and {Kruszy{\'n}ska}, K. and {Jab{\l}o{\'n}ska}, M. and {Zdanavi{\v{c}}ius}, J. and {Pak{\v{s}}tien{\.{e}}}, E. and {{\v{C}}epas}, V. and {Rybicki}, K.~A. and {Janulis}, R. and {Stonkut{\.{e}}}, E. and {Gromadzki}, M. and {Ihanec}, N. and {Adomavi{\v{c}}ien{\.{e}}}, R. and {{\v{S}}i{\v{s}}kauskait{\.{e}}}, K. and {Bronikowski}, M. and {Sivak}, P. and {Stankevi{\v{c}}i{\={u}}t{\.{e}}}, A. and {Sitek}, M. and {Ratajczak}, M. and {Pylypenko}, U. and {Gezer}, I. and {Awiphan}, S. and {Bachelet}, E. and {B{\k{a}}kowska}, K. and {Boyle}, R.~P. and {Bozza}, V. and {Brincat}, S.~M. and {Burgaz}, U. and {Butterley}, T. and {Carrasco}, J.~M. and {Cassan}, A. and {Cusano}, F. and {Damljanovic}, G. and {Davidson}, J.~W. and {Dhillon}, V.~S. and {Dominik}, M. and {Dubois}, F. and {Esenoglu}, H.~H. and {FigueraJaimes}, R. and {Fukui}, A. and {Galdies}, C. and {Garofalo}, A. and {Godunova}, V. and {G{\"u}ver}, T. and {Hansdorfer}, F. and {Heidt}, J. and {Hundertmark}, M. and {Izviekova}, I. and {Joachimczyk}, B. and {Kami{\'n}ska}, M.~K. and {Kami{\'n}ski}, K. and {Kaptan}, S. and {Kvernadze}, T. and {Kvaratskhelia}, O. and {Kotysz}, K. and {Littlefair}, S. and {Michniewicz}, O. and {Nakhatutai}, N. and {Og{\l}oza}, W. and {Ohsawa}, R. and {Olszewska}, J.~M. and {Poleski}, R. and {Poli{\'n}ska}, M. and {Popowicz}, A. and {Qvam}, J.~K.~T. and {Radziwonowicz}, M. and {Reichart}, D.~E. and {S{\l}owikowska}, A. and {Simon}, A. and {Sonbas}, E. and {Stojanovic}, M. and {Szkudlarek}, M. and {Tsapras}, Y. and {Vanaverbeke}, S. and {Wambsganss}, J. and {Wilson}, R.~W. and {Zola}, S.},
        title = "{Lens Mass Estimate in the Galactic Disk Extreme Parallax Microlensing Event Gaia19dke}",
      journal = {\actaa},
         year = 2024,
        month = nov,
       volume = {74},
       number = {2},
        pages = {77-111},
          doi = {10.32023/0001-5237/74.2.1},
archivePrefix = {arXiv},
       eprint = {2309.03324},
 primaryClass = {astro-ph.SR},
       adsurl = {https://ui.adsabs.harvard.edu/abs/2024AcA....74...77M}
}

@ARTICLE{2024AJ....168....9B,
       author = {{Bachelet}, E. and {Rota}, P. and {Bozza}, V. and {Zieli{\'n}ski}, P. and {Tsapras}, Y. and {Hundertmark}, M. and {Wambsganss}, J. and {Wyrzykowski}, {\L}. and {Miko{\l}ajczyk}, P.~J. and {Street}, R.~A. and {Jaimes}, R. Figuera and {Cassan}, A. and {Dominik}, M. and {Buckley}, D.~A.~H. and {Awiphan}, S. and {Nakhaharutai}, N. and {Zola}, S. and {Rybicki}, K.~A. and {Gromadzki}, M. and {Howil}, K. and {Ihanec}, N. and {Jab{\l}o{\'n}ska}, M. and {Kruszy{\'n}ska}, K. and {Kruszy{\'n}ska}, K. and {Pylypenko}, U. and {Ratajczak}, M. and {Sitek}, M. and {Rabus}, M.},
        title = "{A Close Binary Lens Revealed by the Microlensing Event Gaia20bof}",
      journal = {\aj},
         year = 2024,
        month = jul,
       volume = {168},
       number = {1},
          eid = {9},
        pages = {9},
          doi = {10.3847/1538-3881/ad46fc},
archivePrefix = {arXiv},
       eprint = {2405.02223},
 primaryClass = {astro-ph.EP},
       adsurl = {https://ui.adsabs.harvard.edu/abs/2024AJ....168....9B}
}

@ARTICLE{2024A&A...686A.173R,
       author = {{Rota}, P. and {Bozza}, V. and {Hundertmark}, M. and {Bachelet}, E. and {Street}, R. and {Tsapras}, Y. and {Cassan}, A. and {Dominik}, M. and {Figuera Jaimes}, R. and {Rybicki}, K.~A. and {Wambsganss}, J. and {Wyrzykowski}, {\L}. and {Zieli{\'n}ski}, P. and {OMEGA Key Project} and {Bonavita}, M. and {Hinse}, T.~C. and {J{\o}rgensen}, U.~G. and {Khalouei}, E. and {Korhonen}, H. and {Longa-Pe{\~n}a}, P. and {Peixinho}, N. and {Rahvar}, S. and {Sajadian}, S. and {Skottfelt}, J. and {Snodgrass}, C. and {Tregolan-Reed}, J. and {MiNDSTEp Consortium}},
        title = "{Gaia21blx: Complete resolution of a binary microlensing event in the Galactic disk}",
      journal = {\aap},
         year = 2024,
        month = jun,
       volume = {686},
          eid = {A173},
        pages = {A173},
          doi = {10.1051/0004-6361/202347807},
archivePrefix = {arXiv},
       eprint = {2404.05078},
 primaryClass = {astro-ph.SR},
       adsurl = {https://ui.adsabs.harvard.edu/abs/2024A&A...686A.173R}
}

@ARTICLE{2022A&A...662A..59K,
       author = {{Kruszy{\'n}ska}, K. and {Wyrzykowski}, {\L}. and {Rybicki}, K.~A. and {Maskoli{\={u}}nas}, M. and {Bachelet}, E. and {Rattenbury}, N. and {Mr{\'o}z}, P. and {Zieli{\'n}ski}, P. and {Howil}, K. and {Kaczmarek}, Z. and {Hodgkin}, S.~T. and {Ihanec}, N. and {Gezer}, I. and {Gromadzki}, M. and {Miko{\l}ajczyk}, P. and {Stankevi{\v{c}}i{\={u}}t{\.{e}}}, A. and {{\v{C}}epas}, V. and {Pak{\v{s}}tien{\.{e}}}, E. and {{\v{S}}i{\v{s}}kauskait{\.{e}}}, K. and {Zdanavi{\v{c}}ius}, J. and {Bozza}, V. and {Dominik}, M. and {Figuera Jaimes}, R. and {Fukui}, A. and {Hundertmark}, M. and {Narita}, N. and {Street}, R. and {Tsapras}, Y. and {Bronikowski}, M. and {Jab{\l}o{\'n}ska}, M. and {Jab{\l}onowska}, A. and {Zi{\'o}{\l}kowska}, O.},
        title = "{Lens parameters for Gaia18cbf - a long gravitational microlensing event in the Galactic plane}",
      journal = {\aap},
         year = 2022,
        month = jun,
       volume = {662},
          eid = {A59},
        pages = {A59},
          doi = {10.1051/0004-6361/202142602},
archivePrefix = {arXiv},
       eprint = {2111.08337},
 primaryClass = {astro-ph.SR},
       adsurl = {https://ui.adsabs.harvard.edu/abs/2022A&A...662A..59K}
}

@ARTICLE{2012RAA....12..947M,
       author = {{Mao}, Shude},
        title = "{Astrophysical applications of gravitational microlensing}",
      journal = {Research in Astronomy and Astrophysics},
         year = 2012,
        month = aug,
       volume = {12},
       number = {8},
        pages = {947-972},
          doi = {10.1088/1674-4527/12/8/005},
archivePrefix = {arXiv},
       eprint = {1207.3720},
 primaryClass = {astro-ph.GA},
       adsurl = {https://ui.adsabs.harvard.edu/abs/2012RAA....12..947M}
}

@ARTICLE{2012ARA&A..50..411G,
       author = {{Gaudi}, B. Scott},
        title = "{Microlensing Surveys for Exoplanets}",
      journal = {\araa},
         year = 2012,
        month = sep,
       volume = {50},
        pages = {411-453},
          doi = {10.1146/annurev-astro-081811-125518},
       adsurl = {https://ui.adsabs.harvard.edu/abs/2012ARA&A..50..411G}
}

@ARTICLE{2018Geosc...8..365T,
       author = {{Tsapras}, Yiannis},
        title = "{Microlensing Searches for Exoplanets}",
      journal = {Geosciences},
         year = 2018,
        month = sep,
       volume = {8},
       number = {10},
          eid = {365},
        pages = {365},
          doi = {10.3390/geosciences8100365},
archivePrefix = {arXiv},
       eprint = {1810.02691},
 primaryClass = {astro-ph.EP},
       adsurl = {https://ui.adsabs.harvard.edu/abs/2018Geosc...8..365T}
}

@ARTICLE{2007A&A...469..387T,
       author = {{Tisserand}, P. and {Le Guillou}, L. and {Afonso}, C. and {Albert}, J.~N. and {Andersen}, J. and {Ansari}, R. and {Aubourg}, {\'E}. and {Bareyre}, P. and {Beaulieu}, J.~P. and {Charlot}, X. and {Coutures}, C. and {Ferlet}, R. and {Fouqu{\'e}}, P. and {Glicenstein}, J.~F. and {Goldman}, B. and {Gould}, A. and {Graff}, D. and {Gros}, M. and {Haissinski}, J. and {Hamadache}, C. and {de Kat}, J. and {Lasserre}, T. and {Lesquoy}, {\'E}. and {Loup}, C. and {Magneville}, C. and {Marquette}, J.~B. and {Maurice}, {\'E}. and {Maury}, A. and {Milsztajn}, A. and {Moniez}, M. and {Palanque-Delabrouille}, N. and {Perdereau}, O. and {Rahal}, Y.~R. and {Rich}, J. and {Spiro}, M. and {Vidal-Madjar}, A. and {Vigroux}, L. and {Zylberajch}, S. and {EROS-2 Collaboration}},
        title = "{Limits on the Macho content of the Galactic Halo from the EROS-2 Survey of the Magellanic Clouds}",
      journal = {\aap},
         year = 2007,
        month = jul,
       volume = {469},
       number = {2},
        pages = {387-404},
          doi = {10.1051/0004-6361:20066017},
archivePrefix = {arXiv},
       eprint = {astro-ph/0607207},
 primaryClass = {astro-ph},
       adsurl = {https://ui.adsabs.harvard.edu/abs/2007A&A...469..387T}
}

@ARTICLE{2005A&A...443..911C,
       author = {{Calchi Novati}, S. and {Paulin-Henriksson}, S. and {An}, J. and {Baillon}, P. and {Belokurov}, V. and {Carr}, B.~J. and {Cr{\'e}z{\'e}}, M. and {Evans}, N.~W. and {Giraud-H{\'e}raud}, Y. and {Gould}, A. and {Hewett}, P. and {Jetzer}, Ph. and {Kaplan}, J. and {Kerins}, E. and {Smartt}, S.~J. and {Stalin}, C.~S. and {Tsapras}, Y. and {Weston}, M.~J. and {POINT-AGAPE Collaboration}},
        title = "{POINT-AGAPE pixel lensing survey of M 31. Evidence for a MACHO contribution to galactic halos}",
      journal = {\aap},
         year = 2005,
        month = dec,
       volume = {443},
       number = {3},
        pages = {911-928},
          doi = {10.1051/0004-6361:20053135},
archivePrefix = {arXiv},
       eprint = {astro-ph/0504188},
 primaryClass = {astro-ph},
       adsurl = {https://ui.adsabs.harvard.edu/abs/2005A&A...443..911C}
}

@ARTICLE{2006Natur.439..437B,
       author = {{Beaulieu}, J. -P. and {Bennett}, D.~P. and {Fouqu{\'e}}, P. and {Williams}, A. and {Dominik}, M. and {J{\o}rgensen}, U.~G. and {Kubas}, D. and {Cassan}, A. and {Coutures}, C. and {Greenhill}, J. and {Hill}, K. and {Menzies}, J. and {Sackett}, P.~D. and {Albrow}, M. and {Brillant}, S. and {Caldwell}, J.~A.~R. and {Calitz}, J.~J. and {Cook}, K.~H. and {Corrales}, E. and {Desort}, M. and {Dieters}, S. and {Dominis}, D. and {Donatowicz}, J. and {Hoffman}, M. and {Kane}, S. and {Marquette}, J. -B. and {Martin}, R. and {Meintjes}, P. and {Pollard}, K. and {Sahu}, K. and {Vinter}, C. and {Wambsganss}, J. and {Woller}, K. and {Horne}, K. and {Steele}, I. and {Bramich}, D.~M. and {Burgdorf}, M. and {Snodgrass}, C. and {Bode}, M. and {Udalski}, A. and {Szyma{\'n}ski}, M.~K. and {Kubiak}, M. and {Wi{\c{e}}ckowski}, T. and {Pietrzy{\'n}ski}, G. and {Soszy{\'n}ski}, I. and {Szewczyk}, O. and {Wyrzykowski}, {\L}. and {Paczy{\'n}ski}, B. and {Abe}, F. and {Bond}, I.~A. and {Britton}, T.~R. and {Gilmore}, A.~C. and {Hearnshaw}, J.~B. and {Itow}, Y. and {Kamiya}, K. and {Kilmartin}, P.~M. and {Korpela}, A.~V. and {Masuda}, K. and {Matsubara}, Y. and {Motomura}, M. and {Muraki}, Y. and {Nakamura}, S. and {Okada}, C. and {Ohnishi}, K. and {Rattenbury}, N.~J. and {Sako}, T. and {Sato}, S. and {Sasaki}, M. and {Sekiguchi}, T. and {Sullivan}, D.~J. and {Tristram}, P.~J. and {Yock}, P.~C.~M. and {Yoshioka}, T.},
        title = "{Discovery of a cool planet of 5.5 Earth masses through gravitational microlensing}",
      journal = {\nat},
         year = 2006,
        month = jan,
       volume = {439},
       number = {7075},
        pages = {437-440},
          doi = {10.1038/nature04441},
archivePrefix = {arXiv},
       eprint = {astro-ph/0601563},
 primaryClass = {astro-ph},
       adsurl = {https://ui.adsabs.harvard.edu/abs/2006Natur.439..437B}
}

@ARTICLE{2010ApJ...713..837B,
       author = {{Bennett}, D.~P. and {Rhie}, S.~H. and {Nikolaev}, S. and {Gaudi}, B.~S. and {Udalski}, A. and {Gould}, A. and {Christie}, G.~W. and {Maoz}, D. and {Dong}, S. and {McCormick}, J. and {Szyma{\'n}ski}, M.~K. and {Tristram}, P.~J. and {Macintosh}, B. and {Cook}, K.~H. and {Kubiak}, M. and {Pietrzy{\'n}ski}, G. and {Soszy{\'n}ski}, I. and {Szewczyk}, O. and {Ulaczyk}, K. and {Wyrzykowski}, {\L}. and {OGLE Collaboration} and {DePoy}, D.~L. and {Han}, C. and {Kaspi}, S. and {Lee}, C. -U. and {Mallia}, F. and {Natusch}, T. and {Park}, B. -G. and {Pogge}, R.~W. and {Polishook}, D. and {{\ensuremath{\mu}}FUN Collaboration} and {Abe}, F. and {Bond}, I.~A. and {Botzler}, C.~S. and {Fukui}, A. and {Hearnshaw}, J.~B. and {Itow}, Y. and {Kamiya}, K. and {Korpela}, A.~V. and {Kilmartin}, P.~M. and {Lin}, W. and {Ling}, J. and {Masuda}, K. and {Matsubara}, Y. and {Motomura}, M. and {Muraki}, Y. and {Nakamura}, S. and {Okumura}, T. and {Ohnishi}, K. and {Perrott}, Y.~C. and {Rattenbury}, N.~J. and {Sako}, T. and {Saito}, To. and {Sato}, S. and {Skuljan}, L. and {Sullivan}, D.~J. and {Sumi}, T. and {Sweatman}, W.~L. and {Yock}, P.~C.~M. and {MOA Collaboration} and {Albrow}, M. and {Allan}, A. and {Beaulieu}, J. -P. and {Bramich}, D.~M. and {Burgdorf}, M.~J. and {Coutures}, C. and {Dominik}, M. and {Dieters}, S. and {Fouqu{\'e}}, P. and {Greenhill}, J. and {Horne}, K. and {Snodgrass}, C. and {Steele}, I. and {Tsapras}, Y. and {PLANET}, From the and {RoboNet Collaborations} and {Chaboyer}, B. and {Crocker}, A. and {Frank}, S.},
        title = "{Masses and Orbital Constraints for the OGLE-2006-BLG-109Lb,c Jupiter/Saturn Analog Planetary System}",
      journal = {\apj},
         year = 2010,
        month = apr,
       volume = {713},
       number = {2},
        pages = {837-855},
          doi = {10.1088/0004-637X/713/2/837},
archivePrefix = {arXiv},
       eprint = {0911.2706},
 primaryClass = {astro-ph.EP},
       adsurl = {https://ui.adsabs.harvard.edu/abs/2010ApJ...713..837B}
}

@ARTICLE{2022A&A...658A..93H,
       author = {{Han}, Cheongho and {Udalski}, Andrzej and {Lee}, Chung-Uk and {Kim}, Doeon and {Zhu}, Wei and {Albrow}, Michael D. and {Chung}, Sun-Ju and {Gould}, Andrew and {Hwang}, Kyu-Ha and {Jung}, Youn Kil and {Kim}, Hyoun-Woo and {Ryu}, Yoon-Hyun and {Shin}, In-Gu and {Shvartzvald}, Yossi and {Yee}, Jennifer C. and {Zang}, Weicheng and {Cha}, Sang-Mok and {Kim}, Dong-Jin and {Kim}, Seung-Lee and {Lee}, Dong-Joo and {Lee}, Yongseok and {Park}, Byeong-Gon and {Pogge}, Richard W. and {Kim}, Chun-Hwey and {Kim}, Woong-Tae and {Mr{\'o}z}, Przemek and {Szyma{\'n}ski}, Micha{\l} K. and {Skowron}, Jan and {Poleski}, Rados{\l}aw and {Soszy{\'n}ski}, Igor and {Pietrukowicz}, Pawe{\l} and {Koz{\l}owski}, Szymon and {Rybicki}, Krzysztof A. and {Iwanek}, Patryk and {Ulaczyk}, Krzysztof and {Wrona}, Marcin and {Gromadzki}, Mariusz and {Buckley}, David and {Dong}, Subo and {Luo}, Ali},
        title = "{OGLE-2019-BLG-0468Lb,c: Two microlensing giant planets around a G-type star}",
      journal = {\aap},
         year = 2022,
        month = feb,
       volume = {658},
          eid = {A93},
        pages = {A93},
          doi = {10.1051/0004-6361/202142327},
archivePrefix = {arXiv},
       eprint = {2111.03755},
 primaryClass = {astro-ph.EP},
       adsurl = {https://ui.adsabs.harvard.edu/abs/2022A&A...658A..93H}
}

@ARTICLE{2011Natur.473..349S,
       author = {{Sumi}, T. and {Kamiya}, K. and {Bennett}, D.~P. and {Bond}, I.~A. and {Abe}, F. and {Botzler}, C.~S. and {Fukui}, A. and {Furusawa}, K. and {Hearnshaw}, J.~B. and {Itow}, Y. and {Kilmartin}, P.~M. and {Korpela}, A. and {Lin}, W. and {Ling}, C.~H. and {Masuda}, K. and {Matsubara}, Y. and {Miyake}, N. and {Motomura}, M. and {Muraki}, Y. and {Nagaya}, M. and {Nakamura}, S. and {Ohnishi}, K. and {Okumura}, T. and {Perrott}, Y.~C. and {Rattenbury}, N. and {Saito}, To. and {Sako}, T. and {Sullivan}, D.~J. and {Sweatman}, W.~L. and {Tristram}, P.~J. and {Udalski}, A. and {Szyma{\'n}ski}, M.~K. and {Kubiak}, M. and {Pietrzy{\'n}ski}, G. and {Poleski}, R. and {Soszy{\'n}ski}, I. and {Wyrzykowski}, {\L}. and {Ulaczyk}, K. and {Microlensing Observations in Astrophysics (MOA) Collaboration}},
        title = "{Unbound or distant planetary mass population detected by gravitational microlensing}",
      journal = {\nat},
         year = 2011,
        month = may,
       volume = {473},
       number = {7347},
        pages = {349-352},
          doi = {10.1038/nature10092},
archivePrefix = {arXiv},
       eprint = {1105.3544},
 primaryClass = {astro-ph.EP},
       adsurl = {https://ui.adsabs.harvard.edu/abs/2011Natur.473..349S}
}

@ARTICLE{2017Natur.548..183M,
       author = {{Mr{\'o}z}, Przemek and {Udalski}, Andrzej and {Skowron}, Jan and {Poleski}, Rados{\l}aw and {Koz{\l}owski}, Szymon and {Szyma{\'n}ski}, Micha{\l} K. and {Soszy{\'n}ski}, Igor and {Wyrzykowski}, {\L}ukasz and {Pietrukowicz}, Pawe{\l} and {Ulaczyk}, Krzysztof and {Skowron}, Dorota and {Pawlak}, Micha{\l}},
        title = "{No large population of unbound or wide-orbit Jupiter-mass planets}",
      journal = {\nat},
         year = 2017,
        month = aug,
       volume = {548},
       number = {7666},
        pages = {183-186},
          doi = {10.1038/nature23276},
archivePrefix = {arXiv},
       eprint = {1707.07634},
 primaryClass = {astro-ph.EP},
       adsurl = {https://ui.adsabs.harvard.edu/abs/2017Natur.548..183M}
}

@ARTICLE{2024A&A...692A..28K,
       author = {{Kruszy{\'n}ska}, K. and {Wyrzykowski}, {\L}. and {Rybicki}, K.~A. and {Howil}, K. and {Jab{\l}o{\'n}ska}, M. and {Kaczmarek}, Z. and {Ihanec}, N. and {Maskoli{\={u}}nas}, M. and {Bronikowski}, M. and {Pylypenko}, U. and {Udalski}, A. and {Mr{\'o}z}, P. and {Poleski}, R. and {Skowron}, J. and {Szyma{\'n}ski}, M.~K. and {Soszy{\'n}ski}, I. and {Pietrukowicz}, P. and {Koz{\l}owski}, S. and {Ulaczyk}, K. and {Iwanek}, P. and {Wrona}, M. and {Gromadzki}, M. and {Mr{\'o}z}, M.~J. and {Abe}, F. and {Bando}, K. and {Barry}, R. and {Bennett}, D.~P. and {Bhattacharya}, A. and {Bond}, I.~A. and {Fukui}, A. and {Hamada}, R. and {Hamada}, S. and {Hamasaki}, N. and {Hirao}, Y. and {Ishitani Silva}, S. and {Itow}, Y. and {Koshimoto}, N. and {Matsubara}, Y. and {Miyazaki}, S. and {Muraki}, Y. and {Nagai}, T. and {Nunota}, K. and {Olmschenk}, G. and {Ranc}, C. and {Rattenbury}, N.~J. and {Satoh}, Y. and {Sumi}, T. and {Suzuki}, D. and {Tristram}, P.~J. and {Vandorou}, A. and {Yama}, H.},
        title = "{Dark lens candidates from Gaia Data Release 3}",
      journal = {\aap},
         year = 2024,
        month = dec,
       volume = {692},
          eid = {A28},
        pages = {A28},
          doi = {10.1051/0004-6361/202449322},
archivePrefix = {arXiv},
       eprint = {2401.13759},
 primaryClass = {astro-ph.GA},
       adsurl = {https://ui.adsabs.harvard.edu/abs/2024A&A...692A..28K}
}

@ARTICLE{2024ApJ...975..216R,
       author = {{Rybicki}, Krzysztof A. and {Shvartzvald}, Yossi and {Yee}, Jennifer C. and {Calchi Novati}, Sebastiano and {Ofek}, Eran O. and {Bond}, Ian A. and {Beichman}, Charles and {Bryden}, Geoff and {Carey}, Sean and {Henderson}, Calen and {Zhu}, Wei and {Fausnaugh}, Michael M. and {Wibking}, Benjamin and {Udalski}, Andrzej and {Poleski}, Radek and {Mr{\'o}z}, Przemek and {Szyma{\'n}ski}, Micha{\l} K. and {Soszy{\'n}ski}, Igor and {Pietrukowicz}, Pawe{\l} and {Koz{\l}owski}, Szymon and {Skowron}, Jan and {Ulaczyk}, Krzysztof and {Iwanek}, Patryk and {Wrona}, Marcin and {Ryu}, Yoon-Hyun and {Albrow}, Michael D. and {Chung}, Sun-Ju and {Gould}, Andrew and {Han}, Cheongho and {Hwang}, Kyu-Ha and {Jung}, Youn Kil and {Shin}, In-Gu and {Yang}, Hongjing and {Zang}, Weicheng and {Cha}, Sang-Mok and {Kim}, Dong-Jin and {Kim}, Hyoun-Woo and {Kim}, Seung-Lee and {Lee}, Chung-Uk and {Lee}, Dong-Joo and {Lee}, Yongseok and {Park}, Byeong-Gon and {Pogge}, Richard W. and {Abe}, Fumio and {Barry}, Richard and {Bennett}, David P. and {Bhattacharya}, Aparna and {Fukui}, Akihiko and {Hamada}, Ryusei and {Hamada}, Shunya and {Hamasaki}, Naoto and {Hirao}, Yuki and {Ishitani Silva}, Stela and {Itow}, Yoshitaka and {Kirikawa}, Rintaro and {Koshimoto}, Naoki and {Matsubara}, Yutaka and {Miyazaki}, Shota and {Muraki}, Yasushi and {Nagai}, Tutumi and {Nunota}, Kansuke and {Olmschenk}, Greg and {Ranc}, Clement and {Rattenbury}, Nicholas J. and {Satoh}, Yuki K. and {Sumi}, Takahiro and {Suzuki}, Daisuke and {Tristram}, Paul. J. and {Vandorou}, Aikaterini and {Yama}, Hibiki and {Wyrzykowski}, {\L}ukasz and {Howil}, Kornel and {Kruszy{\'n}ska}, Katarzyna},
        title = "{Analysis of the Full Spitzer Microlensing Sample. I. Dark Remnant Candidates and Gaia Predictions}",
      journal = {\apj},
         year = 2024,
        month = nov,
       volume = {975},
       number = {2},
          eid = {216},
        pages = {216},
          doi = {10.3847/1538-4357/ad7bb1},
archivePrefix = {arXiv},
       eprint = {2407.13740},
 primaryClass = {astro-ph.GA},
       adsurl = {https://ui.adsabs.harvard.edu/abs/2024ApJ...975..216R}
}

@ARTICLE{2016MNRAS.458.3012W,
       author = {{Wyrzykowski}, {\L}. and {Kostrzewa-Rutkowska}, Z. and {Skowron}, J. and {Rybicki}, K.~A. and {Mr{\'o}z}, P. and {Koz{\l}owski}, S. and {Udalski}, A. and {Szyma{\'n}ski}, M.~K. and {Pietrzy{\'n}ski}, G. and {Soszy{\'n}ski}, I. and {Ulaczyk}, K. and {Pietrukowicz}, P. and {Poleski}, R. and {Pawlak}, M. and {I{\l}kiewicz}, K. and {Rattenbury}, N.~J.},
        title = "{Black hole, neutron star and white dwarf candidates from microlensing with OGLE-III}",
      journal = {\mnras},
         year = 2016,
        month = may,
       volume = {458},
       number = {3},
        pages = {3012-3026},
          doi = {10.1093/mnras/stw426},
archivePrefix = {arXiv},
       eprint = {1509.04899},
 primaryClass = {astro-ph.SR},
       adsurl = {https://ui.adsabs.harvard.edu/abs/2016MNRAS.458.3012W}
}

@ARTICLE{1998ApJ...509..687A,
       author = {{Albrow}, M. and {Beaulieu}, J. -P. and {Birch}, P. and {Caldwell}, J.~A.~R. and {Kane}, S. and {Martin}, R. and {Menzies}, J. and {Naber}, R.~M. and {Pel}, J. -W. and {Pollard}, K. and {Sackett}, P.~D. and {Sahu}, K.~C. and {Vreeswijk}, P. and {Williams}, A. and {Zwaan}, M.~A. and {PLANET Collaboration}},
        title = "{The 1995 Pilot Campaign of PLANET: Searching for Microlensing Anomalies through Precise, Rapid, Round-the-Clock Monitoring}",
      journal = {\apj},
         year = 1998,
        month = dec,
       volume = {509},
       number = {2},
        pages = {687-702},
          doi = {10.1086/306513},
archivePrefix = {arXiv},
       eprint = {astro-ph/9807299},
 primaryClass = {astro-ph},
       adsurl = {https://ui.adsabs.harvard.edu/abs/1998ApJ...509..687A}
}

@ARTICLE{2009AN....330....4T,
       author = {{Tsapras}, Y. and {Street}, R. and {Horne}, K. and {Snodgrass}, C. and {Dominik}, M. and {Allan}, A. and {Steele}, I. and {Bramich}, D.~M. and {Saunders}, E.~S. and {Rattenbury}, N. and {Mottram}, C. and {Fraser}, S. and {Clay}, N. and {Burgdorf}, M. and {Bode}, M. and {Lister}, T.~A. and {Hawkins}, E. and {Beaulieu}, J.~P. and {Fouqu{\'e}}, P. and {Albrow}, M. and {Menzies}, J. and {Cassan}, A. and {Dominis-Prester}, D.},
        title = "{RoboNet-II: Follow-up observations of microlensing events with a robotic network of telescopes}",
      journal = {Astronomische Nachrichten},
         year = 2009,
        month = jan,
       volume = {330},
       number = {1},
        pages = {4},
          doi = {10.1002/asna.200811130},
archivePrefix = {arXiv},
       eprint = {0808.0813},
 primaryClass = {astro-ph},
       adsurl = {https://ui.adsabs.harvard.edu/abs/2009AN....330....4T}
}

@INPROCEEDINGS{2008mmc..confE..38G,
       author = {{Gould}, A.},
        title = "{MicroFUN 2007}",
    booktitle = {Manchester Microlensing Conference},
         year = 2008,
       editor = {{Kerins}, E. and {Mao}, S. and {Rattenbury}, N. and {Wyrzykowski}, L.},
        month = jan,
          eid = {38},
        pages = {38},
          doi = {10.22323/1.054.0038},
       adsurl = {https://ui.adsabs.harvard.edu/abs/2008mmc..confE..38G}
}

@ARTICLE{2007P&SS...55..582B,
       author = {{Burgdorf}, M.~J. and {Bramich}, D.~M. and {Dominik}, M. and {Bode}, M.~F. and {Horne}, K.~D. and {Steele}, I.~A. and {Rattenbury}, N. and {Tsapras}, Y.},
        title = "{Exoplanet detection via microlensing with RoboNet-1.0}",
      journal = {\planss},
         year = 2007,
        month = apr,
       volume = {55},
       number = {5},
        pages = {582-588},
          doi = {10.1016/j.pss.2006.04.036},
       adsurl = {https://ui.adsabs.harvard.edu/abs/2007P&SS...55..582B}
}

@ARTICLE{2010AN....331..671D,
       author = {{Dominik}, M. and {J{\o}rgensen}, U.~G. and {Rattenbury}, N.~J. and {Mathiasen}, M. and {Hinse}, T.~C. and {Calchi Novati}, S. and {Harps{\o}e}, K. and {Bozza}, V. and {Anguita}, T. and {Burgdorf}, M.~J. and {Horne}, K. and {Hundertmark}, M. and {Kerins}, E. and {Kj{\ae}rgaard}, P. and {Liebig}, C. and {Mancini}, L. and {Masi}, G. and {Rahvar}, S. and {Ricci}, D. and {Scarpetta}, G. and {Snodgrass}, C. and {Southworth}, J. and {Street}, R.~A. and {Surdej}, J. and {Th{\"o}ne}, C.~C. and {Tsapras}, Y. and {Wambsganss}, J. and {Zub}, M.},
        title = "{Realisation of a fully-deterministic microlensing observing strategy for inferring planet populations}",
      journal = {Astronomische Nachrichten},
         year = 2010,
        month = jul,
       volume = {331},
       number = {7},
        pages = {671},
          doi = {10.1002/asna.201011400},
       adsurl = {https://ui.adsabs.harvard.edu/abs/2010AN....331..671D}
}

@ARTICLE{2008AN....329..248D,
       author = {{Dominik}, M. and {Horne}, K. and {Allan}, A. and {Rattenbury}, N.~J. and {Tsapras}, Y. and {Snodgrass}, C. and {Bode}, M.~F. and {Burgdorf}, M.~J. and {Fraser}, S.~N. and {Kerins}, E. and {Mottram}, C.~J. and {Steele}, I.~A. and {Street}, R.~A. and {Wheatley}, P.~J. and {Wyrzykowski}, {\L}.},
        title = "{ARTEMiS (Automated Robotic Terrestrial Exoplanet Microlensing Search): A possible expert-system based cooperative effort to hunt for planets of Earth mass and below}",
      journal = {Astronomische Nachrichten},
         year = 2008,
        month = mar,
       volume = {329},
       number = {3},
        pages = {248},
          doi = {10.1002/asna.200710928},
archivePrefix = {arXiv},
       eprint = {0801.2162},
 primaryClass = {astro-ph},
       adsurl = {https://ui.adsabs.harvard.edu/abs/2008AN....329..248D}
}

@ARTICLE{2017AJ....154..203B,
       author = {{Bachelet}, E. and {Norbury}, M. and {Bozza}, V. and {Street}, R.},
        title = "{pyLIMA: An Open-source Package for Microlensing Modeling. I. Presentation of the Software and Analysis of Single-lens Models}",
      journal = {\aj},
         year = 2017,
        month = nov,
       volume = {154},
       number = {5},
          eid = {203},
        pages = {203},
          doi = {10.3847/1538-3881/aa911c},
       adsurl = {https://ui.adsabs.harvard.edu/abs/2017AJ....154..203B}
}

@ARTICLE{2018MNRAS.479.5157B,
       author = {{Bozza}, Valerio and {Bachelet}, Etienne and {Bartoli{\'c}}, Fran and {Heintz}, Tyler M. and {Hoag}, Ava R. and {Hundertmark}, Markus},
        title = "{VBBINARYLENSING: a public package for microlensing light-curve computation}",
      journal = {\mnras},
         year = 2018,
        month = oct,
       volume = {479},
       number = {4},
        pages = {5157-5167},
          doi = {10.1093/mnras/sty1791},
archivePrefix = {arXiv},
       eprint = {1805.05653},
 primaryClass = {astro-ph.IM},
       adsurl = {https://ui.adsabs.harvard.edu/abs/2018MNRAS.479.5157B}
}

@ARTICLE{2013PASP..125..306F,
       author = {{Foreman-Mackey}, Daniel and {Hogg}, David W. and {Lang}, Dustin and {Goodman}, Jonathan},
        title = "{emcee: The MCMC Hammer}",
      journal = {\pasp},
         year = 2013,
        month = mar,
       volume = {125},
       number = {925},
        pages = {306},
          doi = {10.1086/670067},
archivePrefix = {arXiv},
       eprint = {1202.3665},
 primaryClass = {astro-ph.IM},
       adsurl = {https://ui.adsabs.harvard.edu/abs/2013PASP..125..306F}
}

@ARTICLE{2024A&A...688A..83B,
       author = {{Bozza}, V.},
        title = "{RTModel: A platform for real-time modeling and massive analyses of microlensing events}",
      journal = {\aap},
         year = 2024,
        month = aug,
       volume = {688},
          eid = {A83},
        pages = {A83},
          doi = {10.1051/0004-6361/202450450},
archivePrefix = {arXiv},
       eprint = {2405.04092},
 primaryClass = {astro-ph.IM},
       adsurl = {https://ui.adsabs.harvard.edu/abs/2024A&A...688A..83B}
}

@ARTICLE{2010A&A...523A..48J,
       author = {{Jordi}, C. and {Gebran}, M. and {Carrasco}, J.~M. and {de Bruijne}, J. and {Voss}, H. and {Fabricius}, C. and {Knude}, J. and {Vallenari}, A. and {Kohley}, R. and {Mora}, A.},
        title = "{Gaia broad band photometry}",
      journal = {\aap},
         year = 2010,
        month = nov,
       volume = {523},
          eid = {A48},
        pages = {A48},
          doi = {10.1051/0004-6361/201015441},
archivePrefix = {arXiv},
       eprint = {1008.0815},
 primaryClass = {astro-ph.IM},
       adsurl = {https://ui.adsabs.harvard.edu/abs/2010A&A...523A..48J}
}

@ARTICLE{2021A&A...652A..76H,
       author = {{Hodgkin}, S.~T. and {Harrison}, D.~L. and {Breedt}, E. and {Wevers}, T. and {Rixon}, G. and {Delgado}, A. and {Yoldas}, A. and {Kostrzewa-Rutkowska}, Z. and {Wyrzykowski}, {\L}. and {van Leeuwen}, M. and {Blagorodnova}, N. and {Campbell}, H. and {Eappachen}, D. and {Fraser}, M. and {Ihanec}, N. and {Koposov}, S.~E. and {Kruszy{\'n}ska}, K. and {Marton}, G. and {Rybicki}, K.~A. and {Brown}, A.~G.~A. and {Burgess}, P.~W. and {Busso}, G. and {Cowell}, S. and {De Angeli}, F. and {Diener}, C. and {Evans}, D.~W. and {Gilmore}, G. and {Holland}, G. and {Jonker}, P.~G. and {van Leeuwen}, F. and {Mignard}, F. and {Osborne}, P.~J. and {Portell}, J. and {Prusti}, T. and {Richards}, P.~J. and {Riello}, M. and {Seabroke}, G.~M. and {Walton}, N.~A. and {{\'A}brah{\'a}m}, P. and {Altavilla}, G. and {Baker}, S.~G. and {Bastian}, U. and {O'Brien}, P. and {de Bruijne}, J. and {Butterley}, T. and {Carrasco}, J.~M. and {Casta{\~n}eda}, J. and {Clark}, J.~S. and {Clementini}, G. and {Copperwheat}, C.~M. and {Cropper}, M. and {Damljanovic}, G. and {Davidson}, M. and {Davis}, C.~J. and {Dennefeld}, M. and {Dhillon}, V.~S. and {Dolding}, C. and {Dominik}, M. and {Esquej}, P. and {Eyer}, L. and {Fabricius}, C. and {Fridman}, M. and {Froebrich}, D. and {Garralda}, N. and {Gomboc}, A. and {Gonz{\'a}lez-Vidal}, J.~J. and {Guerra}, R. and {Hambly}, N.~C. and {Hardy}, L.~K. and {Holl}, B. and {Hourihane}, A. and {Japelj}, J. and {Kann}, D.~A. and {Kiss}, C. and {Knigge}, C. and {Kolb}, U. and {Komossa}, S. and {K{\'o}sp{\'a}l}, {\'A}. and {Kov{\'a}cs}, G. and {Kun}, M. and {Leto}, G. and {Lewis}, F. and {Littlefair}, S.~P. and {Mahabal}, A.~A. and {Mundell}, C.~G. and {Nagy}, Z. and {Padeletti}, D. and {Palaversa}, L. and {Pigulski}, A. and {Pretorius}, M.~L. and {van Reeven}, W. and {Ribeiro}, V.~A.~R.~M. and {Roelens}, M. and {Rowell}, N. and {Schartel}, N. and {Scholz}, A. and {Schwope}, A. and {Sip{\H{o}}cz}, B.~M. and {Smartt}, S.~J. and {Smith}, M.~D. and {Serraller}, I. and {Steeghs}, D. and {Sullivan}, M. and {Szabados}, L. and {Szegedi-Elek}, E. and {Tisserand}, P. and {Tomasella}, L. and {van Velzen}, S. and {Whitelock}, P.~A. and {Wilson}, R.~W. and {Young}, D.~R.},
        title = "{Gaia Early Data Release 3. Gaia photometric science alerts}",
      journal = {\aap},
         year = 2021,
        month = aug,
       volume = {652},
          eid = {A76},
        pages = {A76},
          doi = {10.1051/0004-6361/202140735},
archivePrefix = {arXiv},
       eprint = {2106.01394},
 primaryClass = {astro-ph.IM},
       adsurl = {https://ui.adsabs.harvard.edu/abs/2021A&A...652A..76H}
}

@ARTICLE{2016A&A...595A...1G,
       author = {{Gaia Collaboration} and {Prusti}, T. and {de Bruijne}, J.~H.~J. and {Brown}, A.~G.~A. and {Vallenari}, A. and {Babusiaux}, C. and {Bailer-Jones}, C.~A.~L. and {Bastian}, U. and {Biermann}, M. and {Evans}, D.~W. and {Eyer}, L. and {Jansen}, F. and {Jordi}, C. and {Klioner}, S.~A. and {Lammers}, U. and {Lindegren}, L. and {Luri}, X. and {Mignard}, F. and {Milligan}, D.~J. and {Panem}, C. and {Poinsignon}, V. and {Pourbaix}, D. and {Randich}, S. and {Sarri}, G. and {Sartoretti}, P. and {Siddiqui}, H.~I. and {Soubiran}, C. and {Valette}, V. and {van Leeuwen}, F. and {Walton}, N.~A. and {Aerts}, C. and {Arenou}, F. and {Cropper}, M. and {Drimmel}, R. and {H{\o}g}, E. and {Katz}, D. and {Lattanzi}, M.~G. and {O'Mullane}, W. and {Grebel}, E.~K. and {Holland}, A.~D. and {Huc}, C. and {Passot}, X. and {Bramante}, L. and {Cacciari}, C. and {Casta{\~n}eda}, J. and {Chaoul}, L. and {Cheek}, N. and {De Angeli}, F. and {Fabricius}, C. and {Guerra}, R. and {Hern{\'a}ndez}, J. and {Jean-Antoine-Piccolo}, A. and {Masana}, E. and {Messineo}, R. and {Mowlavi}, N. and {Nienartowicz}, K. and {Ord{\'o}{\~n}ez-Blanco}, D. and {Panuzzo}, P. and {Portell}, J. and {Richards}, P.~J. and {Riello}, M. and {Seabroke}, G.~M. and {Tanga}, P. and {Th{\'e}venin}, F. and {Torra}, J. and {Els}, S.~G. and {Gracia-Abril}, G. and {Comoretto}, G. and {Garcia-Reinaldos}, M. and {Lock}, T. and {Mercier}, E. and {Altmann}, M. and {Andrae}, R. and {Astraatmadja}, T.~L. and {Bellas-Velidis}, I. and {Benson}, K. and {Berthier}, J. and {Blomme}, R. and {Busso}, G. and {Carry}, B. and {Cellino}, A. and {Clementini}, G. and {Cowell}, S. and {Creevey}, O. and {Cuypers}, J. and {Davidson}, M. and {De Ridder}, J. and {de Torres}, A. and {Delchambre}, L. and {Dell'Oro}, A. and {Ducourant}, C. and {Fr{\'e}mat}, Y. and {Garc{\'\i}a-Torres}, M. and {Gosset}, E. and {Halbwachs}, J. -L. and {Hambly}, N.~C. and {Harrison}, D.~L. and {Hauser}, M. and {Hestroffer}, D. and {Hodgkin}, S.~T. and {Huckle}, H.~E. and {Hutton}, A. and {Jasniewicz}, G. and {Jordan}, S. and {Kontizas}, M. and {Korn}, A.~J. and {Lanzafame}, A.~C. and {Manteiga}, M. and {Moitinho}, A. and {Muinonen}, K. and {Osinde}, J. and {Pancino}, E. and {Pauwels}, T. and {Petit}, J. -M. and {Recio-Blanco}, A. and {Robin}, A.~C. and {Sarro}, L.~M. and {Siopis}, C. and {Smith}, M. and {Smith}, K.~W. and {Sozzetti}, A. and {Thuillot}, W. and {van Reeven}, W. and {Viala}, Y. and {Abbas}, U. and {Abreu Aramburu}, A. and {Accart}, S. and {Aguado}, J.~J. and {Allan}, P.~M. and {Allasia}, W. and {Altavilla}, G. and {{\'A}lvarez}, M.~A. and {Alves}, J. and {Anderson}, R.~I. and {Andrei}, A.~H. and {Anglada Varela}, E. and {Antiche}, E. and {Antoja}, T. and {Ant{\'o}n}, S. and {Arcay}, B. and {Atzei}, A. and {Ayache}, L. and {Bach}, N. and {Baker}, S.~G. and {Balaguer-N{\'u}{\~n}ez}, L. and {Barache}, C. and {Barata}, C. and {Barbier}, A. and {Barblan}, F. and {Baroni}, M. and {Barrado y Navascu{\'e}s}, D. and {Barros}, M. and {Barstow}, M.~A. and {Becciani}, U. and {Bellazzini}, M. and {Bellei}, G. and {Bello Garc{\'\i}a}, A. and {Belokurov}, V. and {Bendjoya}, P. and {Berihuete}, A. and {Bianchi}, L. and {Bienaym{\'e}}, O. and {Billebaud}, F. and {Blagorodnova}, N. and {Blanco-Cuaresma}, S. and {Boch}, T. and {Bombrun}, A. and {Borrachero}, R. and {Bouquillon}, S. and {Bourda}, G. and {Bouy}, H. and {Bragaglia}, A. and {Breddels}, M.~A. and {Brouillet}, N. and {Br{\"u}semeister}, T. and {Bucciarelli}, B. and {Budnik}, F. and {Burgess}, P. and {Burgon}, R. and {Burlacu}, A. and {Busonero}, D. and {Buzzi}, R. and {Caffau}, E. and {Cambras}, J. and {Campbell}, H. and {Cancelliere}, R. and {Cantat-Gaudin}, T. and {Carlucci}, T. and {Carrasco}, J.~M. and {Castellani}, M. and {Charlot}, P. and {Charnas}, J. and {Charvet}, P. and {Chassat}, F. and {Chiavassa}, A. and {Clotet}, M. and {Cocozza}, G. and {Collins}, R.~S. and {Collins}, P. and {Costigan}, G.},
        title = "{The Gaia mission}",
      journal = {\aap},
         year = 2016,
        month = nov,
       volume = {595},
          eid = {A1},
        pages = {A1},
          doi = {10.1051/0004-6361/201629272},
archivePrefix = {arXiv},
       eprint = {1609.04153},
 primaryClass = {astro-ph.IM},
       adsurl = {https://ui.adsabs.harvard.edu/abs/2016A&A...595A...1G}
}

@ARTICLE{2014ApJ...788...48S,
       author = {{Shappee}, B.~J. and {Prieto}, J.~L. and {Grupe}, D. and {Kochanek}, C.~S. and {Stanek}, K.~Z. and {De Rosa}, G. and {Mathur}, S. and {Zu}, Y. and {Peterson}, B.~M. and {Pogge}, R.~W. and {Komossa}, S. and {Im}, M. and {Jencson}, J. and {Holoien}, T.~W. -S. and {Basu}, U. and {Beacom}, J.~F. and {Szczygie{\l}}, D.~M. and {Brimacombe}, J. and {Adams}, S. and {Campillay}, A. and {Choi}, C. and {Contreras}, C. and {Dietrich}, M. and {Dubberley}, M. and {Elphick}, M. and {Foale}, S. and {Giustini}, M. and {Gonzalez}, C. and {Hawkins}, E. and {Howell}, D.~A. and {Hsiao}, E.~Y. and {Koss}, M. and {Leighly}, K.~M. and {Morrell}, N. and {Mudd}, D. and {Mullins}, D. and {Nugent}, J.~M. and {Parrent}, J. and {Phillips}, M.~M. and {Pojmanski}, G. and {Rosing}, W. and {Ross}, R. and {Sand}, D. and {Terndrup}, D.~M. and {Valenti}, S. and {Walker}, Z. and {Yoon}, Y.},
        title = "{The Man behind the Curtain: X-Rays Drive the UV through NIR Variability in the 2013 Active Galactic Nucleus Outburst in NGC 2617}",
      journal = {\apj},
         year = 2014,
        month = jun,
       volume = {788},
       number = {1},
          eid = {48},
        pages = {48},
          doi = {10.1088/0004-637X/788/1/48},
archivePrefix = {arXiv},
       eprint = {1310.2241},
 primaryClass = {astro-ph.HE},
       adsurl = {https://ui.adsabs.harvard.edu/abs/2014ApJ...788...48S}
}

@ARTICLE{2019MNRAS.485..961J,
       author = {{Jayasinghe}, T. and {Stanek}, K.~Z. and {Kochanek}, C.~S. and {Shappee}, B.~J. and {Holoien}, T.~W. -S. and {Thompson}, Todd A. and {Prieto}, J.~L. and {Dong}, Subo and {Pawlak}, M. and {Pejcha}, O. and {Shields}, J.~V. and {Pojmanski}, G. and {Otero}, S. and {Hurst}, N. and {Britt}, C.~A. and {Will}, D.},
        title = "{The ASAS-SN catalogue of variable stars III: variables in the southern TESS continuous viewing zone}",
      journal = {\mnras},
         year = 2019,
        month = may,
       volume = {485},
       number = {1},
        pages = {961-971},
          doi = {10.1093/mnras/stz444},
archivePrefix = {arXiv},
       eprint = {1901.00009},
 primaryClass = {astro-ph.SR},
       adsurl = {https://ui.adsabs.harvard.edu/abs/2019MNRAS.485..961J}
}

@ARTICLE{2013PASP..125.1031B,
       author = {{Brown}, T.~M. and {Baliber}, N. and {Bianco}, F.~B. and {Bowman}, M. and {Burleson}, B. and {Conway}, P. and {Crellin}, M. and {Depagne}, {\'E}. and {De Vera}, J. and {Dilday}, B. and {Dragomir}, D. and {Dubberley}, M. and {Eastman}, J.~D. and {Elphick}, M. and {Falarski}, M. and {Foale}, S. and {Ford}, M. and {Fulton}, B.~J. and {Garza}, J. and {Gomez}, E.~L. and {Graham}, M. and {Greene}, R. and {Haldeman}, B. and {Hawkins}, E. and {Haworth}, B. and {Haynes}, R. and {Hidas}, M. and {Hjelstrom}, A.~E. and {Howell}, D.~A. and {Hygelund}, J. and {Lister}, T.~A. and {Lobdill}, R. and {Martinez}, J. and {Mullins}, D.~S. and {Norbury}, M. and {Parrent}, J. and {Paulson}, R. and {Petry}, D.~L. and {Pickles}, A. and {Posner}, V. and {Rosing}, W.~E. and {Ross}, R. and {Sand}, D.~J. and {Saunders}, E.~S. and {Shobbrook}, J. and {Shporer}, A. and {Street}, R.~A. and {Thomas}, D. and {Tsapras}, Y. and {Tufts}, J.~R. and {Valenti}, S. and {Vander Horst}, K. and {Walker}, Z. and {White}, G. and {Willis}, M.},
        title = "{Las Cumbres Observatory Global Telescope Network}",
      journal = {\pasp},
         year = 2013,
        month = sep,
       volume = {125},
       number = {931},
        pages = {1031},
          doi = {10.1086/673168},
archivePrefix = {arXiv},
       eprint = {1305.2437},
 primaryClass = {astro-ph.IM},
       adsurl = {https://ui.adsabs.harvard.edu/abs/2013PASP..125.1031B}
}

@ARTICLE{2000ApJ...542..785G,
       author = {{Gould}, Andrew},
        title = "{A Natural Formalism for Microlensing}",
      journal = {\apj},
         year = 2000,
        month = oct,
       volume = {542},
       number = {2},
        pages = {785-788},
          doi = {10.1086/317037},
archivePrefix = {arXiv},
       eprint = {astro-ph/0001421},
 primaryClass = {astro-ph},
       adsurl = {https://ui.adsabs.harvard.edu/abs/2000ApJ...542..785G}
}

@ARTICLE{2021MNRAS.505..126B,
       author = {{Bozza}, Valerio and {Khalouei}, Elahe and {Bachelet}, Etienne},
        title = "{A public code for astrometric microlensing with contour integration}",
      journal = {\mnras},
         year = 2021,
        month = jul,
       volume = {505},
       number = {1},
        pages = {126-135},
          doi = {10.1093/mnras/stab1376},
archivePrefix = {arXiv},
       eprint = {2011.04780},
 primaryClass = {astro-ph.IM},
       adsurl = {https://ui.adsabs.harvard.edu/abs/2021MNRAS.505..126B}
}

@ARTICLE{2011ApJ...738...87S,
       author = {{Skowron}, J. and {Udalski}, A. and {Gould}, A. and {Dong}, Subo and {Monard}, L.~A.~G. and {Han}, C. and {Nelson}, C.~R. and {McCormick}, J. and {Moorhouse}, D. and {Thornley}, G. and {Maury}, A. and {Bramich}, D.~M. and {Greenhill}, J. and {Koz{\l}owski}, S. and {Bond}, I. and {Poleski}, R. and {Wyrzykowski}, {\L}. and {Ulaczyk}, K. and {Kubiak}, M. and {Szyma{\'n}ski}, M.~K. and {Pietrzy{\'n}ski}, G. and {Soszy{\'n}ski}, I. and {OGLE Collaboration} and {Gaudi}, B.~S. and {Yee}, J.~C. and {Hung}, L. -W. and {Pogge}, R.~W. and {DePoy}, D.~L. and {Lee}, C. -U. and {Park}, B. -G. and {Allen}, W. and {Mallia}, F. and {Drummond}, J. and {Bolt}, G. and {{\ensuremath{\mu}}FUN Collaboration} and {Allan}, A. and {Browne}, P. and {Clay}, N. and {Dominik}, M. and {Fraser}, S. and {Horne}, K. and {Kains}, N. and {Mottram}, C. and {Snodgrass}, C. and {Steele}, I. and {Street}, R.~A. and {Tsapras}, Y. and {RoboNet Collaboration} and {Abe}, F. and {Bennett}, D.~P. and {Botzler}, C.~S. and {Douchin}, D. and {Freeman}, M. and {Fukui}, A. and {Furusawa}, K. and {Hayashi}, F. and {Hearnshaw}, J.~B. and {Hosaka}, S. and {Itow}, Y. and {Kamiya}, K. and {Kilmartin}, P.~M. and {Korpela}, A. and {Lin}, W. and {Ling}, C.~H. and {Makita}, S. and {Masuda}, K. and {Matsubara}, Y. and {Muraki}, Y. and {Nagayama}, T. and {Miyake}, N. and {Nishimoto}, K. and {Ohnishi}, K. and {Perrott}, Y.~C. and {Rattenbury}, N. and {Saito}, To. and {Skuljan}, L. and {Sullivan}, D.~J. and {Sumi}, T. and {Suzuki}, D. and {Sweatman}, W.~L. and {Tristram}, P.~J. and {Wada}, K. and {Yock}, P.~C.~M. and {MOA Collaboration} and {Beaulieu}, J. -P. and {Fouqu{\'e}}, P. and {Albrow}, M.~D. and {Batista}, V. and {Brillant}, S. and {Caldwell}, J.~A.~R. and {Cassan}, A. and {Cole}, A. and {Cook}, K.~H. and {Coutures}, Ch. and {Dieters}, S. and {Dominis Prester}, D. and {Donatowicz}, J. and {Kane}, S.~R. and {Kubas}, D. and {Marquette}, J. -B. and {Martin}, R. and {Menzies}, J. and {Sahu}, K.~C. and {Wambsganss}, J. and {Williams}, A. and {Zub}, M. and {PLANET Collaboration}},
        title = "{Binary Microlensing Event OGLE-2009-BLG-020 Gives Verifiable Mass, Distance, and Orbit Predictions}",
      journal = {\apj},
         year = 2011,
        month = sep,
       volume = {738},
       number = {1},
          eid = {87},
        pages = {87},
          doi = {10.1088/0004-637X/738/1/87},
archivePrefix = {arXiv},
       eprint = {1101.3312},
 primaryClass = {astro-ph.SR},
       adsurl = {https://ui.adsabs.harvard.edu/abs/2011ApJ...738...87S}
}

@ARTICLE{2024AJ....168...24B,
       author = {{Bachelet}, E. and {Hundertmark}, M. and {Calchi Novati}, S.},
        title = "{Estimating Microlensing Parameters from Observables and Stellar Isochrones with pyLIMASS}",
      journal = {\aj},
         year = 2024,
        month = jul,
       volume = {168},
       number = {1},
          eid = {24},
        pages = {24},
          doi = {10.3847/1538-3881/ad4862},
archivePrefix = {arXiv},
       eprint = {2405.02230},
 primaryClass = {astro-ph.IM},
       adsurl = {https://ui.adsabs.harvard.edu/abs/2024AJ....168...24B}
}

@ARTICLE{2022MNRAS.513.2719V,
       author = {{Vines}, Jose I. and {Jenkins}, James S.},
        title = "{ARIADNE: measuring accurate and precise stellar parameters through SED fitting}",
      journal = {\mnras},
         year = 2022,
        month = jun,
       volume = {513},
       number = {2},
        pages = {2719-2731},
          doi = {10.1093/mnras/stac956},
archivePrefix = {arXiv},
       eprint = {2204.03769},
 primaryClass = {astro-ph.SR},
       adsurl = {https://ui.adsabs.harvard.edu/abs/2022MNRAS.513.2719V}
}

@ARTICLE{2020MNRAS.493.3132S,
       author = {{Speagle}, Joshua S.},
        title = "{DYNESTY: a dynamic nested sampling package for estimating Bayesian posteriors and evidences}",
      journal = {\mnras},
         year = 2020,
        month = apr,
       volume = {493},
       number = {3},
        pages = {3132-3158},
          doi = {10.1093/mnras/staa278},
archivePrefix = {arXiv},
       eprint = {1904.02180},
 primaryClass = {astro-ph.IM},
       adsurl = {https://ui.adsabs.harvard.edu/abs/2020MNRAS.493.3132S}
}

@ARTICLE{1999PASP..111...63F,
       author = {{Fitzpatrick}, Edward L.},
        title = "{Correcting for the Effects of Interstellar Extinction}",
      journal = {\pasp},
         year = 1999,
        month = jan,
       volume = {111},
       number = {755},
        pages = {63-75},
          doi = {10.1086/316293},
archivePrefix = {arXiv},
       eprint = {astro-ph/9809387},
 primaryClass = {astro-ph},
       adsurl = {https://ui.adsabs.harvard.edu/abs/1999PASP..111...63F}
}

@ARTICLE{2025ApJ...992...39Z,
       author = {{Zucker}, Catherine and {Saydjari}, Andrew K. and {Speagle}, Joshua S. and {Schlafly}, Edward F. and {Green}, Gregory M. and {Benjamin}, Robert and {Peek}, Joshua and {Edenhofer}, Gordian and {Goodman}, Alyssa and {Kuhn}, Michael A. and {Finkbeiner}, Douglas P.},
        title = "{A Deep, High-angular-resolution 3D Dust Map of the Southern Galactic Plane}",
      journal = {\apj},
         year = 2025,
        month = oct,
       volume = {992},
       number = {1},
          eid = {39},
        pages = {39},
          doi = {10.3847/1538-4357/adfbe6},
archivePrefix = {arXiv},
       eprint = {2503.02657},
 primaryClass = {astro-ph.GA},
       adsurl = {https://ui.adsabs.harvard.edu/abs/2025ApJ...992...39Z}
}

@ARTICLE{2013A&A...553A...6H,
       author = {{Husser}, T.-O. and {Wende-von Berg}, S. and {Dreizler}, S. and {Homeier}, D. and {Reiners}, A. and {Barman}, T. and {Hauschildt}, P.~H.},
        title = "{A new extensive library of PHOENIX stellar atmospheres and synthetic spectra}",
      journal = {\aap},
         year = 2013,
        month = may,
       volume = {553},
          eid = {A6},
        pages = {A6},
          doi = {10.1051/0004-6361/201219058},
archivePrefix = {arXiv},
       eprint = {1303.5632},
 primaryClass = {astro-ph.SR},
       adsurl = {https://ui.adsabs.harvard.edu/abs/2013A&A...553A...6H}
}

@ARTICLE{2019CoSka..49..125Z,
       author = {{Zieli{\'n}ski}, P. and {Wyrzykowski}, {\L}. and {Rybicki}, K. and {Ko{\l}aczkowski}, Z. and {Bru{\'s}}, P. and {Miko{\l}ajczyk}, P.},
        title = "{CPCS 2.0 {\textemdash} new automatic tool for time-domain astronomy}",
      journal = {Contributions of the Astronomical Observatory Skalnate Pleso},
         year = 2019,
        month = may,
       volume = {49},
       number = {2},
        pages = {125-131},
       adsurl = {https://ui.adsabs.harvard.edu/abs/2019CoSka..49..125Z}
}

@ARTICLE{2006AcA....56..145W,
       author = {{Wyrzykowski}, L. and {Udalski}, A. and {Mao}, S. and {Kubiak}, M. and {Szymanski}, M.~K. and {Pietrzynski}, G. and {Soszynski}, I. and {Szewczyk}, O.},
        title = "{The Optical Gravitational Lensing Experiment. Variable Baseline Microlensing Events in the Galactic Bulge.}",
      journal = {\actaa},
         year = 2006,
        month = jun,
       volume = {56},
        pages = {145-169},
          doi = {10.48550/arXiv.astro-ph/0607134},
archivePrefix = {arXiv},
       eprint = {astro-ph/0607134},
 primaryClass = {astro-ph},
       adsurl = {https://ui.adsabs.harvard.edu/abs/2006AcA....56..145W}
}

@ARTICLE{2017PASP..129j4502K,
       author = {{Kochanek}, C.~S. and {Shappee}, B.~J. and {Stanek}, K.~Z. and {Holoien}, T.~W.-S. and {Thompson}, Todd A. and {Prieto}, J.~L. and {Dong}, Subo and {Shields}, J.~V. and {Will}, D. and {Britt}, C. and {Perzanowski}, D. and {Pojma{\'n}ski}, G.},
        title = "{The All-Sky Automated Survey for Supernovae (ASAS-SN) Light Curve Server v1.0}",
      journal = {\pasp},
         year = 2017,
        month = oct,
       volume = {129},
       number = {980},
        pages = {104502},
          doi = {10.1088/1538-3873/aa80d9},
archivePrefix = {arXiv},
       eprint = {1706.07060},
 primaryClass = {astro-ph.SR},
       adsurl = {https://ui.adsabs.harvard.edu/abs/2017PASP..129j4502K}
}

@ARTICLE{2011A&A...536A.105V,
       author = {{Vernet}, J. and {Dekker}, H. and {D'Odorico}, S. and {Kaper}, L. and {Kjaergaard}, P. and {Hammer}, F. and {Randich}, S. and {Zerbi}, F. and {Groot}, P.~J. and {Hjorth}, J. and {Guinouard}, I. and {Navarro}, R. and {Adolfse}, T. and {Albers}, P.~W. and {Amans}, J.-P. and {Andersen}, J.~J. and {Andersen}, M.~I. and {Binetruy}, P. and {Bristow}, P. and {Castillo}, R. and {Chemla}, F. and {Christensen}, L. and {Conconi}, P. and {Conzelmann}, R. and {Dam}, J. and {de Caprio}, V. and {de Ugarte Postigo}, A. and {Delabre}, B. and {di Marcantonio}, P. and {Downing}, M. and {Elswijk}, E. and {Finger}, G. and {Fischer}, G. and {Flores}, H. and {Fran{\c{c}}ois}, P. and {Goldoni}, P. and {Guglielmi}, L. and {Haigron}, R. and {Hanenburg}, H. and {Hendriks}, I. and {Horrobin}, M. and {Horville}, D. and {Jessen}, N.~C. and {Kerber}, F. and {Kern}, L. and {Kiekebusch}, M. and {Kleszcz}, P. and {Klougart}, J. and {Kragt}, J. and {Larsen}, H.~H. and {Lizon}, J.-L. and {Lucuix}, C. and {Mainieri}, V. and {Manuputy}, R. and {Martayan}, C. and {Mason}, E. and {Mazzoleni}, R. and {Michaelsen}, N. and {Modigliani}, A. and {Moehler}, S. and {M{\o}ller}, P. and {Norup S{\o}rensen}, A. and {N{\o}rregaard}, P. and {P{\'e}roux}, C. and {Patat}, F. and {Pena}, E. and {Pragt}, J. and {Reinero}, C. and {Rigal}, F. and {Riva}, M. and {Roelfsema}, R. and {Royer}, F. and {Sacco}, G. and {Santin}, P. and {Schoenmaker}, T. and {Spano}, P. and {Sweers}, E. and {Ter Horst}, R. and {Tintori}, M. and {Tromp}, N. and {van Dael}, P. and {van der Vliet}, H. and {Venema}, L. and {Vidali}, M. and {Vinther}, J. and {Vola}, P. and {Winters}, R. and {Wistisen}, D. and {Wulterkens}, G. and {Zacchei}, A.},
        title = "{X-shooter, the new wide band intermediate resolution spectrograph at the ESO Very Large Telescope}",
      journal = {\aap},
         year = 2011,
        month = dec,
       volume = {536},
          eid = {A105},
        pages = {A105},
          doi = {10.1051/0004-6361/201117752},
archivePrefix = {arXiv},
       eprint = {1110.1944},
 primaryClass = {astro-ph.IM},
       adsurl = {https://ui.adsabs.harvard.edu/abs/2011A&A...536A.105V}
}

@ARTICLE{2024PASP..136f4501S,
       author = {{Street}, R.~A. and {Bachelet}, E. and {Tsapras}, Y. and {Hundertmark}, M.~P.~G. and {Bozza}, V. and {Bramich}, D.~M. and {Cassan}, A. and {Dominik}, M. and {Figuera Jaimes}, R. and {Horne}, K. and {Mao}, S. and {Saha}, A. and {Wambsganss}, J. and {Zang}, Weicheng},
        title = "{ROME/REA: Three-year, Tri-color Timeseries Photometry of the Galactic Bulge}",
      journal = {\pasp},
         year = 2024,
        month = jun,
       volume = {136},
       number = {6},
          eid = {064501},
        pages = {064501},
          doi = {10.1088/1538-3873/ad4e69},
archivePrefix = {arXiv},
       eprint = {2403.05987},
 primaryClass = {astro-ph.GA},
       adsurl = {https://ui.adsabs.harvard.edu/abs/2024PASP..136f4501S}
}

@ARTICLE{2019MNRAS.487.4603T,
       author = {{Tsapras}, Y. and {Cassan}, A. and {Ranc}, C. and {Bachelet}, E. and {Street}, R. and {Udalski}, A. and {Hundertmark}, M. and {Bozza}, V. and {Beaulieu}, J.~P. and {Marquette}, J.~B. and {Euteneuer}, E. and {Bramich}, D.~M. and {Dominik}, M. and {Figuera Jaimes}, R. and {Horne}, K. and {Mao}, S. and {Menzies}, J. and {Schmidt}, R. and {Snodgrass}, C. and {Steele}, I.~A. and {Wambsganss}, J. and {Mr{\'o}z}, P. and {Szyma{\'n}ski}, M.~K. and {Soszy{\'n}ski}, I. and {Skowron}, J. and {Pietrukowicz}, P. and {Koz{\l}owski}, S. and {Poleski}, R. and {Ulaczyk}, K. and {Pawlak}, M. and {J{\o}rgensen}, U.~G. and {Skottfelt}, J. and {Popovas}, A. and {Ciceri}, S. and {Korhonen}, H. and {Kuffmeier}, M. and {Evans}, D.~F. and {Peixinho}, N. and {Hinse}, T.~C. and {Burgdorf}, M.~J. and {Southworth}, J. and {Tronsgaard}, R. and {Kerins}, E. and {Andersen}, M.~I. and {Rahvar}, S. and {Wang}, Y. and {Wertz}, O. and {Rabus}, M. and {Calchi Novati}, S. and {D'Ago}, G. and {Scarpetta}, G. and {Mancini}, L. and {Abe}, F. and {Asakura}, Y. and {Bennett}, D.~P. and {Bhattacharya}, A. and {Donachie}, M. and {Evans}, P. and {Fukui}, A. and {Hirao}, Y. and {Itow}, Y. and {Kawasaki}, K. and {Koshimoto}, N. and {Li}, M.~C.~A. and {Ling}, C.~H. and {Masuda}, K. and {Matsubara}, Y. and {Muraki}, Y. and {Miyazaki}, S. and {Nagakane}, M. and {Ohnishi}, K. and {Rattenbury}, N. and {Saito}, To and {Sharan}, A. and {Shibai}, H. and {Sullivan}, D.~J. and {Sumi}, T. and {Suzuki}, D. and {Tristram}, P.~J. and {Yamada}, T. and {Yonehara}, A. and {Robonet Team}},
        title = "{An analysis of binary microlensing event OGLE-2015-BLG-0060}",
      journal = {\mnras},
         year = 2019,
        month = aug,
       volume = {487},
       number = {4},
        pages = {4603-4614},
          doi = {10.1093/mnras/stz1404},
archivePrefix = {arXiv},
       eprint = {1906.02630},
 primaryClass = {astro-ph.EP},
       adsurl = {https://ui.adsabs.harvard.edu/abs/2019MNRAS.487.4603T}
}

@INPROCEEDINGS{2004SPIE.5492.1613C,
       author = {{Covino}, Stefano and {Stefanon}, Mauro and {Sciuto}, Giorgio and {Fernandez-Soto}, Alberto and {Tosti}, Gino and {Zerbi}, Filippo M. and {Chincarini}, Guido and {Antonelli}, Lucio A. and {Conconi}, Paolo and {Cutispoto}, Giuseppe and {Molinari}, Emilio and {Nicastro}, Luciano and {Rodono}, Marcello},
        title = "{REM: a fully robotic telescope for GRB observations}",
    booktitle = {Ground-based Instrumentation for Astronomy},
         year = 2004,
       editor = {{Moorwood}, Alan F.~M. and {Iye}, Masanori},
       series = {Society of Photo-Optical Instrumentation Engineers (SPIE) Conference Series},
       volume = {5492},
        month = sep,
        pages = {1613-1622},
          doi = {10.1117/12.551532},
       adsurl = {https://ui.adsabs.harvard.edu/abs/2004SPIE.5492.1613C}
}

@ARTICLE{2012JAVSO..40.1003H,
       author = {{Hambsch}, F.-J.},
        title = "{ROAD (Remote Observatory Atacama Desert): Intensive Observations of Variable Stars}",
      journal = {\jaavso},
         year = 2012,
        month = oct,
       volume = {40},
       number = {2},
        pages = {1003},
       adsurl = {https://ui.adsabs.harvard.edu/abs/2012JAVSO..40.1003H}
}

@INPROCEEDINGS{2025RMxAC..59..167M,
       author = {{Mikolajczyk}, P.~J. and {Zieli{\'n}ski}, P. and {Wyrzykowski}, L. and {Krawczyk}, A. and {Kotysz}, K.},
        title = "{Black Hole TOM - an Automatic Tool for Photometric Time-Domain Data}",
    booktitle = {Revista Mexicana de Astronomia y Astrofisica Conference Series},
         year = 2025,
       series = {Revista Mexicana de Astronomia y Astrofisica Conference Series},
       volume = {59},
        month = jul,
        pages = {167-172},
          doi = {10.22201/ia.14052059p.2025.59.26},
       adsurl = {https://ui.adsabs.harvard.edu/abs/2025RMxAC..59..167M}
}

@ARTICLE{2023A&A...674A...3M,
       author = {{Montegriffo}, P. and {De Angeli}, F. and {Andrae}, R. and {Riello}, M. and {Pancino}, E. and {Sanna}, N. and {Bellazzini}, M. and {Evans}, D.~W. and {Carrasco}, J.~M. and {Sordo}, R. and {Busso}, G. and {Cacciari}, C. and {Jordi}, C. and {van Leeuwen}, F. and {Vallenari}, A. and {Altavilla}, G. and {Barstow}, M.~A. and {Brown}, A.~G.~A. and {Burgess}, P.~W. and {Castellani}, M. and {Cowell}, S. and {Davidson}, M. and {De Luise}, F. and {Delchambre}, L. and {Diener}, C. and {Fabricius}, C. and {Fr{\'e}mat}, Y. and {Fouesneau}, M. and {Gilmore}, G. and {Giuffrida}, G. and {Hambly}, N.~C. and {Harrison}, D.~L. and {Hidalgo}, S. and {Hodgkin}, S.~T. and {Holland}, G. and {Marinoni}, S. and {Osborne}, P.~J. and {Pagani}, C. and {Palaversa}, L. and {Piersimoni}, A.~M. and {Pulone}, L. and {Ragaini}, S. and {Rainer}, M. and {Richards}, P.~J. and {Rowell}, N. and {Ruz-Mieres}, D. and {Sarro}, L.~M. and {Walton}, N.~A. and {Yoldas}, A.},
        title = "{Gaia Data Release 3. External calibration of BP/RP low-resolution spectroscopic data}",
      journal = {\aap},
         year = 2023,
        month = jun,
       volume = {674},
          eid = {A3},
        pages = {A3},
          doi = {10.1051/0004-6361/202243880},
archivePrefix = {arXiv},
       eprint = {2206.06205},
 primaryClass = {astro-ph.IM},
       adsurl = {https://ui.adsabs.harvard.edu/abs/2023A&A...674A...3M}
}

@ARTICLE{2012ApJ...755..102Y,
       author = {{Yee}, J.~C. and {Shvartzvald}, Y. and {Gal-Yam}, A. and {Bond}, I.~A. and {Udalski}, A. and {Koz{\l}owski}, S. and {Han}, C. and {Gould}, A. and {Skowron}, J. and {Suzuki}, D. and {Abe}, F. and {Bennett}, D.~P. and {Botzler}, C.~S. and {Chote}, P. and {Freeman}, M. and {Fukui}, A. and {Furusawa}, K. and {Itow}, Y. and {Kobara}, S. and {Ling}, C.~H. and {Masuda}, K. and {Matsubara}, Y. and {Miyake}, N. and {Muraki}, Y. and {Ohmori}, K. and {Ohnishi}, K. and {Rattenbury}, N.~J. and {Saito}, To. and {Sullivan}, D.~J. and {Sumi}, T. and {Suzuki}, K. and {Sweatman}, W.~L. and {Takino}, S. and {Tristram}, P.~J. and {Wada}, K. and {MOA Collaboration} and {Szyma{\'n}ski}, M.~K. and {Kubiak}, M. and {Pietrzy{\'n}ski}, G. and {Soszy{\'n}ski}, I. and {Poleski}, R. and {Ulaczyk}, K. and {Wyrzykowski}, {\L}. and {Pietrukowicz}, P. and {OGLE Collaboration} and {Allen}, W. and {Almeida}, L.~A. and {Batista}, V. and {Bos}, M. and {Christie}, G. and {DePoy}, D.~L. and {Dong}, Subo and {Drummond}, J. and {Finkelman}, I. and {Gaudi}, B.~S. and {Gorbikov}, E. and {Henderson}, C. and {Higgins}, D. and {Jablonski}, F. and {Kaspi}, S. and {Manulis}, I. and {Maoz}, D. and {McCormick}, J. and {McGregor}, D. and {Monard}, L.~A.~G. and {Moorhouse}, D. and {Mu{\~n}oz}, J.~A. and {Natusch}, T. and {Ngan}, H. and {Ofek}, E. and {Pogge}, R.~W. and {Santallo}, R. and {Tan}, T.-G. and {Thornley}, G. and {Shin}, I.-G. and {Choi}, J.-Y. and {Park}, S.-Y. and {Lee}, C.-U. and {Koo}, J.-R. and {{\ensuremath{\mu}}FUN Collaboration}},
        title = "{MOA-2011-BLG-293Lb: A Test of Pure Survey Microlensing Planet Detections}",
      journal = {\apj},
         year = 2012,
        month = aug,
       volume = {755},
       number = {2},
          eid = {102},
        pages = {102},
          doi = {10.1088/0004-637X/755/2/102},
archivePrefix = {arXiv},
       eprint = {1201.1002},
 primaryClass = {astro-ph.EP},
       adsurl = {https://ui.adsabs.harvard.edu/abs/2012ApJ...755..102Y}
}

\begin{appendix}
\raggedbottom
\setlength{\intextsep}{6pt plus 2pt minus 1pt}
\setlength{\textfloatsep}{7pt plus 2pt minus 2pt}

\twocolumn[{
\begin{minipage}{\textwidth}
\noindent\begin{minipage}{0.485\linewidth}
\section{Sky location of Gaia21ccu relative to Gaia and OGLE microlensing samples}
\label{app:location}

Figure~\ref{fig:location} shows the position of \object{Gaia21ccu}
relative to Gaia DR3 microlensing events and OGLE EWS candidates from
the 2025 season, illustrating its location outside the classical bulge fields.
\end{minipage}\par
\begin{figure}[H]
\sidecaption
\includegraphics[width=11.8cm]{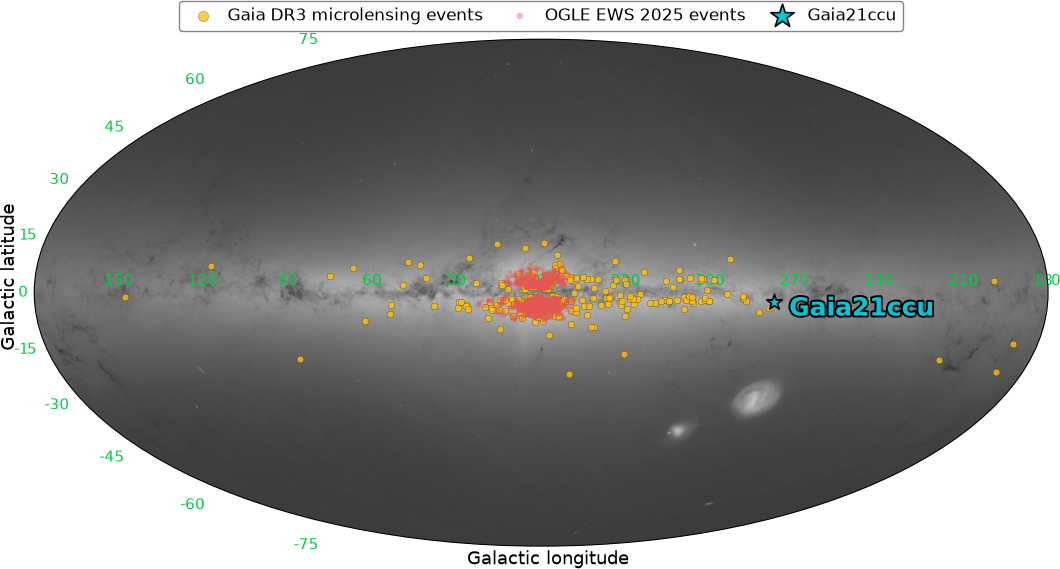}
\caption{All-sky microlensing distribution in Galactic
coordinates: OGLE EWS 2025 candidates (red), Gaia DR3 microlensing
events (yellow), and \object{Gaia21ccu} (teal), shown against
the Gaia Milky Way background.}
\label{fig:location}
\end{figure}
\vspace{1em}
\noindent\begin{minipage}{0.485\linewidth}
\section{OGLE variability diagnostics}
\label{app:ogle-variability}

Figure~\ref{fig:ogle_variability} summarises the baseline
variability tests described in Sect.~\ref{sec:alter}. The weak
$P=1.641795$~d signal cannot explain the prolonged post-peak features
of the microlensing event.
\end{minipage}\par
\begin{figure}[H]
\sidecaption
\includegraphics[width=12.0cm]{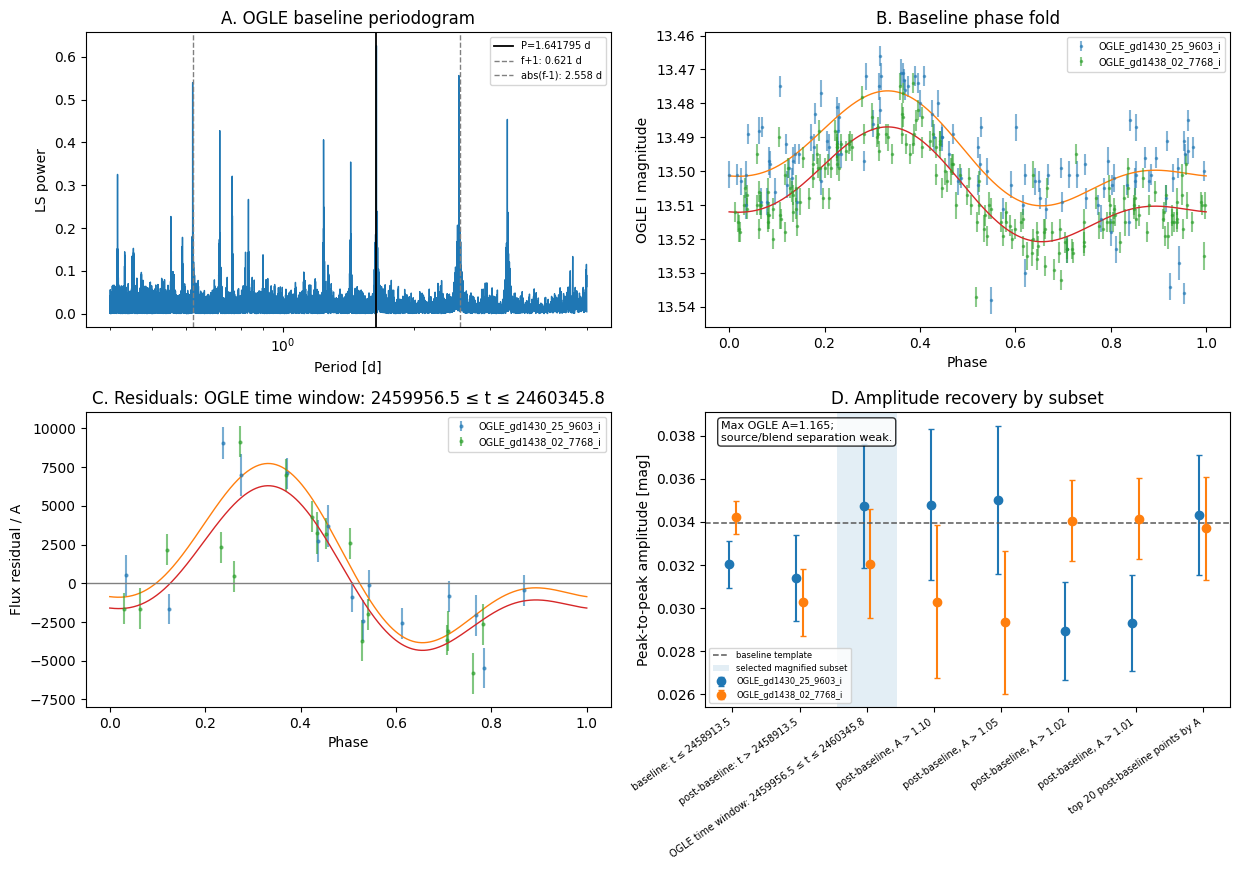}
\caption{OGLE variability diagnostics: baseline
Lomb--Scargle periodogram (upper left), baseline folded at
$P=1.641795$~d (upper right), M3-subtracted magnified residuals
folded at the same period (lower left), and peak-to-peak
amplitudes (lower right). The dashed line marks the baseline
$\Delta I_{\rm p2p}\simeq0.034$~mag.}
\label{fig:ogle_variability}
\end{figure}
\end{minipage}
}]
\null
\clearpage
\twocolumn[{
\begin{minipage}{\textwidth}
\noindent\begin{minipage}{0.485\linewidth}
\section{Parallax and orbital-motion parameter correlations}
\label{app:parallax-orbit}

Figure~\ref{fig:M2_parallax_orbit_corner} illustrates the
parallax--orbital-motion correlations in our reference circular-orbit
model (M2).
\end{minipage}\par
\begin{figure}[H]
\sidecaption
\includegraphics[width=12.0cm]{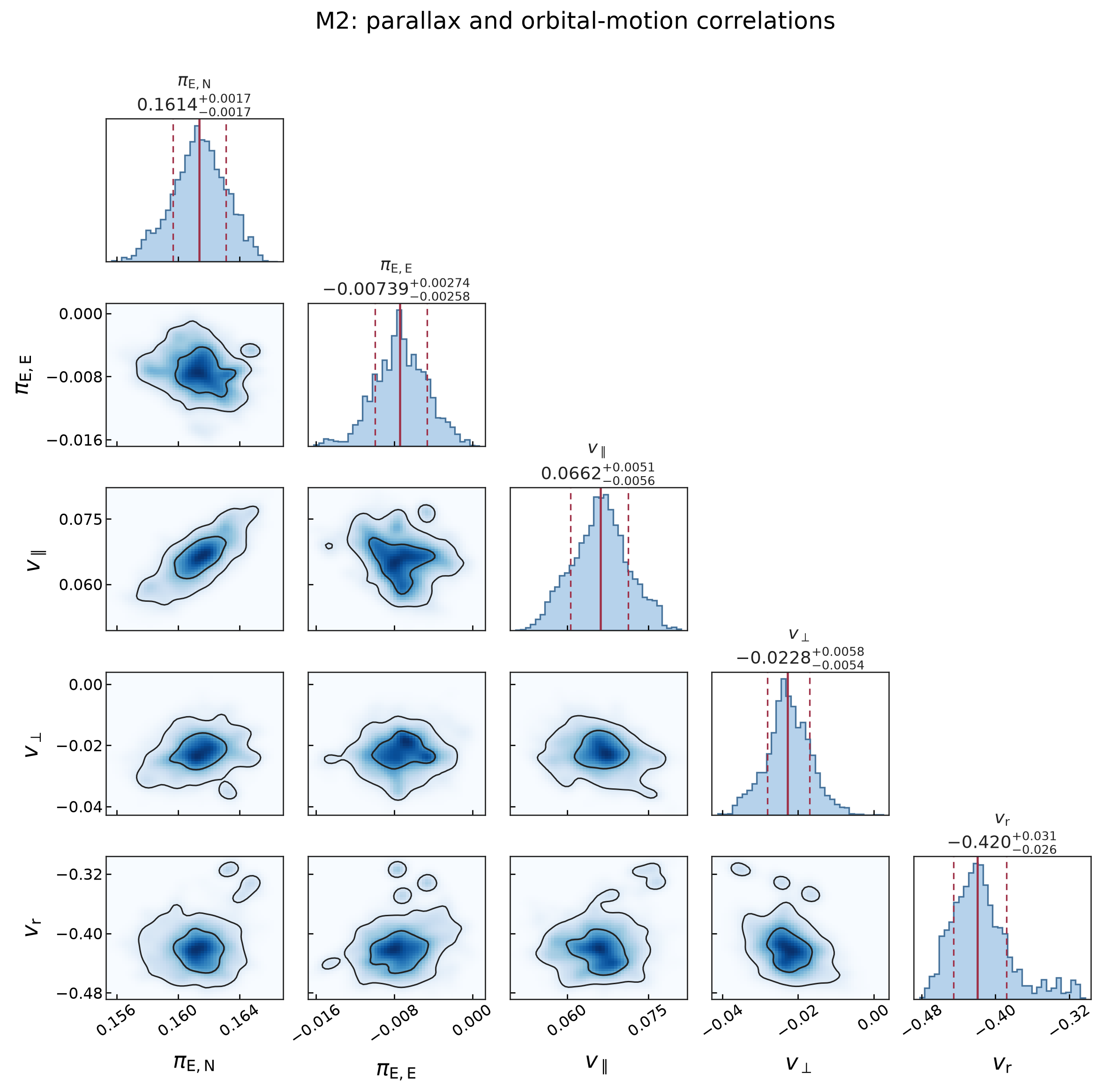}
\caption{Parallax and orbital-motion parameter correlations for M2.
The diagonal histograms show the sampled one-dimensional distributions
with medians and 16th--84th percentiles (red lines).
The blue densities and black contours show two-dimensional sampled
distributions, with nominal 39.3\% and 86.5\% probability contents. The sampled distributions are conditional on the explored
solution and have not demonstrated formal MCMC convergence.}
\label{fig:M2_parallax_orbit_corner}
\end{figure}
\vspace{1em}
\noindent\begin{minipage}{0.485\linewidth}
\section{Stitched X-Shooter spectrum of the Gaia21ccu source star}
\label{app:xshooter-continuum}

Figure~\ref{fig:xshooter_continuum} shows the full X-Shooter
wavelength coverage. Its arm-scaled continuum is used qualitatively.
The adopted classification relies on the normalised line profiles
(Sect.~\ref{sec:spectra}).
\end{minipage}\par
\begin{figure}[H]
\sidecaption
\includegraphics[width=11.0cm]{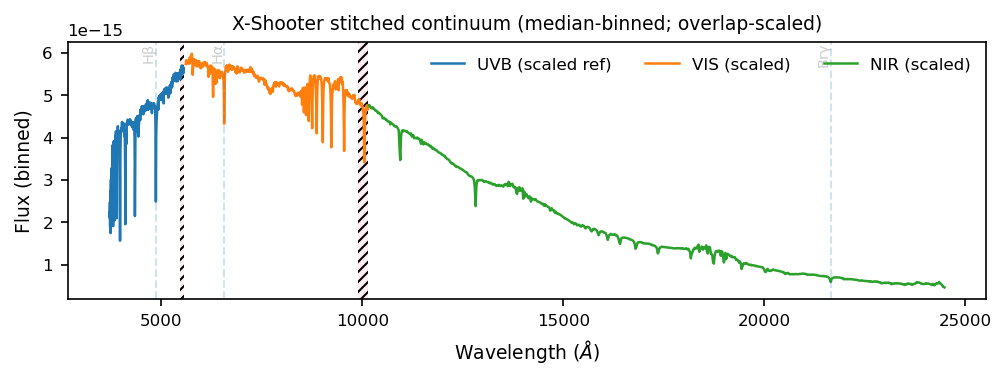}
\caption{Stitched X-Shooter spectrum combining the UVB, VIS, and NIR arms.
The arms were overlap-scaled and noisy edge regions trimmed. The
spectrum is median-binned for clarity. Shading marks the approximate
overlap ranges.}
\label{fig:xshooter_continuum}
\end{figure}
\end{minipage}
}]
\null
\clearpage
\section{Additional spectroscopic diagnostics}
\label{app:spectra}

\begin{figure}[H]
\centering
\includegraphics[width=\linewidth]{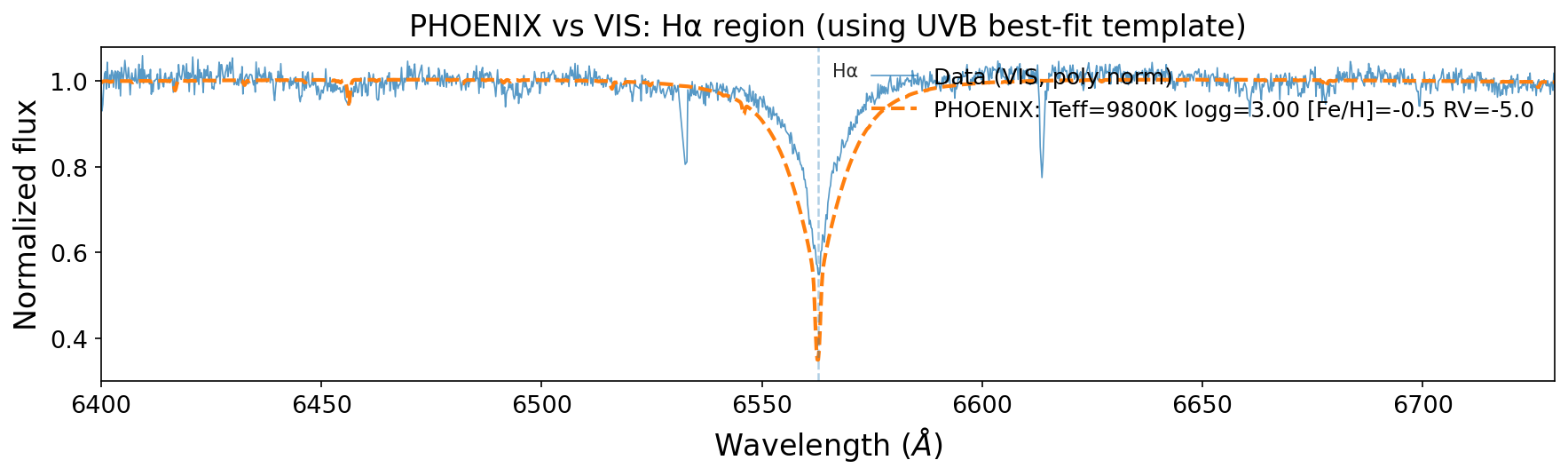}
\caption{X-Shooter H$\alpha$ profile compared with the
UVB-selected PHOENIX template.}
\label{fig:ha_appendix}
\end{figure}

\begin{figure}[H]
\centering
\includegraphics[width=\linewidth]{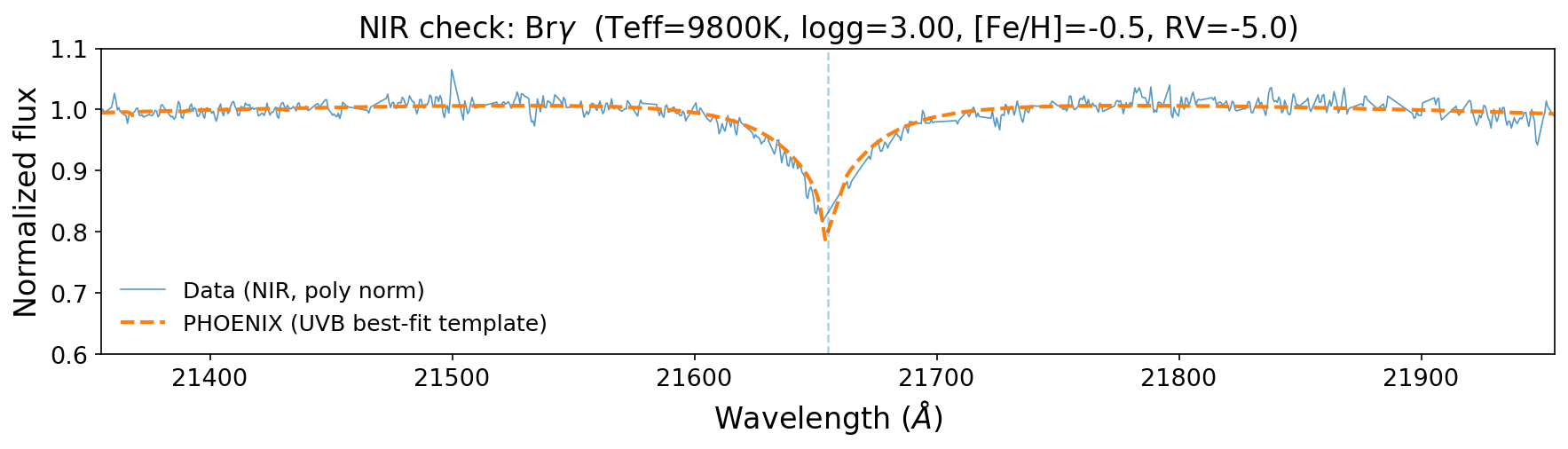}
\caption{X-Shooter Br$\gamma$ region around $2.166\,\mu$m,
compared with the UVB-selected PHOENIX template.}
\label{fig:nir_brgamma}
\end{figure}

\begin{figure}[H]
\centering
\includegraphics[width=\linewidth]{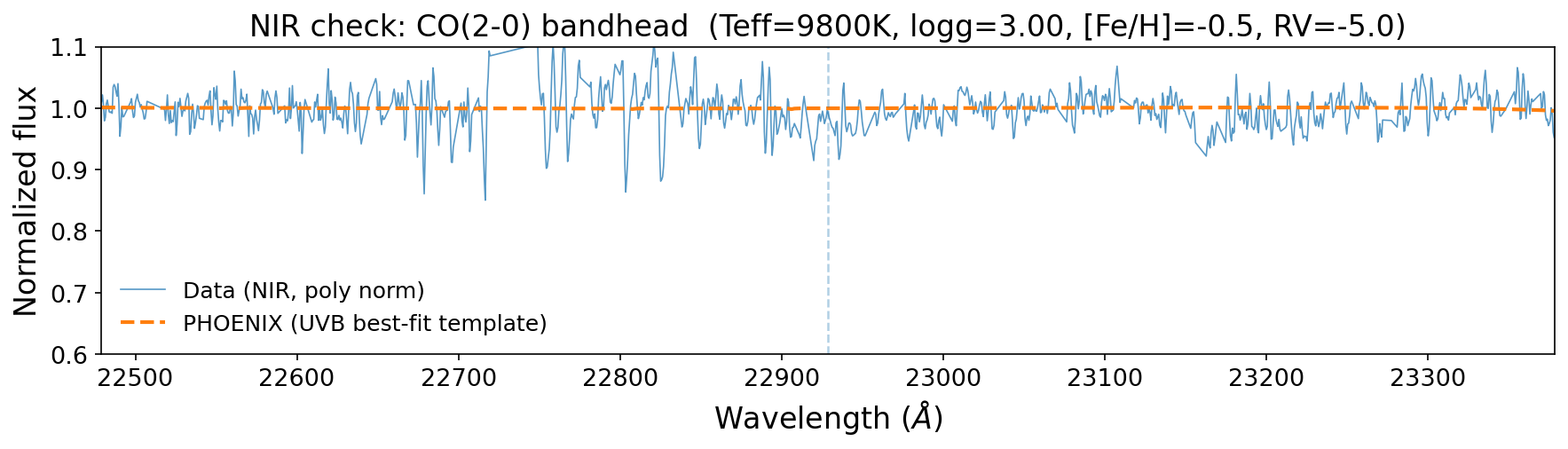}
\caption{The CO(2--0) bandhead region near $2.29\,\mu$m. No
prominent cool-star CO absorption is detected.}
\label{fig:nir_co}
\end{figure}

\begin{figure}[H]
\centering
\includegraphics[width=\linewidth]{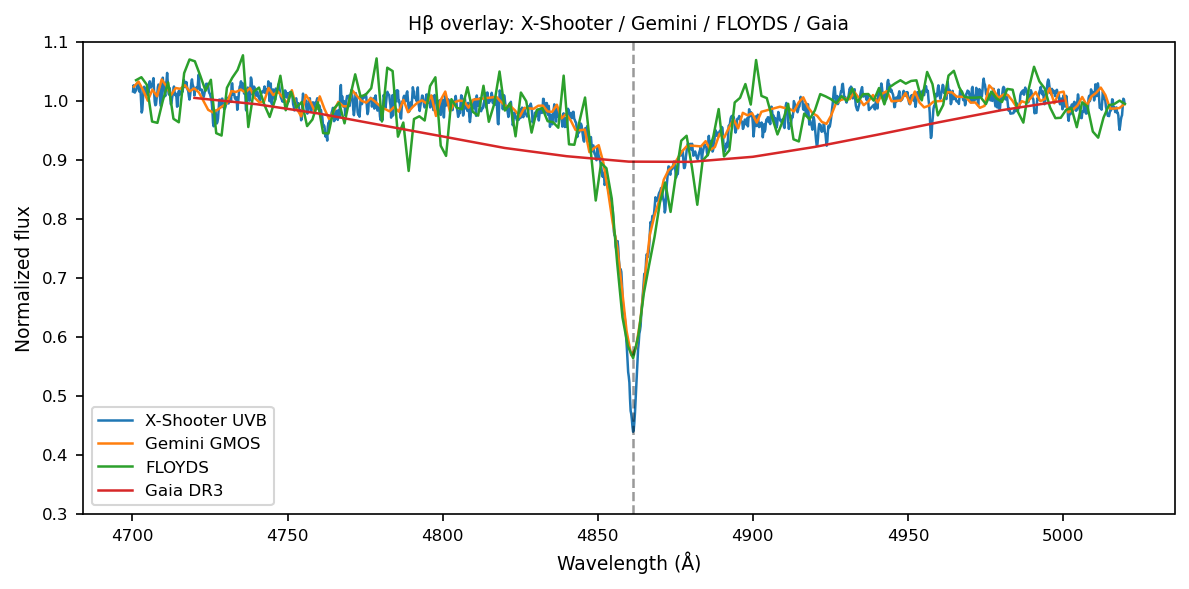}
\caption{H$\beta$ profiles from X-Shooter, Gemini/GMOS,
FLOYDS, and Gaia BP/RP.}
\label{fig:balmer_overlay}
\end{figure}

The following profiles provide complementary checks on the
spectroscopic source classification: an X-Shooter H$\alpha$ consistency
check (Fig.~\ref{fig:ha_appendix}), Br$\gamma$ absorption
(Fig.~\ref{fig:nir_brgamma}), the absence of prominent CO bandheads
(Fig.~\ref{fig:nir_co}), and a multi-instrument H$\beta$ comparison
(Fig.~\ref{fig:balmer_overlay}).



\newpage
\section{Search coverage and alternative solutions}
\label{app:sampling-bounds}

Throughout the modelling of Gaia21ccu, we explored a
broad range of binary-lens configurations using
differential-evolution searches, subsequent local
refinements, and independent RTModel searches.
Table~\ref{tab:sampling-bounds} summarises the
parameter ranges covered during the investigation
of the close and wide topologies.

An independent RTModel search using its standard
template library generated 452 binary-lens starting
solutions. We additionally performed a close-only
RTModel search using 54 templates with initial
separations $0.65\leq s\leq0.90$, producing 216
parallax fits. The latter search identified a narrow
close-binary minimum near $s\simeq0.78$, which had
not been recovered by the broad pyLIMA DE runs.
This solution was subsequently reproduced and
refined with pyLIMA, but remained strongly
disfavoured relative to the wide solution.

After identifying the viable wide-binary family,
we performed local refinements of M1, M2, and M3,
followed by posterior sampling.

\begin{table}[H]
\centering
\caption{Parameter ranges for the differential-evolution searches.}
\label{tab:sampling-bounds}
\small
\setlength{\tabcolsep}{4pt}
\renewcommand{\arraystretch}{1.02}
\begin{tabular}{lcc}
\hline
Parameter & Close & Wide \\
\hline
$t_0$ [JD$-2450000$]
  &  {$9300\to9600$}
  &  {$9300\to9700$} \\
$u_0$
  &  {$-2\to2$}
  &  {$-2\to2$} \\
$t_{\rm E}$ [d]
  &  {$50.1\to2512$}
  &  {$50.1\to2512$} \\
$\rho$
  &  {$10^{-5}\to10^{-1}$}
  &  {$10^{-5}\to10^{-1}$} \\
$s$
  &  {$0.1\to0.999$}
  &  {$1.001\to6.31$} \\
$q$
  &  {$0.01\to1$}
  &  {$0.01\to1$} \\
$\alpha$ [rad]
  &  {$0\to2\pi$}
  &  {$0\to2\pi$} \\
$\pi_{\rm E,N}$
  &  {$-1.5\to1.5$}
  &  {$-1.5\to1.5$} \\
$\pi_{\rm E,E}$
  &  {$-1.5\to1.5$}
  &  {$-1.5\to1.5$} \\
\hline
\end{tabular}
\tablefoot{The parameters $t_{\rm E}$, $\rho$, $s$, and $q$ were expressed in their base-10 logarithms during
optimisation.}
\end{table}

\clearpage
\twocolumn[{
\begin{minipage}{\textwidth}
\noindent\begin{minipage}[t]{0.485\linewidth}
\section{Photometric source characterisation with \texttt{astroARIADNE}}
\label{app:ariadne}

 {We used \texttt{astroARIADNE} \citep{2022MNRAS.513.2719V} to fit
source-only Gaia ($BP,G,RP$) and 2MASS ($J,H,K_s$) photometry,
using Bayesian model averaging over Kurucz, PHOENIX, and CK04
atmospheres, the Fitzpatrick extinction law with $R_V=3.1$
\citep{1999PASP..111...63F}, and \texttt{dynesty}
\citep{2020MNRAS.493.3132S} ($N_{\rm live}=900$, $\Delta\ln Z=0.5$).
We compared broad-prior SED-only and spectroscopy-informed fits
(Table~\ref{tab:source_params}). The former favours an F-type
temperature near 6200~K, contrary to the Balmer-line classification.
The latter favours an early-A source near 9800~K and 3~kpc.
The SED (Fig.~\ref{fig:ariadne_sed}) provides a broadband
consistency check, not an independent definitive extinction
or radius determination.}
\begin{figure}[H]
\centering
\includegraphics[width=\columnwidth]{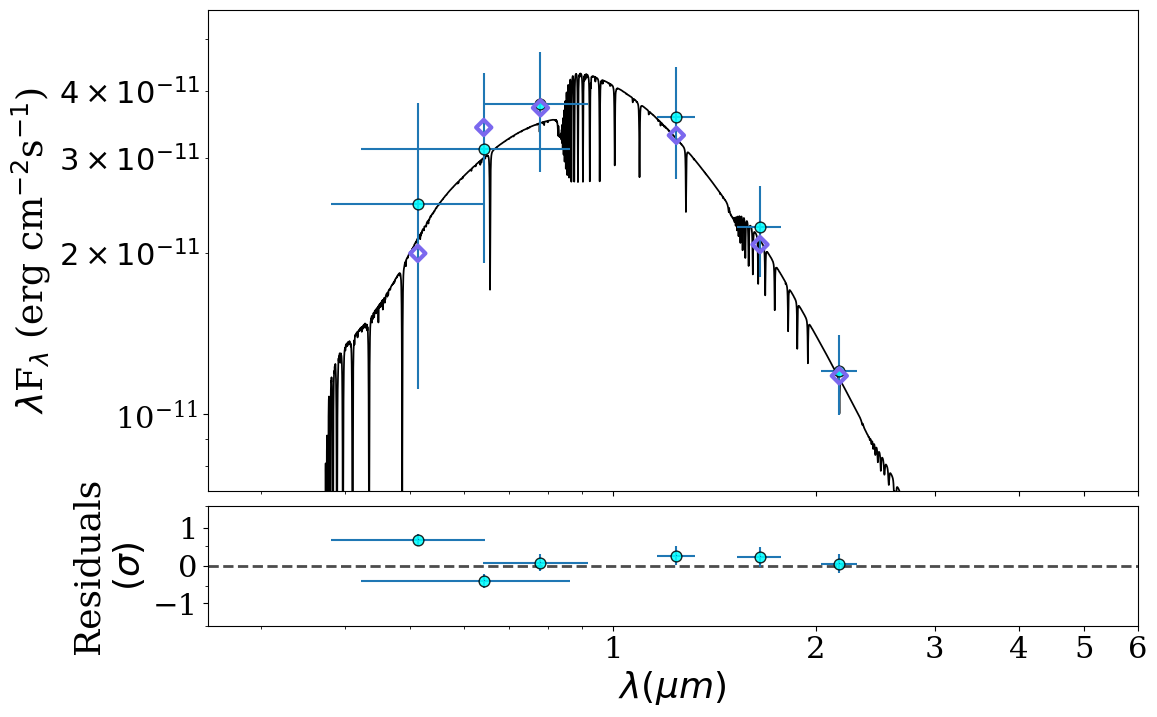}
\caption{Spectroscopy-informed \texttt{astroARIADNE} SED. Blue: observations; magenta: model photometry.}
\label{fig:ariadne_sed}
\end{figure}
\end{minipage}\hfill
\begin{minipage}[t]{0.485\linewidth}
\vspace{0pt}
\begin{table}[H]
\centering
\caption{Source-star parameters from photometric analyses.}
\label{tab:source_params}
\small
\setlength{\tabcolsep}{2pt}
\resizebox{\columnwidth}{!}{\begin{tabular}{lccc}
\hline
Parameter & DECaPS & SED-only & \shortstack{Spectroscopy-\\informed} \\
\hline
Distance $d$ (kpc)
 & $2.79^{+0.12}_{-0.10}$
 & $3.05\pm0.10$
 & $3.20^{+0.40}_{-0.42}$ \\
Extinction $A_V$ (mag)
 & $1.58^{+0.20}_{-0.13}$
 & $1.29\pm0.19$
 & $2.96^{+0.40}_{-0.36}$ \\
$T_{\rm eff}$ (K)
 & $6787^{+361}_{-231}$
 & $6229^{+254}_{-229}$
 & $9779^{+574}_{-517}$ \\
$\log g$ (cgs)
 & $3.36^{+0.05}_{-0.06}$
 & $3.34\pm0.13$
 & $3.13^{+0.32}_{-0.27}$ \\
{[Fe/H]} (dex)
 & $-0.50^{+0.25}_{-0.50}$
 & $-0.26\pm0.28$
 & $-0.43^{+0.35}_{-0.29}$ \\
Radius $R_\star$ ($R_\odot$)
 & \dots
 & $5.10^{+0.25}_{-0.32}$
 & $4.80^{+0.74}_{-0.87}$ \\
\hline
\end{tabular}}
\tablefoot{DECaPS estimates were provided by M.~Rabus (priv.\ comm.). The other columns give the SED-only and spectroscopy-informed \texttt{astroARIADNE} results.}
\end{table}
\par\vspace{1em}
\section{Photometric uncertainty normalisation and fit contributions}
\label{app:photometric-errors}

Table~\ref{tab:yee_telescope_chi2} gives the final uncertainty rescaling
coefficients and per-dataset $\chi^2$ contributions for M1, M2, and M3.
The coefficients were derived from the third M3-based iteration and
held fixed for all models. Only LCO $i$ required a non-zero error floor.
ASAS-SN $g$ accounts for $\simeq13.5$ of the net M2--M3
improvement of $16.7$; renormalisation does not model
time-correlated systematics.
\end{minipage}\par
\begin{table}[H]
\centering
\caption{Photometric uncertainty rescaling and per-dataset fit contributions.}
\label{tab:yee_telescope_chi2}
\scriptsize
\setlength{\tabcolsep}{3pt}
\renewcommand{\arraystretch}{1.00}
\resizebox{0.96\textwidth}{!}{
\begin{tabular}{lrrrrrrr}
\hline
Dataset & $N$ & $k$ & $e_{\min}$ [mag] & $\chi^2_{\rm M1}$ & $\chi^2_{\rm M2}$ & $\chi^2_{\rm M3}$ & $\Delta\chi^2_{\rm M2-M3}$ \\
\hline
ASASSN\_g &  {1447} &  {1.3521} &  {0} &  {1541.68} &  {1472.92} &  {1459.40} &  {+13.52} \\
GaiaG &  {98} &  {4.6670} &  {0} &  {139.90} &  {95.08} &  {95.89} &  {-0.81} \\
LCO\_ap\_g &  {128} &  {1.0674} &  {0} &  {162.58} &  {124.49} &  {119.77} &  {+4.73} \\
LCO\_ap\_i &  {130} &  {0.3508} &  {0.02035} &  {188.12} &  {130.78} &  {126.18} &  {+4.61} \\
REM\_ROS2\_g &  {198} &  {2.5207} &  {0} &  {200.31} &  {196.28} &  {197.08} &  {-0.80} \\
REM\_ROS2\_i &  {209} &  {2.9488} &  {0} &  {219.47} &  {207.12} &  {207.81} &  {-0.69} \\
REM\_ROS2\_r &  {214} &  {2.7408} &  {0} &  {223.41} &  {209.19} &  {209.65} &  {-0.46} \\
REM\_ROS2\_z &  {223} &  {2.7290} &  {0} &  {212.50} &  {212.53} &  {212.51} &  {+0.02} \\
REM\_g &  {130} &  {1.9933} &  {0} &  {131.54} &  {129.53} &  {127.97} &  {+1.56} \\
REM\_i &  {135} &  {2.7115} &  {0} &  {130.55} &  {130.37} &  {130.90} &  {-0.53} \\
REM\_r &  {124} &  {2.3072} &  {0} &  {119.27} &  {119.48} &  {120.09} &  {-0.62} \\
REM\_z &  {135} &  {2.4801} &  {0} &  {133.68} &  {134.03} &  {134.30} &  {-0.27} \\
ROAD\_B &  {317} &  {1.3464} &  {0} &  {302.43} &  {312.23} &  {311.79} &  {+0.44} \\
ROAD\_I &  {303} &  {1.5656} &  {0} &  {336.49} &  {311.18} &  {314.82} &  {-3.64} \\
ROAD\_V &  {300} &  {1.7097} &  {0} &  {276.79} &  {296.36} &  {294.77} &  {+1.59} \\
OGLE\_gd1430\_25\_9603\_i &  {153} &  {3.9721} &  {0} &  {143.98} &  {149.34} &  {151.95} &  {-2.60} \\
OGLE\_gd1438\_02\_7768\_i &  {236} &  {3.6321} &  {0} &  {234.05} &  {234.26} &  {233.57} &  {+0.69} \\
\hline
Total &  {4480} & -- & -- &  {4696.747} &  {4465.174} &  {4448.437} &  {16.737} \\
\hline
\end{tabular}
}
\tablefoot{The contributions correspond to the optimised M1, M2, and M3 solutions.
$\sigma'_{\rm mag}=k\sqrt{\sigma_{\rm mag}^{2}+e_{\min}^2}$,
and $\Delta\chi^2=\chi^2_{\rm M2}-\chi^2_{\rm M3}$.
Values are rounded for display.}
\end{table}
\end{minipage}
}]
\null
\end{appendix}
\end{document}